\documentclass[
amsmath,amssymb,aps,
superscriptaddress,nofootinbib
,twocolumn,
floatfix,
,prd]{revtex4-2}
\usepackage{graphicx}
\usepackage{dcolumn}%
\usepackage{bm}%
\usepackage[utf8]{inputenc}
\usepackage{amsmath, amsthm, amsfonts, amssymb}
\usepackage[svgnames]{xcolor}
\definecolor{DarkRed}{RGB}{179, 27, 27}
\colorlet{color1}{NavyBlue}
\usepackage[colorlinks=true,allcolors=DarkRed]{hyperref}
\usepackage{bm}
\usepackage{physics}
\usepackage{dsfont}
\usepackage{graphicx}
\usepackage{cleveref}
\usepackage{xfrac}
\usepackage{mathrsfs}
\usepackage{comment}
\usepackage{bm}
\usepackage{longtable}

\definecolor{darkred}{rgb}{0.5,0,0}
\definecolor{darkgreen}{rgb}{0,0.4,0}
\definecolor{darkblue}{rgb}{0,0,0.5}

\def\04a{{2004 a}}
\def\04b{{2004 b}}

\newcommand{\gwATwo}{0.007}
\newcommand{\gwATwoS}{+0.007}
\newcommand{\gwATwoR}{0.01}

\newcommand{\gwATwoerr}{0.014}

\newcommand{\gwAFourS}{+0.044}

\newcommand{\gwAFourRS}{+0.04}

\newcommand{\gwABOne}{0.201}

\newcommand{\gwABOneR}{0.20}

\newcommand{\gwABThree}{0.120}

\newcommand{\gwABThreeRS}{+0.12}

\newcommand{\gwTATwo}{0.027}

\newcommand{\gwTAFourS}{-0.094}

\newcommand{\gwTABOne}{0.461}

\newcommand{\gwTABThreeS}{-0.067}

\newcommand{\gwRsqM}{0.912}
\newcommand{\gwRmsM}{0.021}
\newcommand{\gwNM}{119}
\newcommand{\gwRsqP}{0.893}
\newcommand{\gwRmsP}{0.034}
\newcommand{\gwNP}{124}

\newcommand{\gwTRmsM}{6.2}
\newcommand{\gwTNM}{119}
\newcommand{\gwTRmsP}{5.8}
\newcommand{\gwTNP}{124}
\newcommand{\gwGzero}{0.2012}
\newcommand{\gwGone}{1.6761}
\newcommand{\gwGtwo}{6.4651}
\newcommand{\gwGrms}{8.0}
\newcommand{\gwGN}{25}
\newcommand{\gwTkFree}{3.8}
\newcommand{\gwNseq}{16}
\newcommand{\gwNrot}{134}
\newcommand{\gwNruns}{150}
\newcommand{\gwFzeroMin}{7.2}
\newcommand{\gwFzeroMax}{9.7}
\newcommand{\gwTzeroMin}{31}
\newcommand{\gwTzeroMax}{103}
\newcommand{\gwFMMin}{4.7}

\newcommand{\gwTauMMax}{277}

\newcommand{\gwQMMax}{4.5}
\newcommand{\gwTTMMax}{3.4}

\newcommand{\gwFFM}{-36}
\newcommand{\gwEpsMMax}{0.98}
\newcommand{\gwFFMabs}{36}

\newcommand{\gwFPMax}{10.4}
\newcommand{\gwTauPMin}{28}
\newcommand{\gwTauPMax}{82}
\newcommand{\gwQPMin}{0.9}
\newcommand{\gwQPMax}{2.0}
\newcommand{\gwTTPMax}{1.1}
\newcommand{\gwTTPMin}{0.5}
\newcommand{\gwFFP}{+24}

\newcommand{\gwFFPabs}{24}
\newcommand{\gwQzeroMin}{0.93}
\newcommand{\gwQzeroMax}{2.38}
\newcommand{\gwNplusOK}{79}
\newcommand{\gwNplusWeak}{45}
\newcommand{\gwNplusBad}{10}
\newcommand{\gwNminusBad}{15}

\newcommand{\gwSchwR}{0.374}
\newcommand{\gwSchwI}{0.0890}
\newcommand{\gwSchwQ}{2.10}
\newcommand{\gwMwZeroMin}{0.48}
\newcommand{\gwMwZeroMax}{0.51}
\newcommand{\gwMtZeroMin}{0.10}
\newcommand{\gwMtZeroMax}{0.26}
\newcommand{\gwCcross}{0.31}
\newcommand{\gwJmax}{0.68}
\newcommand{\gwKerrQpro}{3.2}
\newcommand{\gwKerrQret}{1.75}

\newcommand{\gwKerrRpro}{0.53}
\newcommand{\gwKerrRret}{0.31}
\newcommand{\gwMwIMMin}{0.041}

\newcommand{\gwMwRMMin}{0.37}

\newcommand{\gwQkMMax}{4.5}

\newcommand{\gwMwIPMax}{0.31}

\newcommand{\gwMwRPMax}{0.70}
\newcommand{\gwQkPMin}{0.9}
\newcommand{\gwQkPMax}{2.0}
\newcommand{\gwNormN}{243}
\newcommand{\gwNormRmsM}{4.8}
\newcommand{\gwNormMeanM}{3.7}
\newcommand{\gwNormMedM}{0.79}
\newcommand{\gwNormKerrM}{0.84}
\newcommand{\gwNormRmsP}{2.8}
\newcommand{\gwNormMeanP}{1.0}
\newcommand{\gwNormMedP}{1.32}
\newcommand{\gwNormKerrP}{1.37}
\newcommand{\gwNormJref}{0.65}
\newcommand{\gwNormBOne}{0.37}
\newcommand{\gwNormBOneKerr}{0.33}
\newcommand{\gwNormMgrow}{23}
\newcommand{\gwKerrEikPct}{15}
\newcommand{\gwScatJMin}{2.4}
\newcommand{\gwScatJMax}{2.4}
\newcommand{\gwScatEMin}{3.3}
\newcommand{\gwScatEMax}{3.6}
\newcommand{\gwNormCentMin}{1}
\newcommand{\gwNormCentMax}{5}
\newcommand{\gwNormSplitLo}{16}
\newcommand{\gwNormSplitHi}{41}
\newcommand{\gwNormSeqLo}{B2.1}
\newcommand{\gwNormSeqHi}{Z2.7}
\newcommand{\gwNormCLo}{0.20}
\newcommand{\gwNormCHi}{0.32}
\newcommand{\gwNormSplitCorr}{0.93}
\newcommand{\gwPrevNM}{71}
\newcommand{\gwPrevMedM}{6}
\newcommand{\gwPrevLoM}{-3}
\newcommand{\gwPrevHiM}{+11}
\newcommand{\gwPrevNP}{69}
\newcommand{\gwPrevMedP}{22}
\newcommand{\gwPrevLoP}{+13}
\newcommand{\gwPrevHiP}{+31}

\newcommand{\gwJunkMedM}{20}

\newcommand{\gwJunkMedP}{21}

\newcommand{\gwLinDfMax}{3.2}
\newcommand{\gwLinDfRms}{1.3}
\newcommand{\gwLinDtMin}{-11}
\newcommand{\gwLinDtMax}{+1}
\newcommand{\gwLinDtRms}{4}

\newcommand{\gwDsN}{111}
\newcommand{\gwDsBeta}{0.133}
\newcommand{\gwDsBetaErr}{0.002}
\newcommand{\gwDsJmax}{0.68}
\newcommand{\gwDsSeqMin}{0.112}
\newcommand{\gwDsSeqMax}{0.148}
\newcommand{\gwDsSpread}{8}
\newcommand{\gwDsSpreadEps}{13}

\newcommand{\gwDsNormFac}{3}
\newcommand{\gwDsIFac}{2.6}
\newcommand{\gwDsKerrLo}{0.126}
\newcommand{\gwDsKerrHi}{0.159}
\newcommand{\gwDsKerrI}{0.006}
\newcommand{\gwDsKerrOn}{1}
\newcommand{\gwDsKerrBelow}{8}
\newcommand{\gwDsFreqB}{0.762}
\newcommand{\gwDsFreqSpread}{4}

\newcommand{\gwDsScatIM}{14}
\newcommand{\gwDsScatIP}{11}

\newcommand{\compiletime}{{\count255=\time \divide\count255 by 60 \the\count255:%
  \multiply\count255 by 60 \count255=-\count255 \advance\count255 by \time
  \ifnum\count255<10 0\fi\the\count255}}

\begin{document}

\title{Gravitational wave $w$-modes of rapidly rotating relativistic stars}

\author{Kostas D. Kokkotas}
\email[Corresponding author: ]{kostas.kokkotas@uni-tuebingen.de}
\affiliation{Theoretical Astrophysics, IAAT, University of T\"ubingen, 72076 T\"ubingen, Germany}

\author{Miguel Gracia-Linares}
\affiliation{Center for Gravitational Physics, Department of Physics, The University of Texas at Austin, Austin, TX 78712, USA
}
\author{Pablo Laguna}
\affiliation{Center for Gravitational Physics, Department of Physics, The University of Texas at Austin, Austin, TX 78712, USA
}
\author{Athanasios Stavropoulos}
\affiliation{Center for Gravitational Physics, Department of Physics, The University of Texas at Austin, Austin, TX 78712, USA
}
\date{\today}
\begin{abstract}
We present an extensive set of fully nonlinear general-relativistic simulations of rapidly
rotating neutron stars, performed with the Einstein Toolkit for four polytropic families of
equations of state, from soft to stiff, and covering all rotation rates up to mass shedding.
We report the first determination of the spacetime ($w$-)modes of rapidly rotating
relativistic stars without approximations to the rotation or to the coupling between fluid
and spacetime. Excited by incoming gravitational-wave pulses, the modes split strongly: the
counter-rotating one falls from $\gwFzeroMin$--$\gwFzeroMax$~kHz in the static limit to about
$\gwFMMin$~kHz near the Keplerian limit, while the co-rotating one rises to $\gwFPMax$~kHz.
The counter-rotating mode also lives up to $\gwTTMMax$ times longer, whereas the co-rotating
one remains short lived; both trends are captured by an empirical rescaling of the damping time
with the fourth power of the mode frequency, and a relation of the same form also describes the
non-rotating damping times for a wide range of equations of state.
 Normalised to their static values, the $w$-mode frequencies track the
fundamental quasinormal mode of a Kerr black hole of the same mass and angular momentum to
within a few per cent, which indicates that their splitting is set by the angular momentum of
the spacetime rather than by the motion of the fluid. The damping rates of the two branches split
in proportion to the angular momentum, $M(\omega_I^{+}-\omega_I^{-})/2=\gwDsBeta\,J/M^2$, independently of
the equation of state and of the compactness, and this splitting coincides with the rotational
splitting of the frequency of the Kerr mode. For the fluid modes, rotation drives the
counter-rotating $f$- and $p_1$-branches so far down that the ordering of the static spectrum
is inverted: the $f$-mode crosses zero frequency in every sequence, satisfying the necessary
condition for the Chandrasekhar--Friedman--Schutz instability, and the $p_1$-mode falls to
$0.8$--$2.0$~kHz. Rotation thus moves these modes into, or close to, the most sensitive band of
current detectors, which makes them the most promising targets for gravitational-wave
asteroseismology of newly born neutron stars and merger remnants. Finally, we construct
universal relations for the frequencies of all three mode families and for the $w$-mode damping
times, accurate to a few per cent for the $w$- and $p_1$-modes and to about ten per cent for the
$f$-mode; since the $f$- and $p_1$-modes encode the equation of state in complementary ways,
their joint observation would over-determine the stellar parameters.
\end{abstract}

\maketitle
\section{Introduction} \label{sec:intro}

The study of relativistic stellar dynamics was initiated about six decades ago with the seminal work of Thorne and Campolattaro \cite{ThorneCampolattaro1967}. Since then, hundreds of research articles have explored the dynamical properties of non- or slowly rotating relativistic stars, including typical neutron stars as well as more exotic configurations such as hybrid, strange-quark, and dark-matter--admixed stars.

Although semi-analytical studies have provided many insightful ideas and motivated further detailed investigations, the core of the field has largely relied on numerical studies. Early investigations mainly employed linear perturbation codes, either by treating the problem as a boundary value problem, e.g., \cite{1983ApJS...53...73L,1992MNRAS.255..119K}, or by evolving the linearized dynamical equations \cite{1998PhRvD..58l4012A,2001PhRvD..63f4018R}. Initially, these studies focused on non-rotating stars \cite{1999LRR.....2....2K}, while during the last two decades substantial progress has been achieved in the study of rotating configurations, first within the Cowling approximation \cite{2008PhRvD..78f4063G,2010PhRvD..81h4019K,2011PhRvL.107j1102G,2013PhRvD..88d4052D,2017LRR....20....7P}, and more recently including perturbations of both the spacetime and the fluid \cite{2020PhRvL.125k1106K,2020PhRvD.102f4026K}.

Already in the early 2000s, the first fully nonlinear simulations appeared \cite{2000MNRAS.313..678F}, producing several important results, such as the identification of nonlinear mode couplings \cite{2001PhRvL..86.1148S,2001MNRAS.325.1463F,2002PhRvD..65h4024F} and estimates of the saturation amplitudes of secular instabilities \cite{2009PhRvD..79j4003B,2010PhRvD..82j4036K}. Because of the limited computational resources available at the time, these early nonlinear simulations often relied on physically motivated approximations, such as axisymmetry, the relativistic Cowling approximation, or the conformally flat approximation (CFC), which nevertheless provided reliable results \cite{2002A&A...388..917D, 2002A&A...393..523D}. The latter approximation continues to be widely used, particularly in studies of mode excitation during the early post-merger phase of relativistic stars \cite{2011MNRAS.418..427S, 2012PhRvD..86f3001B}. Full general-relativistic simulations of long-lived merger remnants, followed for more than $100$~ms after merger, have identified the $m=2$ $f$-mode and, at late times, inertial modes of the remnant~\cite{2020PhRvD.101f4052D}. The $f$-mode frequencies of rapidly rotating stars and the frequency band of their CFS instability have also been determined from three-dimensional evolutions in full general relativity~\cite{2010PhRvD..81h4055Z}; there the outer boundary was placed close to the star, at about $1.6$ stellar radii, and the frequencies were obtained from the density oscillations without extracting the gravitational radiation.
Recently, some new non-linear studies of stellar oscillations appeared in the literature discussing  oscillations of differentially rotating stars in the CFC approximation \cite{q1ys-h13y,2026A&A...708A.133J}.

A major motivation for these studies stems from the astrophysical relevance of stellar oscillations and rotational instabilities, since the oscillation spectra are directly linked to the fundamental properties of these compact objects. In this context, the development of ``Gravitational-Wave Asteroseismology'' \cite{1996PhRvL..77.4134A,1998MNRAS.299.1059A,2001MNRAS.320..307K,2005MNRAS.357.1029T,2005PhRvL..95o1101T} has provided a powerful framework for extracting information about neutron-star properties from observed oscillation frequencies. This approach has been successfully applied to both non-rotating and rotating relativistic stars \cite{2005MNRAS.357.1029T,2005ApJ...631..495T,2005PhRvL..95o1101T,2008PhRvD..78f4063G,2010PhRvD..81h4019K,2020PhRvL.125k1106K,2020PhRvD.102f4026K} and, together with the so-called ``Universal Relations'' for stationary configurations \cite{2013PhRvD..88b3009Y,2013Sci...341..365Y}, provides valuable tools for constraining the equation of state of dense matter \cite{2025arXiv251216971D}. Apart from their importance for understanding gravitational-wave signals, stellar oscillations may also help explain a number of phenomena observed in the electromagnetic spectrum, particularly in systems endowed with strong magnetic fields \cite{2005ApJ...632L.111S,2012MNRAS.423..811C,2013MNRAS.430.1811G}.

Motivated by these developments, the present work focuses on two complementary aspects of oscillations in rotating relativistic stars using nonlinear simulations.
The first part of this work is devoted to the study of $w$-modes \cite{1992MNRAS.255..119K} in rapidly rotating relativistic stars. While their spectra are well understood in non-rotating stars, only a limited number of attempts have been made to compute them in the rotating case. These studies have either been restricted to the slow-rotation regime \cite{2005IJMPD..14..543S} or have relied on the so-called \emph{Inverse Cowling Approximation} (ICA) \cite{2006AIPC..848..730S}, in which fluid perturbations are neglected. Remarkably, it has been shown within the slow-rotation approximation that the axial $w$-modes of ultra-compact relativistic stars are subject to the Chandrasekhar--Friedman--Schutz (CFS) or ergoregion instability \cite{2004PhRvD..70d3003K}. Within these approximations, the main qualitative features of the spectrum have been identified, although a complete understanding of the rotating $w$-mode spectrum has remained elusive. A fully nonlinear treatment overcomes both limitations simultaneously: it places no restriction on the rotation rate and retains the complete coupling between the fluid and the spacetime degrees of freedom, allowing the $w$-modes to be followed all the way to the mass-shedding limit.

In the second part, we investigate the dynamics of the $f$- and $p$-modes, which may play an important role in rapidly rotating configurations. In particular, the counter-rotating branches of these modes, whose frequencies are significantly shifted by rotation, can attain frequencies lying well within the sensitivity band of the LIGO--Virgo--KAGRA (LVK) detectors and, even more prominently, within the sensitivity range of next-generation gravitational-wave observatories such as the Einstein Telescope (ET) \cite{2026JCAP...03..081A} and the Cosmic Explorer \cite{Hall2022CE}. Moreover, at sufficiently rapid rotation the frequencies of the counter-rotating branches change sign in the inertial frame, signalling the onset of the secular Chandrasekhar--Friedman--Schutz instability, a regime that our simulations track explicitly.

To our knowledge, this constitutes the first fully nonlinear framework capable of systematically studying the principal families of oscillation modes ($f$-, $p$-, and $w$-modes) of rapidly rotating relativistic stars within a single numerical infrastructure.

The remainder of the paper is organized as follows. In Sec.~\ref{sec:method} we describe the numerical framework, the stellar models (Fig.~\ref{fig:MR_diagram}), and the mode-extraction procedure. Sec.~\ref{sec:wmodes} presents the $w$-mode results, including the first nonlinear extraction from rotating stars (Fig.~\ref{fig:w_freq_kHz}) and the corresponding universal relations. Sec.~\ref{sec:fluid} is devoted to the $f$- and $p_1$-modes and their asteroseismological relations (Figs.~\ref{fig:fmode_Mf_noC} and \ref{fig:fmode_meandensity}), and Sec.~\ref{sec:conclusions} summarizes our conclusions.

\section{Methodology} \label{sec:method}

The study of the dynamics of rapidly rotating relativistic stars, including both the fluid and spacetime degrees of freedom, is an extremely challenging task. The derivation of the appropriate set of equations in a form suitable for numerical evolution, in the linear approximation, has only recently been achieved \cite{2020PhRvL.125k1106K,2020PhRvD.102f4026K,2021FrASS...8..166K}. In these studies a wide range of realistic equations of state were considered and, for the first time, asteroseismological relations were derived using hundreds of different stellar models. However, the primary focus was on the $f$-modes, while other families of modes, such as the $p$-modes, inertial modes, and $w$-modes, were not explored in detail.

To complete this picture, we developed a fully nonlinear extension of the Einstein Toolkit \cite{Loffler2012ETK,EinsteinToolkit2025,EinsteinToolkit:2026_05}, capable of treating all the aforementioned families of oscillation modes while also allowing for the future inclusion of differential rotation and temperature effects. In the present article, we report the first results obtained for polytropic models, for which the code performs significantly faster and more robustly. We deliberately restrict attention to polytropic sequences that have been extensively studied in the literature, both to facilitate direct comparison with existing results and to provide a stringent validation of our new methodology.
More extensive studies, including realistic equations of state as well as differentially rotating and ``hot" stellar models, are currently underway and will be presented in future work.

\begin{figure}[ht]
  \centering
  \includegraphics[width=\columnwidth]{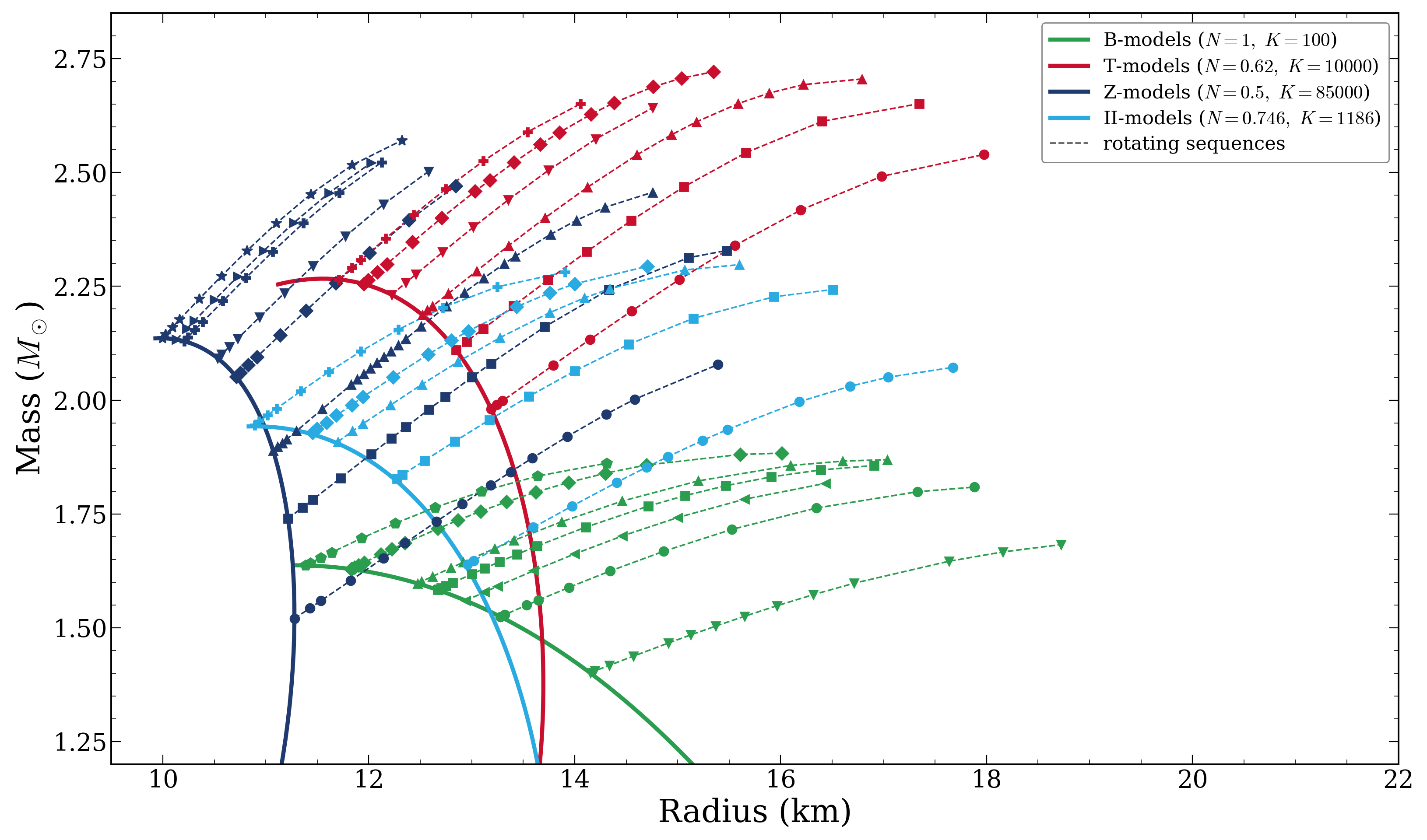}
  \caption{Mass vs equatorial radius relation for the four families of polytropic
    models considered in this work, comprising $329$ stellar
    configurations in $26$ sequences. Solid lines show the non-rotating
    equilibrium sequences, while dashed lines with symbols show
    rotating sequences at fixed central energy density, with each symbol shape
    denoting a different central energy density. Each rotating sequence
    emanates from its non-rotating configuration on the corresponding
    solid curve and extends towards the mass-shedding (Keplerian) limit
    }
\label{fig:MR_diagram}
\end{figure}

\begin{figure}[tb]
\centering
\includegraphics[width=\columnwidth]{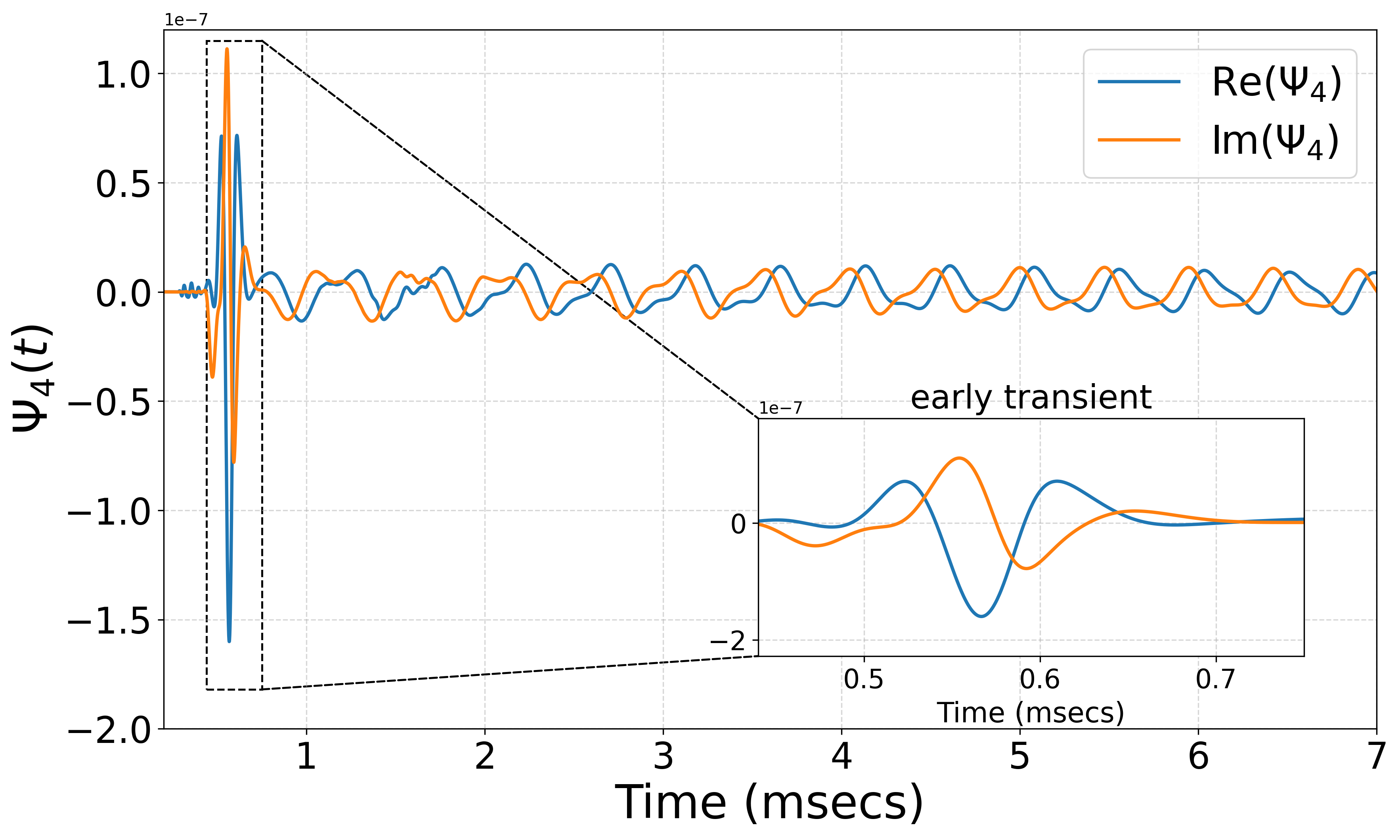}
\caption{
Gravitational-wave signal of a density-perturbed evolution of a rapidly
rotating polytrope of the B0.9 sequence ($N=1$, $K=100$, central
energy density $\rho_c = 0.89\times10^{15}\,\mathrm{g\,cm^{-3}}$), at
$\Omega/\Omega_{\rm K}=0.57$ (ratio of the polar to the equatorial coordinate radius $r_p/r_e=0.90$,
$M=1.47\,M_\odot$). The
non-rotating member of this sequence is the model BU0 of
Refs.~\cite{2006MNRAS.368.1609D,2010PhRvD..81h4055Z}. Shown are the real
and imaginary parts of the $(\ell,|m|)=(2,2)$ component of the Weyl
scalar $\Psi_4$ at $r=90\,M_\odot$. The strong early transient (dashed
box, magnified in the inset) lasts about $0.3$~ms. It contains the
$w$-mode signal together with the response of the spacetime to the
constraint violation of the initial perturbation; for this reason the
$w$-modes are extracted with a different method, from separate,
pulse-excited evolutions (Sec.~\ref{sec:wmodes} and
Appendix~\ref{app:gw_junk}). It is followed by the long-lived fluid
oscillations ($f$- and $p$-modes), which dominate the signal from
$t\simeq0.7$~ms on.
}
\label{fig:Fig2}
\end{figure}

Figure~\ref{fig:MR_diagram} displays the full set of equilibrium stellar models employed in this
study. All configurations were constructed using the \texttt{RNS} code
\cite{Stergioulas1995RNS,Stergioulas2003RotatingStars}, either standalone or interfaced with the
Einstein Toolkit. Four polytropic families are considered, characterised by the
polytropic parameters $(N=1,\,K=100)$ (B), $(N=0.746,\,K=1186)$ (II), $(N=0.62,\,K=10000)$ (T), and $(N=0.5,\,K=85000)$ (Z), and spanning
central densities in the range $\rho_c \in [0.9,\,2.7]\times 10^{15}\,\mathrm{g\,cm^{-3}}$.
Throughout this paper $\rho_c$ denotes the central \emph{energy} density, $e_c/c^2$, not the central rest-mass
density (for the B0.9 model, for instance, $e_c/c^2=0.89\times10^{15}\,\mathrm{g\,cm^{-3}}$ while the rest-mass
density is $0.79\times10^{15}\,\mathrm{g\,cm^{-3}}$). %
The number in the sequence names (B0.9, II1.8, T1.8,
Z2.7, \dots) is $\rho_c$ in units of $10^{15}\,\mathrm{g\,cm^{-3}}$.
Together, as Fig.~\ref{fig:MR_diagram} makes clear, these sequences sample the mass--radius parameter space broadly, from the softest to the stiffest configurations considered here. Overall, we have evolved $329$ stellar models. In addition, $150$ models of $16$ of these sequences were evolved with a gravitational-wave pulse as the initial perturbation, from which the $w$-modes are extracted (Sec.~\ref{sec:wmodes}), and $135$ models of $15$ sequences with the density perturbation confined to the star (Appendix~\ref{app:numerics}), so that the results rest on more than $600$ evolutions.

The models are evolved in full general relativity with the
\texttt{Einstein Toolkit} \cite{Baiotti:2004wn,Loffler2012ETK,EinsteinToolkit2025,EinsteinToolkit:2026_05} on
a Cartesian grid with five levels of fixed mesh refinement, with a
finest spacing of $\Delta x \simeq 185\,\mathrm{m}$ in the stellar
interior. We impose a $\pi$-rotation symmetry about the rotation axis
and a reflection symmetry across the equatorial plane, which exclude
odd azimuthal numbers $m$. Two kinds of evolutions are used.

For the fluid modes, oscillations are excited by adding to the
equilibrium configuration a small density perturbation, of amplitude
$10^{-4}$--$10^{-3}$ of $\rho_c$, with a nodeless radial
profile and $\sin^{2}\!\theta\cos 2\phi$ angular dependence. Since this
angular pattern is a standing one, i.e.\ an equal superposition of
$m=+2$ and $m=-2$, a single simulation excites both the co- and the
counter-rotating branch of every $|m|=2$ mode family, which is what
allows us to follow their rotational splitting simultaneously. In these
evolutions the outer boundary is at $92\,M_\odot \simeq 136\,\mathrm{km}$,
and $\Psi_4$ is extracted on coordinate spheres of radii
$60$--$90\,M_\odot$ ($90\,M_\odot \simeq 133\,\mathrm{km}$). The
perturbation is added without re-solving the constraint equations. This
leaves the response of the fluid unchanged, but the early transient of
$\Psi_4$ then contains, together with the $w$-mode signal, the response
of the spacetime to the violation of the Hamiltonian constraint
(Fig.~\ref{fig:Fig2} and Appendix~\ref{app:gw_junk}).

For this reason we extract the $w$-modes from a second set of evolutions, in which
the unperturbed star is hit by an ingoing quadrupolar gravitational-wave
packet~\cite{Teukolsky:1982nz} with the same angular pattern, so that
again both branches are excited. Here the outer boundary is at
$250\,M_\odot$ and $\Psi_4$ is extracted at $60$--$150\,M_\odot$; we
evolved \gwNruns{} models of \gwNseq{} sequences of the T, Z, B and II
families in this way (Sec.~\ref{sec:wmodes} and Appendix~\ref{app:gaussian}).

The evolution scheme, the refinement hierarchy, the explicit form of the
density perturbation and the tests of the numerical setup --- outer
boundary and extraction radius, spatial resolution and placement of the
refinement levels, time step, and an evolution of an unperturbed star
--- are collected in Appendix~\ref{app:numerics}.

For each model in these sequences, we integrate the full nonlinear dynamical equations and extract the characteristic mode frequencies --- $f$, $p_1$, $p_2$, and $w$ --- for the dominant quadrupole ($\ell=2$, $m=\pm2$) sector. The fluid-mode frequencies are obtained from complex Fourier transforms of the density multipoles inside the star and, for the great majority of the models, double-checked in the spectrum of $\Psi_4$ extracted at $r=90\,M_\odot$ (Appendix~\ref{app:extraction}), and the $w$-mode frequencies and damping times from Matrix-Pencil (MPM) \cite{Sarkar1995MatrixPencil} fits of the ringdown of $\Psi_4$ whose time window is scanned (Appendix~\ref{app:gw_extraction}).
The $f$-mode results obtained with linearized dynamical equations,
for both polytropic and realistic equations of state (EOS), have
been reported in detail elsewhere
\cite{2020PhRvL.125k1106K,2020PhRvD.102f4026K,2021FrASS...8..166K}.
In those studies, only a small number of $p$-mode sequences were
explored, and these results were not reported in the corresponding
publications. The present discussion therefore concentrates primarily
on the $p_1$- and $w$-modes. For the $p_1$-modes, we present here the
first systematic survey across rapidly rotating stellar sequences
within a fully nonlinear framework, while for the $w$-modes this work
provides, to our knowledge, the first systematic extraction from fully
nonlinear rotating-star evolutions extending up to the mass-shedding
limit.

Beyond these primary modes, the spectra of the density-perturbed evolutions contain additional components, several of them at frequencies close to sums and differences of the primary mode frequencies. We refer to these as candidate combination frequencies: establishing whether they arise from nonlinear mode coupling --- their excitation conditions, amplitude scaling, and physical interpretation --- requires a dedicated study, which is underway and will be reported separately.

A notable feature of the Einstein Toolkit infrastructure developed here is its flexibility with
respect to the initial perturbation: in principle, arbitrary combinations of $(\ell,\,m)$ and
radial eigenfunction profiles can be prescribed. In the present work we restrict ourselves to
nodeless density perturbations with $(\ell=2,\,m=\pm 2)$ angular dependence, since this harmonic
dominates both the gravitational-wave emission in binary neutron star post-merger remnants and the
dynamics of rotating core collapse.
Even under this targeted excitation, the resulting signal is rich in spectral content. Alongside the dominant $f_{(2,\pm2)}$ mode, we identify pronounced contributions from $p_{i,(2,\pm2)}$
($i=1,\ldots,5$). Axisymmetric ($m=0$) oscillations are present as well; they are excited by the
evolution of the equilibrium initial data on the grid rather than by the imposed perturbation
(Appendix~\ref{app:control}), and we do not attach mode labels to them.

Notably, the early part of $\Psi_4$ in the density-perturbed evolutions is a short, strong transient (Fig.~\ref{fig:Fig2}). It contains the $w$-mode signal together with the response of the spacetime to the constraint violation of the initial data. For the nonrotating B0.9 model the Fourier transform of the transient reproduces the $w$-mode frequency of linear theory to better than $1\%$. Along the B sequence, however, the frequency of the transient grows with the compactness, up to $16\%$ above the linear value for B2.1, and it also depends on the perturbation that excites it (Appendix~\ref{app:gw_junk}). For this reason we extract the $w$-modes with a different method, from the pulse-excited evolutions. Recently, in test simulations for gauge-invariant gravitational-wave signal extraction, the presence of $w$-modes has been verified \cite{2026PhRvD.113f4036F}.
To our knowledge, this is the first systematic extraction of rotating $w$-modes from time evolutions in full GR, extending previous perturbative calculations to rotation rates up to mass shedding.
 A representative waveform of a density-perturbed evolution is shown in
Fig.~\ref{fig:Fig2} for a rotating model of the B0.9 sequence.

\section{Spacetime Modes : $w$-modes} \label{sec:wmodes}

The density perturbation that we use for the fluid modes (Appendix~\ref{app:perturbation}) is not suited to the
$w$-modes: since the constraints are not re-solved, the early $\Psi_4$ transient that it produces contains, together
with the $w$-mode signal of the star, the response of the spacetime to the violation of the Hamiltonian constraint,
and in general the two cannot be separated (Appendix~\ref{app:gw_junk}). We therefore extract the $w$-modes with a
different method, from a separate set of evolutions, in which the unperturbed star is hit by an incoming
$\ell=2$ Gaussian gravitational-wave packet. The packet excites both $w$-mode branches; the modes are extracted from
the ringdown of $\Psi_4^{22}$ with a matrix-pencil fit whose window start is scanned, and a mode is accepted only if
its frequency stays on a plateau as the window moves. The method and its tests are described in
Appendix~\ref{app:gaussian}.

\begin{figure}[ht]
    \centering
    \includegraphics[width=\columnwidth]{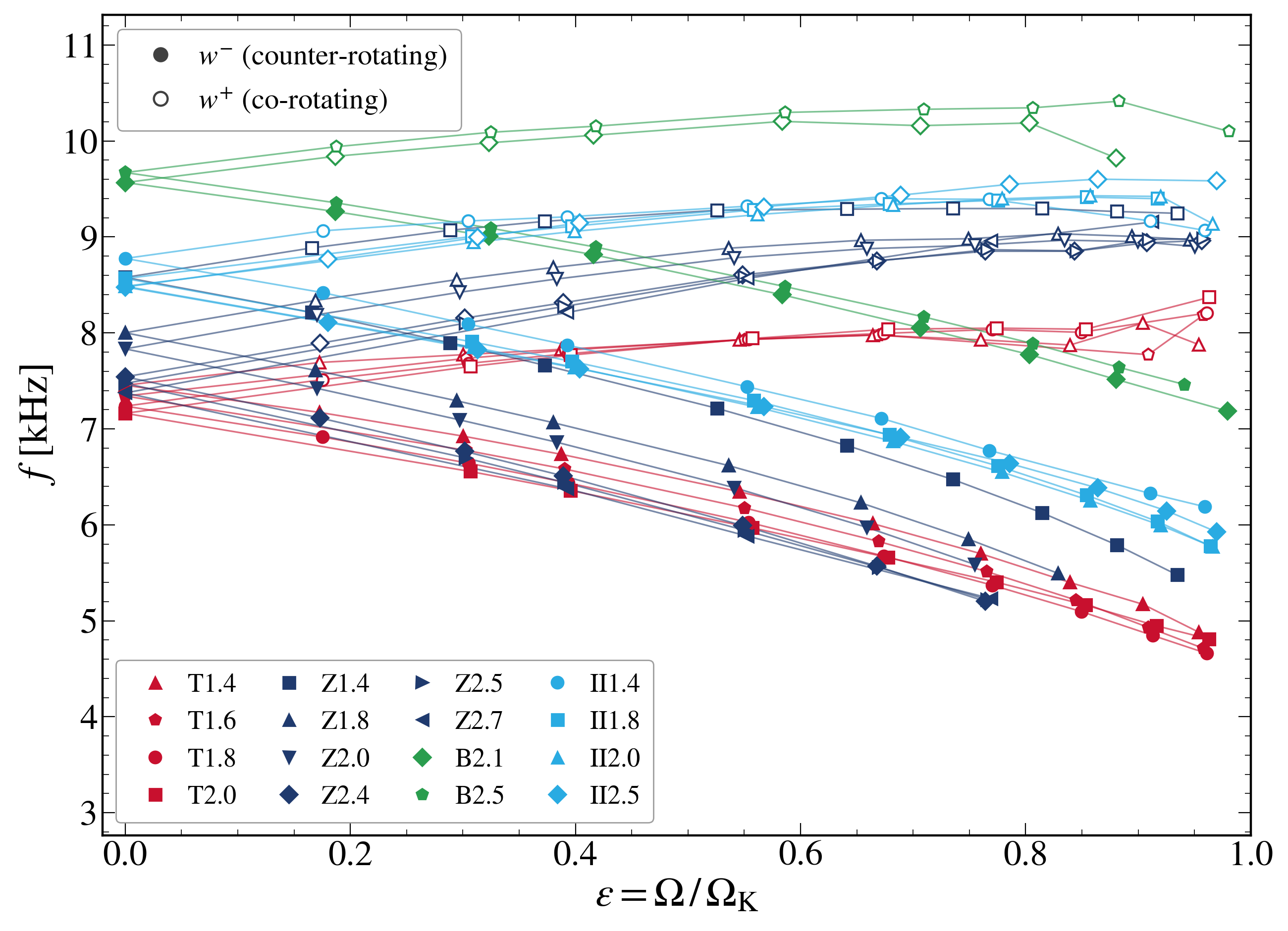}
\caption{The $\ell=2\,,\,m=\pm2$ $w$-mode frequencies $f$ (in kHz) as a function of
$\varepsilon=\Omega/\Omega_{\rm K}$ for the \gwNseq{} sequences evolved with a Gaussian gravitational-wave pulse
(Appendix~\ref{app:gaussian}), colour-coded according to the equation of state. Filled symbols denote the
counter-rotating branch ($w^-$), open symbols the co-rotating branch ($w^+$); thin lines connect the models of a
sequence, starting from the non-rotating value at $\varepsilon=0$. Only values that pass the plateau criteria of
Appendix~\ref{app:gw_extraction} are shown. The $w^-$ frequencies decrease with increasing rotation, to about
\gwFMMin~kHz, whereas the $w^+$ frequencies increase, to at most \gwFPMax~kHz.}
    \label{fig:w_freq_kHz}
\end{figure}

The $\ell = 2$ $w$-mode frequencies of the co- and counter-rotating branches are shown in
Fig.~\ref{fig:w_freq_kHz} as a function of the normalized rotation rate, $\varepsilon=\Omega/\Omega_{\rm K}$, for
the \gwNseq{} sequences of the T, Z, B and II families that we evolved in this way. The counter-rotating branch
($w^-$, filled markers) decreases monotonically with increasing rotation rate, whereas the co-rotating branch ($w^+$,
open markers) increases, reflecting the growing rotational splitting between the two branches. In the
non-rotating limit the frequencies lie between \gwFzeroMin{} and \gwFzeroMax~kHz; near the Keplerian limit $w^-$
falls to about \gwFMMin~kHz, while $w^+$ rises to at most \gwFPMax~kHz.

The non-rotating frequencies agree with linear perturbation theory~\cite{1992MNRAS.255..119K} to better than
\gwLinDfMax\% (rms \gwLinDfRms\%), and the damping times to about \gwLinDtRms\% (Table~\ref{tab:gw_nonrot}). The
frequencies are the same at extraction radii between $70$ and $150\,M_\odot$ to within $0.05$~kHz, and they do not
depend on the pulse as long as its spectrum reaches the mode ($0.1$--$1.7\%$ for $w^-$, $0.1$--$3.4\%$ for $w^+$,
Table~\ref{tab:gw_pulse}), whereas fits of the vacuum packet on the same windows show no plateau. A change of the
grid spacing by a factor $1.56$ changes the frequencies by at most $0.2\%$ and the damping times by $0.7$--$4\%$
(Table~\ref{tab:gw_res}). For the two least compact sequences, B0.9 and B1.4 ($Q\lesssim0.8$), the mode decays on
the time scale of the pulse and cannot be separated from it; they are not included.

The dependence of the $w$-mode frequencies on stellar compactness is
also evident across the different stellar sequences. Despite the
substantially different polytropic equations of state considered here
(see Fig.~\ref{fig:MR_diagram}), models of comparable compactness
exhibit similar $w$-mode frequencies and rotational trends. This
confirms that the $w$-mode spectrum is governed primarily by the
stellar compactness, while the detailed equation of state plays a
secondary role, in agreement with previous studies of spacetime
oscillations.

The non-rotating eigenfrequencies provide an additional consistency
check through their excellent agreement with the asteroseismological
relation
\begin{equation}
R f = \alpha + \beta \left(\frac{M}{R}\right),
\label{eq:wmode_scaling}
\end{equation}
proposed in Ref.~\cite{1998MNRAS.299.1059A}. Motivated by the success
of this normalization for non-rotating stars, we adopt a similar
scaling in the following asteroseismological analysis of the rotating
models.

\subsection{$w$-mode asteroseismology}

We consider the $w$-mode frequencies $f_\varepsilon^{\pm}$ of rotating polytropic
neutron star models, extracted for the counter-rotating ($w^-$) and co-rotating
($w^+$) branches as a function of the rotation parameter
$\varepsilon = \Omega/\Omega_{\rm Kepler}$,
for the \gwNseq{} sequences of Fig.~\ref{fig:w_freq_kHz}.

Each frequency is normalized by its non-rotating ($\varepsilon=0$) counterpart for the
same sequence, $R_0$ and $f_0$, and by the instantaneous equatorial radius $R_\varepsilon$,
giving the dimensionless ratio $R_\varepsilon f_\varepsilon^{\pm}/(R_0 f_0)$ used throughout. In order to constrain
the spread of the samples and to include the effect of the varying compactness as a function of $\varepsilon$ we
added a new term $C_\varepsilon/C_0$ raised to the power $n_\pm = n_0 \pm n_1$. In this way we constructed a
functional that fits  to the data quite well
\begin{equation}
    \tilde{\mathcal{Y}}^{\pm}_\varepsilon
        \equiv \tilde{R}\,\tilde{f}^{\,\pm}\,\tilde{C}^{\,n_\pm}
        = 1 + \mathcal{A}(\varepsilon) \pm \mathcal{B}(\varepsilon)\,,
    \label{eq:wmode_Ytil}
\end{equation}
where $\tilde{R}=R_\varepsilon/R_0$, $\tilde{f}=f_\varepsilon/f_0$,
$\tilde{C}=C_\varepsilon/C_0$, and the upper and lower signs refer to the
co-rotating ($w^+$) and counter-rotating ($w^-$) branches,
respectively. The compactness exponent is $n_\pm = n_0 \pm n_1$
with $n_0 = 1.65$ and $n_1 = -2.0$, so that $n(w^-)=3.65$ and
$n(w^+)=-0.35$. %
These exponents are also optimal for the present data: freeing them lowers $\sigma_{\rm rms}$ by only $0.001$.

The two functions $\mathcal{A}(\varepsilon)$ and
$\mathcal{B}(\varepsilon)$ encode the mean rotational shift
(centroid) and the branch splitting, respectively. Their functional
form is not arbitrary: since reversing the sense of rotation must
interchange the two branches,
$\tilde{\mathcal{Y}}^{\pm}(\varepsilon)
= \tilde{\mathcal{Y}}^{\mp}(-\varepsilon)$, the centroid
$\mathcal{A}$ has to be an even and the splitting $\mathcal{B}$ an odd
function of $\varepsilon$. Imposing this symmetry from the outset we
take
\begin{equation}
    \mathcal{A}(\varepsilon) = \gwATwoR\,\varepsilon^{2}
                                 \gwAFourRS\,\varepsilon^{4}\,,
  \quad  \mathcal{B}(\varepsilon) = \gwABOneR\,\varepsilon
                                 \gwABThreeRS\,\varepsilon^{3}\,.
    \label{eq:wmode_fit_coeff}
\end{equation}
Fitting Eq.~\eqref{eq:wmode_Ytil} simultaneously to the \gwNM{} $w^-$
and \gwNP{} $w^+$ values of the \gwNseq{} sequences
(T-, Z-, B-, and II-families) yields a  fit quality for $w^-{:}$  $\mathcal{R}^2 = \gwRsqM\,,\, \sigma_{\rm rms} =
\gwRmsM$ and for $w^+{:}$\, $\mathcal{R}^2 = \gwRsqP\,,\,\sigma_{\rm rms} = \gwRmsP$\,
(Table~\ref{tab:symm_fits}; the $1\sigma$ uncertainties of the coefficients are $0.007$--$0.017$).
We stress that the parity constraint costs nothing in accuracy --- a
general cubic in $\varepsilon$ for both $\mathcal{A}$ and
$\mathcal{B}$, with the same number of free parameters but no
definite parity, fits the data no better --- while it guarantees that
the two branches merge smoothly at $\varepsilon=0$ and that the
fitted coefficients retain a direct physical meaning.

The centroid shift is small over the whole range of rotation rates, $\mathcal{A}\lesssim0.06$, and consistent with
zero for $\varepsilon\lesssim0.5$ ($a_2=\gwATwo\pm\gwATwoerr$). The two branches are therefore displaced nearly
symmetrically about the non-rotating value, by $\pm\mathcal{B}\approx\pm\gwABOneR\,\varepsilon$ at small rotation
rates; the cubic term makes the splitting grow faster for $\varepsilon\gtrsim0.6$.

\begin{figure}[ht!]
\centering
\includegraphics[width=\columnwidth]{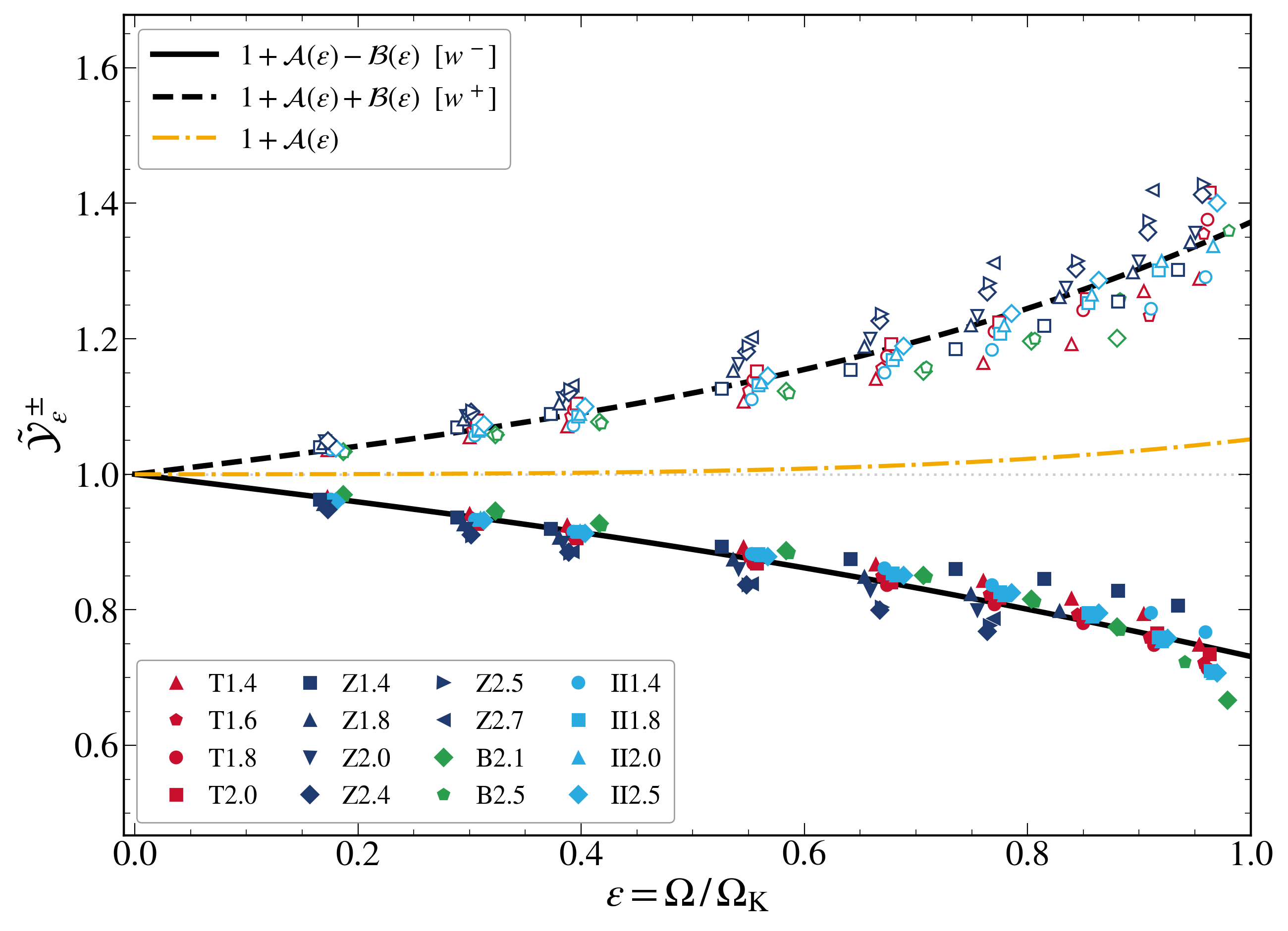}
\caption{Rescaled $w$-mode observable ${\cal {\tilde Y}}_\varepsilon^{\pm}$ as a function of
the rotation parameter $\varepsilon=\Omega/\Omega_{\rm K}$, for the \gwNseq{} sequences of
Fig.~\ref{fig:w_freq_kHz}. Filled symbols denote the counter-rotating branch $w^-$;
open symbols denote the co-rotating branch $w^+$. The dotted
line marks the non-rotating reference. The solid and dashed black lines
    show the purely $\varepsilon$-dependent universal fits of Eq.~\eqref{eq:wmode_Ytil}
   with the coefficients of
    Table~\ref{tab:symm_fits}, while the
    golden dash-dotted line shows
    $1+\mathcal{A}(\varepsilon)$.}
\label{fig:final9}
\end{figure}

From Figs.~\ref{fig:w_freq_kHz} and \ref{fig:final9} it is evident that rotation lowers the counter-rotating
frequency by up to \gwFFMabs\% and raises the co-rotating one by up to \gwFFPabs\%. Therefore, once the stellar spin is
known, the search for excited $w$-modes can be confined to the corresponding frequency band.

The scatter about the fit grows with $\varepsilon$, mainly for $w^+$: the co-rotating mode decays faster than the
counter-rotating one ($\tau^+\simeq\gwTauPMin$--$\gwTauPMax\,\mu$s against up to \gwTauMMax~$\mu$s for $w^-$), so
that its plateau is shorter and its frequency less certain (Appendix~\ref{app:gw_extraction}). The $w^+$ values that
fail our plateau criteria (\gwNplusBad{} of \gwNrot{}) and the two least compact B sequences are not used.

We also note that the B family, corresponding to the softest
polytropic models considered here, is disfavoured by current
observational constraints on neutron-star structure. Nevertheless,
we deliberately retain this family in our analysis because it has
been widely used in earlier studies and therefore provides a useful
reference for validating and comparing our results. In addition,
the B models generally produce some of the largest deviations from
the fitted relations, so their inclusion provides a stringent test
of the robustness of the proposed universal relations and broadens
the range of stellar configurations over which the fitting formulae
are assessed.

\subsection{Damping of the $w$-modes}
\label{sec:wdamping}

Unlike the fluid modes, the $w$-modes are oscillations of the spacetime
itself, damped by the very radiation that they emit. They are
consequently short lived: in the non-rotating stars
$\tau_0\simeq\gwTzeroMin$--$\gwTzeroMax\,\mu$s, so that the quality factor
\begin{equation}
    Q = \pi f \tau \simeq \gwQzeroMin - \gwQzeroMax
    \label{eq:Qfactor}
\end{equation}
is of order unity and the mode completes only a fraction of a period within one $e$-folding time. In this respect the
$w$-modes resemble the quasinormal ringdown of a black hole rather than the long-lived fluid
oscillations of the same star. %

\begin{figure}[ht!]
\centering
\includegraphics[width=\columnwidth]{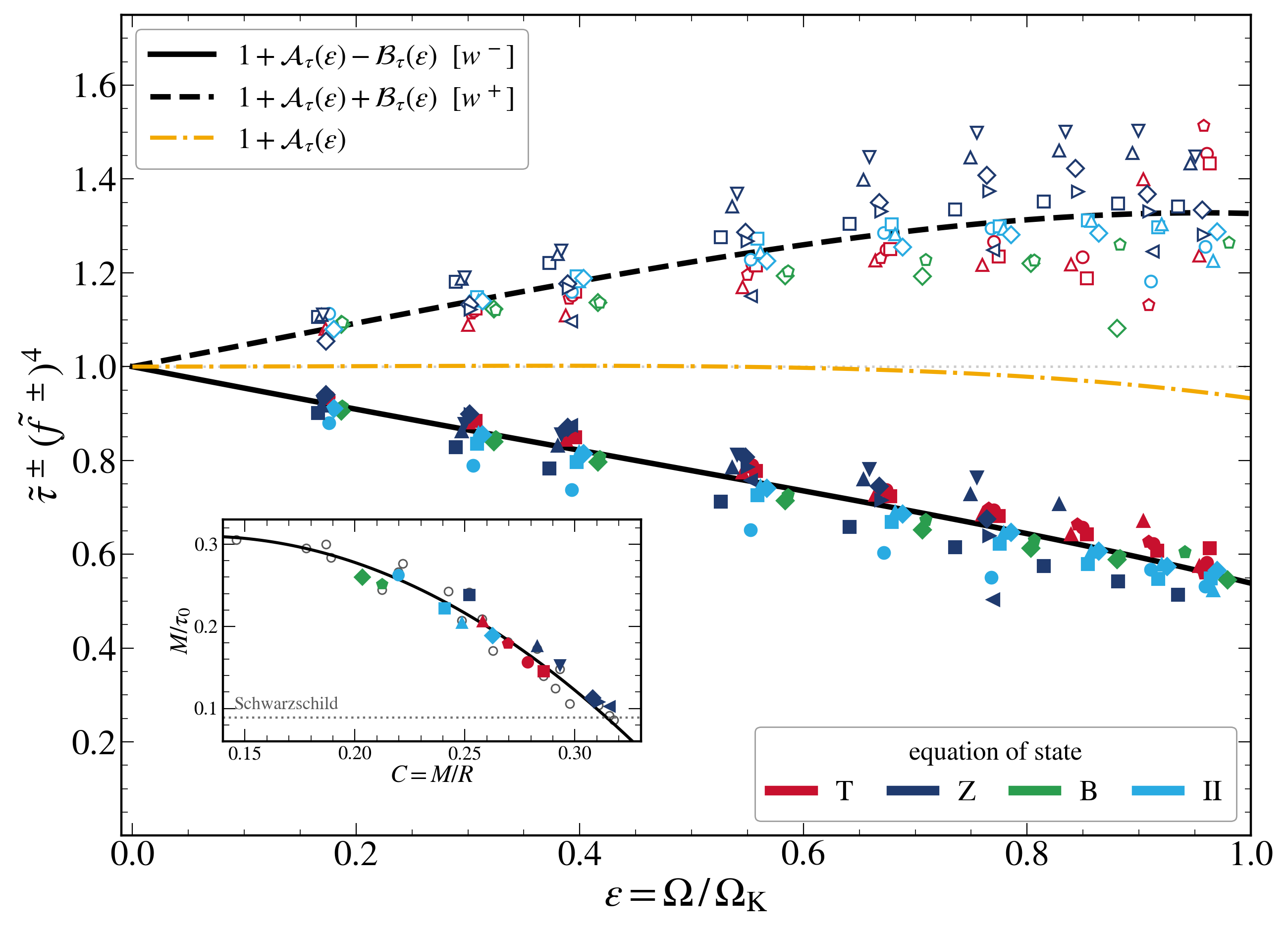}
\caption{Rescaled damping times $\tilde\tau^{\pm}(\tilde f^{\pm})^4$ of the $w$-modes as a function of
$\varepsilon=\Omega/\Omega_{\rm K}$ (filled: $w^-$, open: $w^+$; the colour gives the equation of state (lower
right legend), the symbol the sequence, as in Fig.~\ref{fig:final9}). The solid and
dashed black lines show the fit of Eq.~\eqref{eq:wmode_taufit}, the golden dash-dotted line $1+\mathcal{A}_\tau$.
Inset: $M/\tau_0$ of the
non-rotating stars against the compactness, pulse-excited runs (symbols) and linear perturbation code (open circles),
with the fit of Eq.~\eqref{eq:gw_gC_main}; the dotted line marks the Schwarzschild value $M\omega_I=\gwSchwI$
($\omega_I=1/\tau$, Sec.~\ref{sec:wkerr}).}
\label{fig:wmode_tau}
\end{figure}

Rotation changes this picture for the counter-rotating branch. As $w^-$ moves to lower frequencies its damping time
grows, up to \gwTTMMax{} times $\tau_0$ near the Keplerian limit ($\tau^-\leq\gwTauMMax\,\mu$s, $Q^-\leq\gwQMMax$),
while the co-rotating mode stays short lived ($\tau^+\simeq\gwTauPMin$--$\gwTauPMax\,\mu$s,
$Q^+\simeq\gwQPMin$--$\gwQPMax$). Empirically, most of this change is tied to the shift of the mode
frequency: rescaling the damping time with the fourth power of the frequency brings both branches close to a single
curve (a free exponent gives $\gwTkFree$; Appendix~\ref{app:gw_results}),
\begin{equation}
    \tilde\tau^{\pm}\big(\tilde f^{\pm}\big)^4 = 1 + \mathcal{A}_\tau(\varepsilon) \pm \mathcal{B}_\tau(\varepsilon)\,,
    \qquad \tilde\tau=\tau/\tau_0\,,
    \label{eq:wmode_taufit}
\end{equation}
with $\mathcal{A}_\tau=\gwTATwo\,\varepsilon^2\gwTAFourS\,\varepsilon^4$ and
$\mathcal{B}_\tau=\gwTABOne\,\varepsilon\gwTABThreeS\,\varepsilon^3$ (relative rms $\gwTRmsM\%$ for $w^-$ and
$\gwTRmsP\%$ for $w^+$; Fig.~\ref{fig:wmode_tau} and Appendix~\ref{app:gw_results}).
The non-rotating damping
time itself follows from the compactness alone,
\begin{equation}
    \frac{M}{\tau_0} = \gwGzero + \gwGone\,C - \gwGtwo\,C^2\,,
    \label{eq:gw_gC_main}
\end{equation}
to $\gwGrms\%$ for the linear models of all our sequences (inset of Fig.~\ref{fig:wmode_tau}).
Alternatively, the one-constant relation $1/\tau_0\simeq0.18\,GMR^2\omega_0^4/c^5$ with $\omega_0=2\pi f_0$, which,
since $M\omega_0$ hardly varies, amounts to $M/\tau_0\propto C^{-2}$, reproduces the damping
times of the 74 models of Ref.~\cite{1998MNRAS.299.1059A} (12 equations of state) to $7.5\%$ and those of our linear
models to $10\%$.
Together with
Eq.~\eqref{eq:wmode_Ytil}, Eqs.~\eqref{eq:wmode_taufit} and \eqref{eq:gw_gC_main} give the frequency and damping time
of both branches from the mass, radius and rotation rate of the star.

A signal damped on a timescale $\tau$ has a Lorentzian profile of width $\Delta f = 1/(\pi\tau) = f/Q$, so that for
$Q\sim1$ the intrinsic linewidth is comparable to the frequency itself; a single Fourier transform of the transient
therefore gives a broad feature, and the mode frequency is better determined by fits of the decaying signal whose
stability against the choice of the window is checked, as done here.

The same argument applies \emph{a fortiori} to the $w_{II}$-modes,
whose damping times are shorter still
\cite{1993PhRvD..48.3467L,Kokkotas:1995av,1999LRR.....2....2K}.
Although several higher $w$-mode overtones can be identified in our
waveforms, these modes are hidden and decay before a sufficiently clean segment of
signal can be isolated, and their extraction is in practice not
feasible.

\subsection{Comparison with the Kerr black hole}
\label{sec:wkerr}

\begin{figure}[ht!]
\centering
\includegraphics[width=\columnwidth]{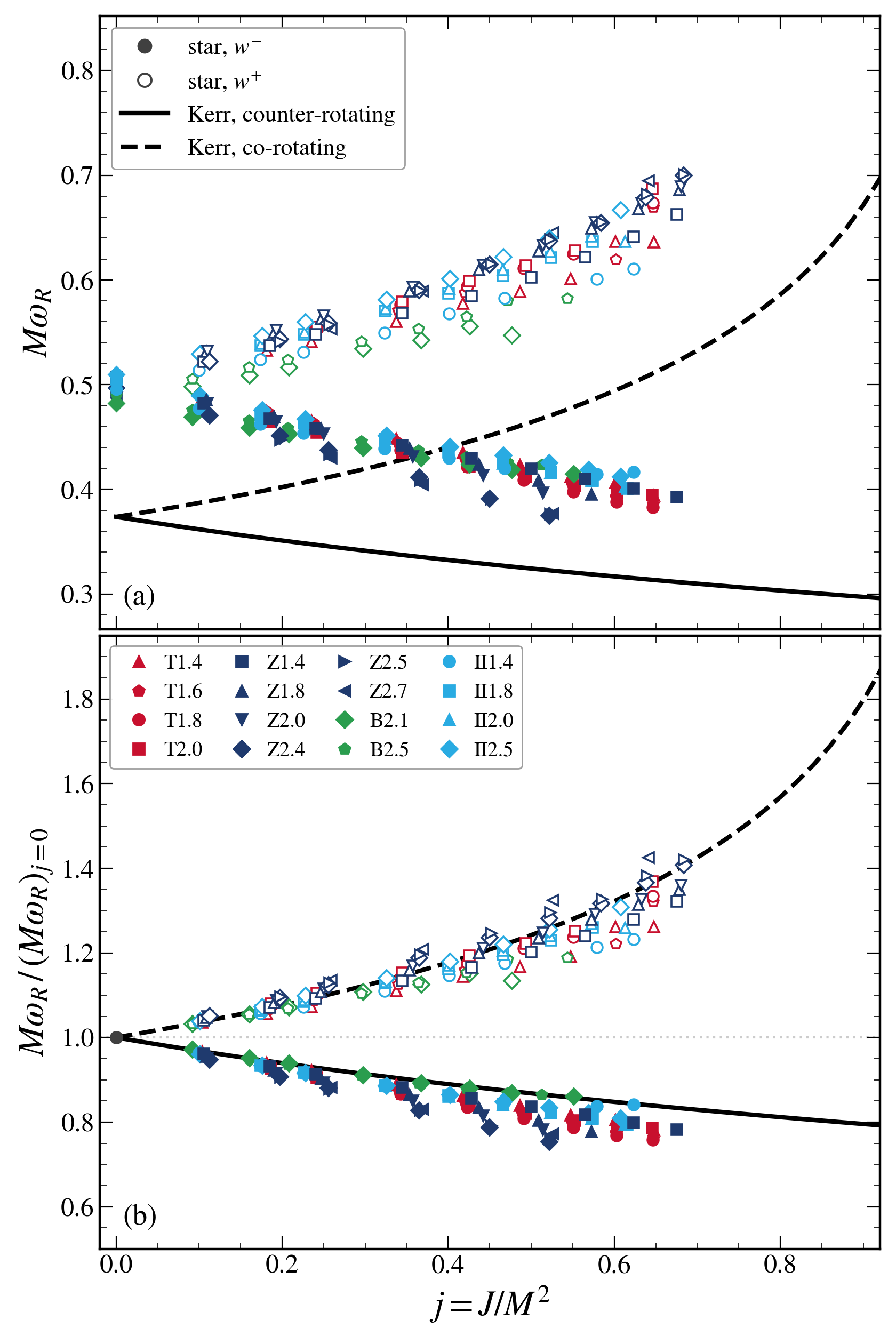}
\caption{Frequencies of the $w$-modes of the rotating stars compared with the fundamental $\ell=m=2$ quasinormal
mode of a Kerr black hole of the same mass and angular momentum, as functions of $j=J/M^2$: (a) $M\omega_R$, with $M$
the gravitational mass of the rotating star; (b) the same divided by its value at $j=0$, for the stars that of the
non-rotating member of the sequence, for Kerr the Schwarzschild value. Filled symbols: $w^-$, open symbols: $w^+$
(symbols as in Fig.~\ref{fig:final9}); in panel (a) the points at $j=0$ are the non-rotating stars. Solid line:
counter-rotating, dashed line: co-rotating Kerr mode.}
\label{fig:wmode_kerr}
\end{figure}

We compare the $w$-modes with the fundamental $\ell=m=2$ quasinormal mode of a Kerr black hole of the same mass $M$
and angular momentum $J$, computed with well established methods~\cite{Leaver:1985ax, 1990PhRvD..41..374S, 1991CQGra...8.2217K}; for the stars, $j=J/M^2\leq\gwJmax$ (frequencies in Fig.~\ref{fig:wmode_kerr}).
As is customary for black holes, we compare the complex angular frequencies
$\omega=\omega_R+i\,\omega_I$, with $\omega_R=2\pi f$ and $\omega_I=1/\tau$, in the dimensionless form $M\omega$
($G=c=1$).
In the non-rotating limit the
$w$-mode oscillates faster than the Schwarzschild mode, $M\omega_R=\gwMwZeroMin$--$\gwMwZeroMax$ against
$\gwSchwR$, and it is also damped faster, $M/\tau_0=M\omega_I=\gwMtZeroMin$--$\gwMtZeroMax$ against $\gwSchwI$
(inset of Fig.~\ref{fig:wmode_tau}).
The damping rate decreases with compactness, and Eq.~\eqref{eq:gw_gC_main} reaches the Schwarzschild value at
$C\simeq\gwCcross$ (the linear value for Z2.7, $C=0.316$, is $0.092$). Because of the higher frequency the quality
factors, $Q_0=\gwQzeroMin$--$\gwQzeroMax$, approach the Schwarzschild value $\gwSchwQ$ already earlier and exceed it
for the most compact models.

With rotation, the frequencies of both objects split in the same sense: the counter-rotating mode moves down and the
co-rotating mode up (Fig.~\ref{fig:wmode_kerr}a), although the splitting of the stellar modes is larger at the same $j$
($M\omega_R=\gwMwRMMin$ and $\gwMwRPMax$ at $j\simeq\gwJmax$, against $\gwKerrRret$ and $\gwKerrRpro$ for Kerr). The
damping, however, behaves in the opposite way. For the black hole $\omega_I$ changes little with spin, and it is the
co-rotating mode that becomes long lived ($Q$ rises from $\gwSchwQ$ to $\gwKerrQpro$ at $j=\gwJmax$, while the
counter-rotating $Q$ falls to $\gwKerrQret$). For the star the long-lived branch is the counter-rotating one:
$M\omega_I$ of $w^-$ falls to $\gwMwIMMin$, half the Kerr value, and $Q^-$ rises to $\gwQkMMax$, whereas the
damping time of $w^+$ stays at or below $\tau_0$ ($\tilde\tau^+=\gwTTPMin$--$\gwTTPMax$), so that $M\omega_I$ of $w^+$ grows to
$\gwMwIPMax$ and $Q^+=\gwQkPMin$--$\gwQkPMax$. The damping of the stellar $w$-modes is thus tied to their own frequency,
as in the empirical relation of Eq.~\eqref{eq:wmode_taufit}, whereas the Kerr damping
rate depends only weakly on the frequency of the mode.

Most of the difference in the frequencies is, however, already present without rotation. Dividing $M\omega_R$ by its
value at $j=0$ removes it, and the stellar frequencies then follow the Kerr curves closely
(Fig.~\ref{fig:wmode_kerr}b): for all $\gwNormN$ values the rms deviation from the Kerr curve is $\gwNormRmsP\%$ for
$w^+$ and $\gwNormRmsM\%$ for $w^-$, with the stars on average $\gwNormMeanP\%$ and $\gwNormMeanM\%$ below it, and at
$j\simeq\gwNormJref$ the ratios are $\gwNormMedP$ and $\gwNormMedM$ against $\gwNormKerrP$ and $\gwNormKerrM$ for Kerr.
A fit of the form $1+a_2j^2\pm(b_1j+b_3j^3)$ over the same range of $j$ gives the linear splitting coefficient
$b_1=\gwNormBOne$ for the stars and $\gwNormBOneKerr$ for Kerr. For the stars the reference is the non-rotating member
of the sequence, whose mass is up to $\gwNormMgrow\%$ smaller than that of the rotating models; since $M\omega_R$ of the
non-rotating stars hardly depends on the compactness, this is practically the same as normalising by a non-rotating
star of the same mass.

For the black hole the splitting is a frame-dragging effect: in the eikonal limit the mode frequency is $m$ times the
angular velocity of the circular photon orbit~\cite{Cardoso:2008bp}, which for slow rotation gives
$\delta(M\omega_R)=2mj/27$, the dragging of inertial frames at the light ring $r=3M$; for $\ell=2$ the exact slope at
small $j$ is $\gwKerrEikPct\%$ smaller. The $w$-modes involve hardly any fluid motion, and the close agreement suggests
that their splitting, too, is set mainly by the angular momentum of the spacetime rather than by the rotation of the
fluid. In line with this, $j$ orders the stellar frequencies better than $\varepsilon$: about a cubic fit,
$M\omega_R/(M\omega_R)_{j=0}$ scatters by $\gwScatJMin$--$\gwScatJMax\%$ as a function of $j$ and by
$\gwScatEMin$--$\gwScatEMax\%$ as a function of $\varepsilon$. The agreement is not exact, and the deviations depend on
the compactness. For the runs with $j>0.3$, the mean of the two branches lies $\gwNormCentMin$--$\gwNormCentMax\%$
below the Kerr value in every sequence, while the splitting $\omega_R^+-\omega_R^-$ grows with $C$ (correlation
coefficient $\gwNormSplitCorr$), from $\gwNormSplitLo\%$ below that of Kerr for \gwNormSeqLo\ ($C=\gwNormCLo$) to
$\gwNormSplitHi\%$ above it for \gwNormSeqHi\ ($C=\gwNormCHi$).

\begin{figure}[ht!]
\centering
\includegraphics[width=\columnwidth]{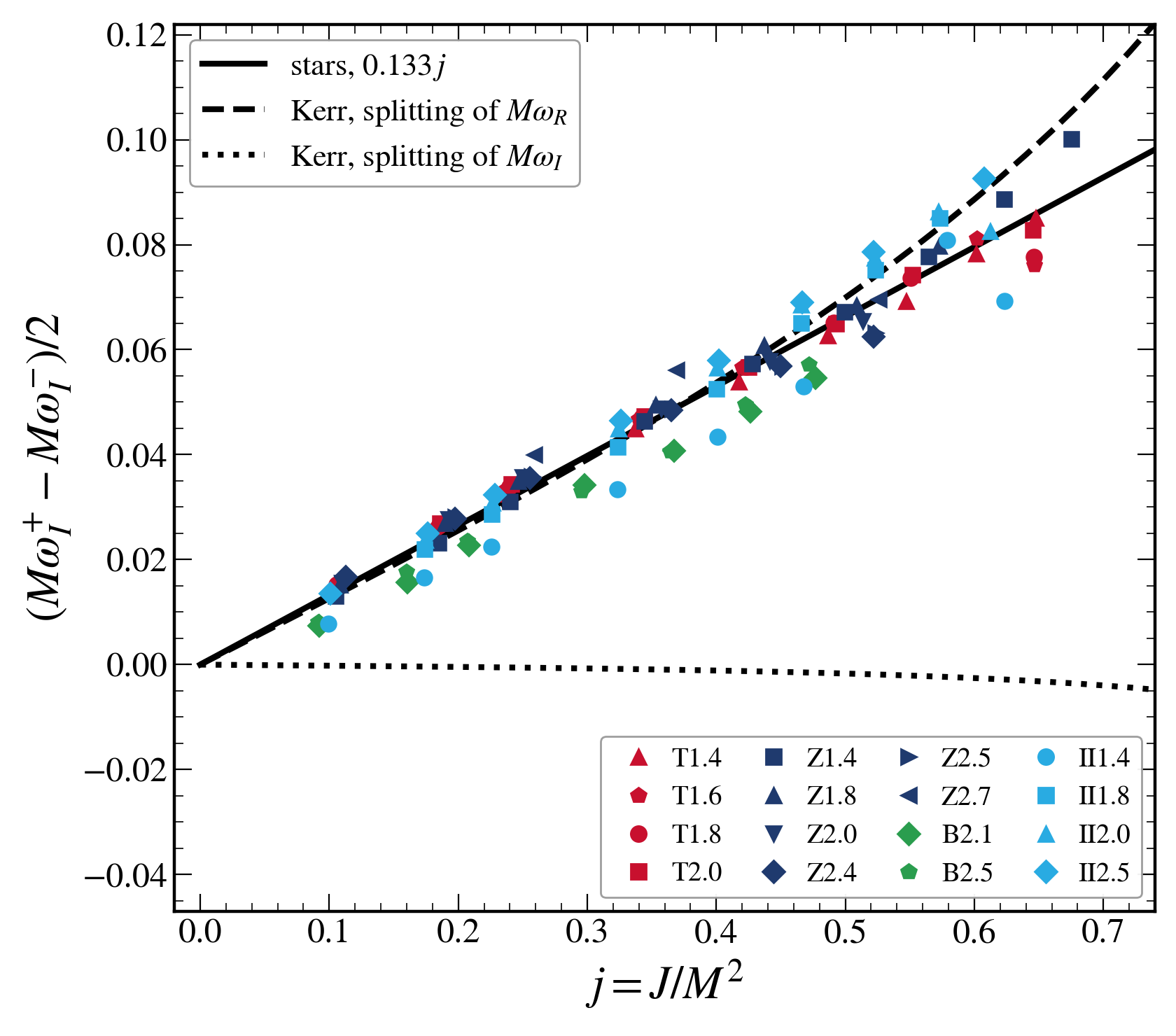}
\caption{Half the difference of the damping rates of $w^+$ and $w^-$ for the $\gwDsN$ rotating models in which both
branches are extracted, as a function of $j=J/M^2$ (symbols as in Fig.~\ref{fig:final9}), with
Eq.~\eqref{eq:wmode_dampsplit} (solid line). Dashed line: half the difference of the \emph{frequencies} $M\omega_R$
of the co- and counter-rotating $\ell=|m|=2$ Kerr modes; dotted line: half the difference of their damping rates.}
\label{fig:wmode_dampsplit}
\end{figure}

The damping rates do not follow the Kerr curves in this way: $M\omega_I/(M\omega_I)_{j=0}$ scatters by
$\gwDsScatIM\%$ ($w^-$) and $\gwDsScatIP\%$ ($w^+$) about a cubic in $j$, against $\gwScatJMin\%$ for the frequencies,
because the non-rotating value itself varies by a factor $\gwDsIFac$ with the compactness. A simple relation appears,
however, when the two branches of the same star are combined (Fig.~\ref{fig:wmode_dampsplit}). For the $\gwDsN$ models
in which both modes are extracted, half the difference of the two damping rates is proportional to the angular
momentum,
\begin{equation}
  \tfrac{1}{2}\left(M\omega_I^{+}-M\omega_I^{-}\right) = \beta_I\, j\,, \qquad \beta_I = \gwDsBeta\pm\gwDsBetaErr\,,
  \label{eq:wmode_dampsplit}
\end{equation}
up to the largest spin of our models, $j=\gwDsJmax$, without a cubic term. The coefficient is the same for all
equations of state and compactnesses: the values of the individual sequences lie between $\gwDsSeqMin$ and
$\gwDsSeqMax$, with a spread of $\gwDsSpread\%$, whereas the same splitting in units of the non-rotating damping rate
varies by a factor of $\gwDsNormFac$. The relevant variable is $j$: in terms of $\Omega/\Omega_{\rm K}$ or of
$M\Omega$ the spread of the coefficients is $\gwDsSpreadEps\%$. Eq.~\eqref{eq:wmode_dampsplit} coincides with the
rotational splitting of the \emph{frequency} of the Kerr mode,
$\tfrac{1}{2}(M\omega_R^{+}-M\omega_R^{-})=\gwDsKerrLo\,j$ for slow rotation and $\gwDsKerrHi\,j$ at $j=0.7$
($4j/27=0.148\,j$ in the eikonal limit): for $j\le0.5$ the stellar values lie on the Kerr curve to $\gwDsKerrOn\%$ on
average, and $\gwDsKerrBelow\%$ below it for larger spins. The damping rates of the two Kerr modes, in contrast,
differ by less than $\gwDsKerrI\,j$. For the frequencies of the stars the corresponding splitting grows with the
compactness, $\tfrac{1}{2}(M\omega_R^{+}-M\omega_R^{-})=\gwDsFreqB\,j\,C_0$, with a spread of $\gwDsFreqSpread\%$
between the sequences.

\subsection{Detectability}

The detection of these high-frequency signals is beyond the
capabilities of current ground-based gravitational-wave detectors.
Rotation, however, works in our favour: as
Figs.~\ref{fig:w_freq_kHz} and~\ref{fig:final9} show, the
counter-rotating branch is shifted downwards by up to \gwFFMabs\%, reaching
$\simeq \gwFMMin$~kHz close to the Keplerian limit and thus moving towards
the more sensitive part of the band of the next generation of
observatories. The Einstein Telescope (ET) and Cosmic Explorer (CE),
with arm lengths of  $10$--$40$~km, are expected to provide
substantially improved sensitivity over a considerably broader
frequency range, and according to \cite{2026APSOS...100121T} they
should be capable of detecting the $w$-mode signal from neutron stars
rotating at $\Omega/\Omega_{\rm K}\gtrsim0.5$. Such rotation rates are
a conservative estimate for neutron stars formed in core-collapse
supernovae or in binary neutron-star mergers.
Still, the actual detectability will depend on the excitation
efficiency, the energy deposited in the mode, and the source distance;
under the assumptions of Ref.~\cite{2026APSOS...100121T}, signals from
Galactic sources would remain within reach.
The growth of the damping time of $w^-$ with rotation (Sec.~\ref{sec:wdamping}) works in the same direction: near the
Keplerian limit the counter-rotating mode rings up to \gwTTMMax{} times longer than in the non-rotating star.

\section{Fluid $f$- and $p$-modes} \label{sec:fluid}

The $f$- and $p$-modes are pressure-restored oscillations which, in the
case of non-rotating neutron stars, have relatively high frequencies:
for the models considered here $1.6$--$2.4$~kHz for the $f$-mode and
$3.6$--$6.4$~kHz for the first pressure mode (the $p_1$-mode). Higher
overtones appear at even larger frequencies, with mode-to-mode
separations of the order of $2$--$4$~kHz. At first sight these high
frequencies suggest that the $p$-modes are of limited relevance for the
present generation of gravitational-wave detectors.

\begin{figure}[!tb]
\centering
\includegraphics[width=0.97\columnwidth]{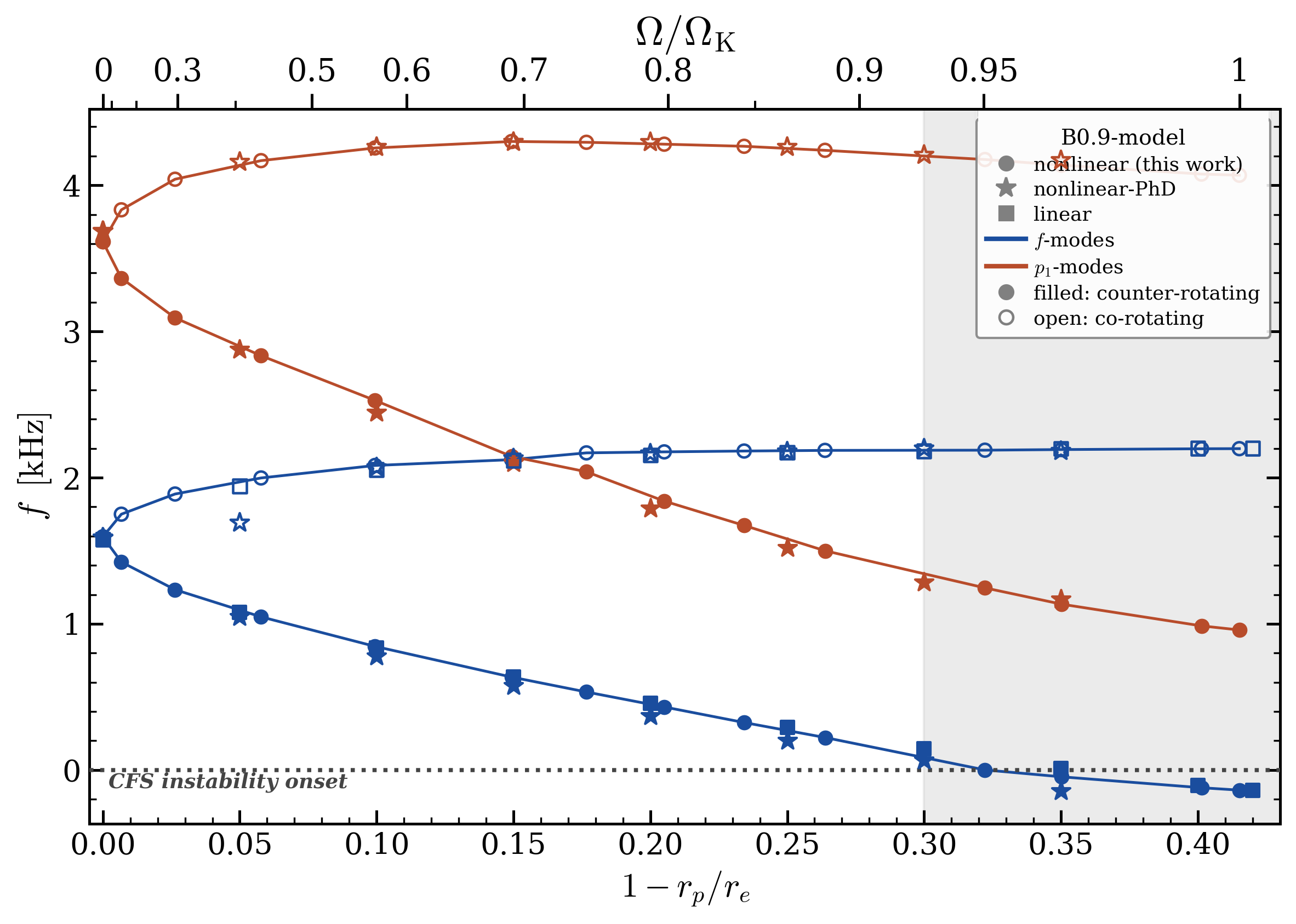}
\includegraphics[width=\columnwidth]{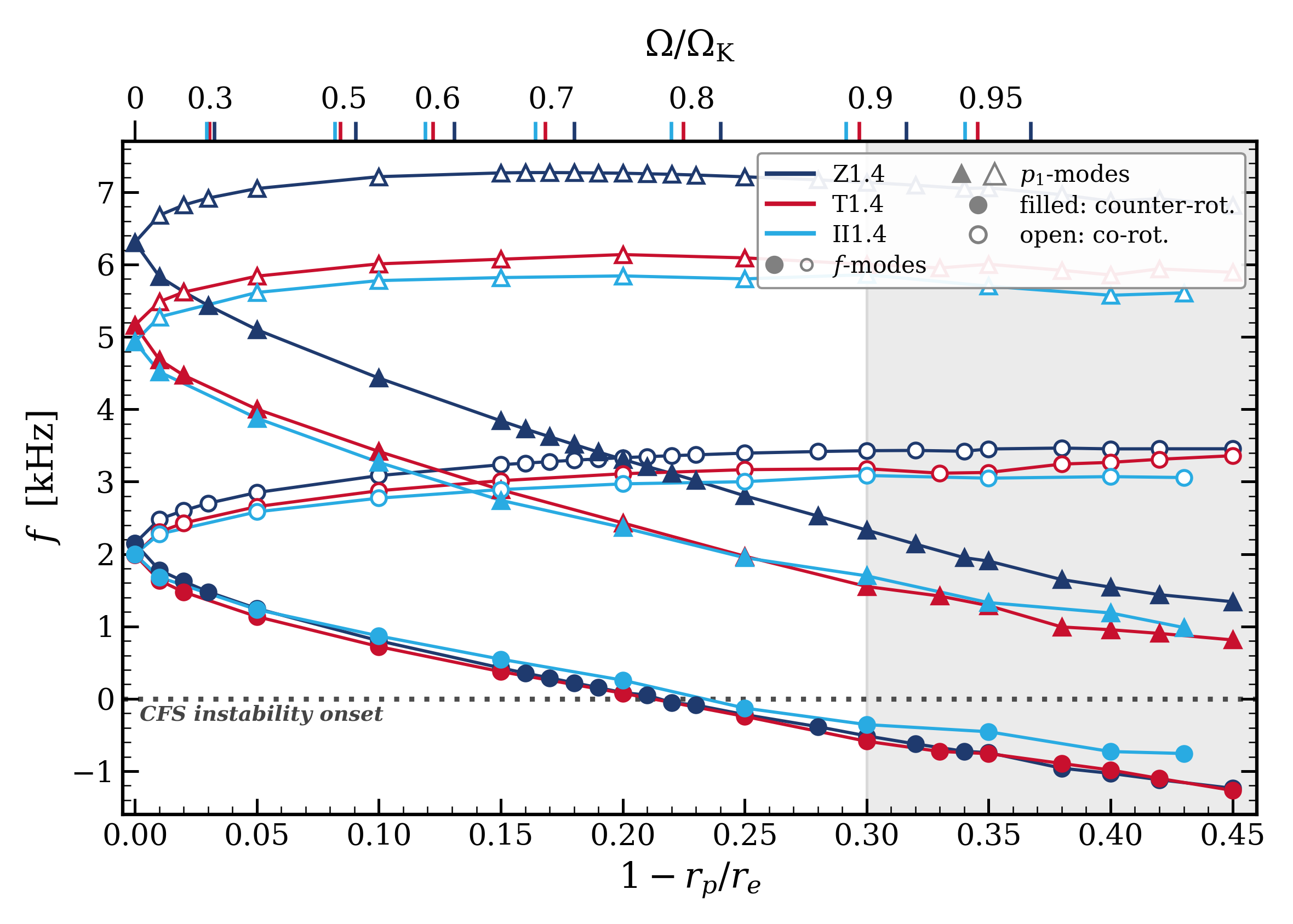}
\caption
{
The $f$- and $p_1$-mode frequencies for representative models of the
polytropic families. The top axes give the corresponding $\Omega/\Omega_{\rm K}$; in the lower panel
each value is marked by three ticks, in the colours of the three sequences.
\emph{Upper panel:} Modes of the B0.9 sequence; the waveform of one of its models is shown in
Fig.~\ref{fig:Fig2}. The present results are compared with those obtained
using the linear code of
Refs.~\cite{2020PhRvD.102f4026K,2020PhRvL.125k1106K} (squares), and with
earlier fully nonlinear results for the $f$- and $p_1$-modes for the specific model obtained in
the doctoral work of one of the present authors
\cite{2017Thanasis} (stars). The agreement with both sets of results
is excellent, with differences typically below $1$--$2\%$.
The $f$-mode frequencies of both branches also agree with the full-GR evolutions of
Ref.~\cite{2010PhRvD..81h4055Z}, whose model BU0 and sequence S correspond to our B0.9 and B2.1, to better
than $1.4\%$ for $T/|W|\le0.06$, within their quoted uncertainties.
\emph{Lower panel:} Modes of models Z1.4
($N=0.5$, $K=8.5\times10^{4}$), T1.4
($N=0.62$, $K=10^{4}$), and II1.4
($N=0.746$, $K=1186$), all with a central energy density of
$1.4\times10^{15}\,\mathrm{g\,cm^{-3}}$. In every case, the frequency
of the counter-rotating $f$-mode branch decreases progressively with increasing
rotation rate, eventually crossing zero and becoming CFS unstable.
The grey shaded regions indicate the range of rotation rates expected
for post-merger remnants, for which simulations suggest
$0.5 \lesssim r_p/r_e \lesssim 0.7$
\cite{2017PhRvD..96d3004H,2020PhRvD.101f4052D,2021MNRAS.503..850I}.
}

\label{fig:Fig5}
\end{figure}

This picture changes significantly in rapidly rotating models. Because
of the rotation-induced mode splitting, the frequencies of the
counter-rotating branches of the $f$- and $p_1$-modes shift
substantially towards lower values, entering the sensitive bandwidth of
current detectors. In Fig.~\ref{fig:Fig5} we present two characteristic
examples, corresponding to representative models of the polytropic
sequences of Fig.~\ref{fig:MR_diagram}. As can be seen, for both the
soft and the stiff equation of state rapid rotation drives the
counter-rotating branch downwards, and the
$f^{-}$-mode frequency crosses zero --- the onset of the CFS
instability --- for every sequence considered here, at
$\Omega/\Omega_{\rm K}\simeq0.69$--$0.96$ (earlier for the stiffer equations of state and, within each family,
for the more compact models); near the mass-shedding limit $|f^-|$ ranges from $0.1$--$0.4$~kHz in the B family
to $0.8$--$1.3$~kHz in the T and Z families (see
also \cite{2015PhRvD..92j4040D}). The $p_1^{-}$-mode behaves similarly:
already at the lower end of the rotation rates expected in post-merger
remnants, $r_p/r_e\approx0.7$ ($\Omega/\Omega_{\rm K}\approx0.9$), its frequency is reduced to
approximately $1.3$--$2.5$~kHz. These values lie considerably closer to
the optimal sensitivity band of both present and future generations of
gravitational-wave detectors than had been expected.

A further consequence of the splitting is a partial inversion of the
spectrum: for rapidly rotating stars the counter-rotating $p_1^{-}$-mode
falls \emph{below} the co-rotating $f^{+}$-mode, by $1.2$--$2.8$~kHz at the mass-shedding
limit, where $f^{+}$ reaches only $2.2$--$4.2$~kHz. The two branches cross at
$1-r_p/r_e\simeq0.14$--$0.16$ ($\Omega/\Omega_{\rm K}\simeq0.64$--$0.71$) for B0.9, T1.4 and II1.4, at
$1-r_p/r_e\simeq0.20$ ($\Omega/\Omega_{\rm K}\simeq0.73$) for Z1.4 (Fig.~\ref{fig:Fig5}), and at
$1-r_p/r_e=0.11$--$0.23$ ($\Omega/\Omega_{\rm K}=0.58$--$0.78$) for the sixteen sequences of
Fig.~\ref{fig:fmode_Mf_noC}.
This is a true crossing and not an avoided one. The two modes have azimuthal numbers of opposite
sign, and on a stationary axisymmetric background modes of different $m$ do not couple, so that their frequencies
can pass through each other. We verified this for Z1.4 with nine models spaced by $0.01$ in $r_p/r_e$ around the
meeting point (the closely spaced symbols in the lower panel of Fig.~\ref{fig:Fig5}): the two frequencies pass
smoothly through each other at $r_p/r_e=0.80$, and each mode keeps its radial structure on both sides of the
crossing (Appendix~\ref{app:extraction}).
The first pressure overtone of a rapidly rotating star can therefore be
the more accessible of the two, which is not the ordering one would
infer from the non-rotating spectrum.

According to our results, the modes most likely to dominate the
spectrum of post-merger remnants observed by current detectors are thus the
counter-rotating (and potentially CFS-unstable) $f^{-}$-modes and the
counter-rotating $p_1^{-}$-modes. This is not because they are more strongly excited than their
co-rotating counterparts, but because rotation shifts them down into, or close to, the band where current
detectors are most sensitive, whereas it shifts the co-rotating branches upwards, further away from it.
The co-rotating branches reach $f^{+}\simeq2.2$--$4.2$~kHz and
$p_1^{+}\simeq4.1$--$7.5$~kHz near the Keplerian limit, and will be
accessible only to the next generation of gravitational-wave
observatories, with the $p_1^{+}$-modes remaining challenging even for
them. Non-linear couplings among these modes, if present, would generate power at
difference frequencies that can fall well inside the sensitive band~\cite{2006MNRAS.368.1609D,2011MNRAS.418..427S},
and could therefore be more readily observable than the parent modes
themselves; whether the candidate combination frequencies in our spectra (Sec.~\ref{sec:method}) arise from
such couplings is the subject of the dedicated study mentioned there.

Other families of oscillation modes, such as $g$-modes and inertial modes, may also be present.
The former exist only if the fluid is stratified (e.g.\ by thermal or composition gradients), which is not the
case for the barotropic polytropic models considered here; the latter are restored by the Coriolis force and
exist in every rotating star, with frequencies of the order of the rotation frequency~\cite{2001IJMPD..10..381A,1999ApJ...521..764L,2001PhRvD..63b4019L,2008PhRvD..77l4019K}, and have been found to be
excited by convective instabilities in binary neutron-star merger remnants~\cite{2018PhRvL.120v1101D}. Their excitation amplitudes, however, are expected to depend sensitively on the nature of the initial perturbation and the subsequent dynamics. Owing to the spatial structure of their eigenfunctions, these modes may be excited less efficiently during the early post-merger or collapse phase and could therefore be more difficult to detect.

\subsection{$f$- and $p_1$-mode asteroseismology}

The $f$-modes are preferentially excited in our simulations, since the
nodeless radial profile of the initial perturbation closely resembles
the $f$-mode eigenfunction, whereas the $p$-modes appear only as a
by-product of the evolution.
 The $f$-mode sequences are expected to contribute with their
counter-rotating branches at frequencies below $\sim 1$~kHz for the
rotation rates typical of post-merger remnants, and with $|f^-|$
reaching up to $1.3$~kHz close to mass shedding, as discussed earlier.
 However, it is important to note that in all our sequences the counter-rotating $f$-mode reaches negative frequencies (Fig.~\ref{fig:Fig5}), at lower rotation rates for the more compact and stiffer models---such as those expected in post-merger remnants---indicating that these modes become susceptible to the Chandrasekhar--Friedman--Schutz (CFS) instability.

That the counter-rotating $f$-mode becomes retrograde in the inertial
frame is, however, only a \emph{necessary} condition for the CFS
instability to operate: the mode must in addition grow faster than
viscous dissipation damps it, and it must do so within the lifetime of
the remnant. Both requirements favour the quadrupole.
In the multipole expansion of the radiation field, a mode with $\ell=m$ radiates energy at the rate
$\dot E\propto N_\ell\,\omega_r\,\omega^{2\ell+1}\,|\delta D_{\ell m}|^2$, where $\omega$ and $\omega_r$ are its
frequencies in the inertial and in the rotating frame, $\delta D_{\ell m}$ is the mass multipole moment of the
perturbation and $N_\ell=4\pi G(\ell+1)(\ell+2)/\{c^{2\ell+1}\ell(\ell-1)[(2\ell+1)!!]^2\}$
\cite{1991ApJ...373..213I,1999ApJ...521..764L,2011PhRvL.107j1102G}. Since the energy of the mode scales as
$\omega_r^2$, the growth time of an unstable mode, $\tau_{\rm GW}=2E/|\dot E|$, scales as
\begin{equation}
  \tau_{\rm GW}\;\propto\;\frac{\ell(\ell-1)\,[(2\ell+1)!!]^2}{(\ell+1)(\ell+2)}
  \left(\frac{c}{\omega R}\right)^{2\ell+1} ,
  \label{eq:tauGW_ell}
\end{equation}
so that, at the same frequency, each additional unit of $\ell$ lengthens it by a factor of about
$10^2\,(c/\omega R)^2$. The modes with $\ell=m\geq3$ reach their neutral points at slower rotation, because their
pattern speed $\omega/m$ is smaller, but they grow more slowly, with growth times of $10^3$--$10^5$~s near the
mass-shedding limit~\cite{2011PhRvL.107j1102G}.
The $\ell=m=2$ mode is the slowest to become unstable but
the fastest to grow once it does, with a growth time of order
$10$--$10^4$~s near the mass-shedding limit
\cite{2013PhRvD..88d4052D}.
Since a merger or collapse remnant is formed rotating close to the Kepler limit, it
is precisely in the regime where the quadrupole is unstable, and the
mode that our simulations follow is thus the one most likely to be
astrophysically relevant.

Whether the instability actually develops then depends on the nature of
the remnant. For a hypermassive configuration, which survives only
milliseconds to at most about a second before collapsing, there is
little or no time for growth; and in any case the instability window is
bounded from above by bulk viscosity at a few times $10^{10}$~K, whereas
a newly formed remnant is far hotter, with temperatures of order
$10$~MeV or more, so that the instability is suppressed until the star
has cooled appreciably by neutrino emission. For the long-lived
supramassive or stable remnants expected from lower-mass mergers the
situation is quite different: these survive for seconds to hours, settle
into uniform rotation, and do cool through the instability window, so
that the counter-rotating quadrupole may well have time to grow to
dynamically significant amplitudes, in the manner discussed for isolated
newborn neutron stars \cite{2013PhRvD..88d4052D,2015PhRvD..92j4040D}.
Actually, the lifetime of a post-merger remnant depends sensitively on its mass
and equation of state and may be estimated using the analytic relation
of Ref.~\cite{2020JHEAp..27...33L}. For GW170817, multimessenger
constraints suggest a collapse time
$t_{\rm coll}=0.98^{+0.31}_{-0.26}\,\mathrm{s}$
\cite{2019ApJ...876..139G}.

In either case the key point for the present discussion is unaffected:
the frequencies of the counter-rotating branches lie in the band from a
few hundred hertz to a few kilohertz, which coincides with the region of
optimal sensitivity of both current and next-generation
gravitational-wave detectors.

\begin{figure}[th]
    \centering
    \includegraphics[width=0.9\columnwidth]{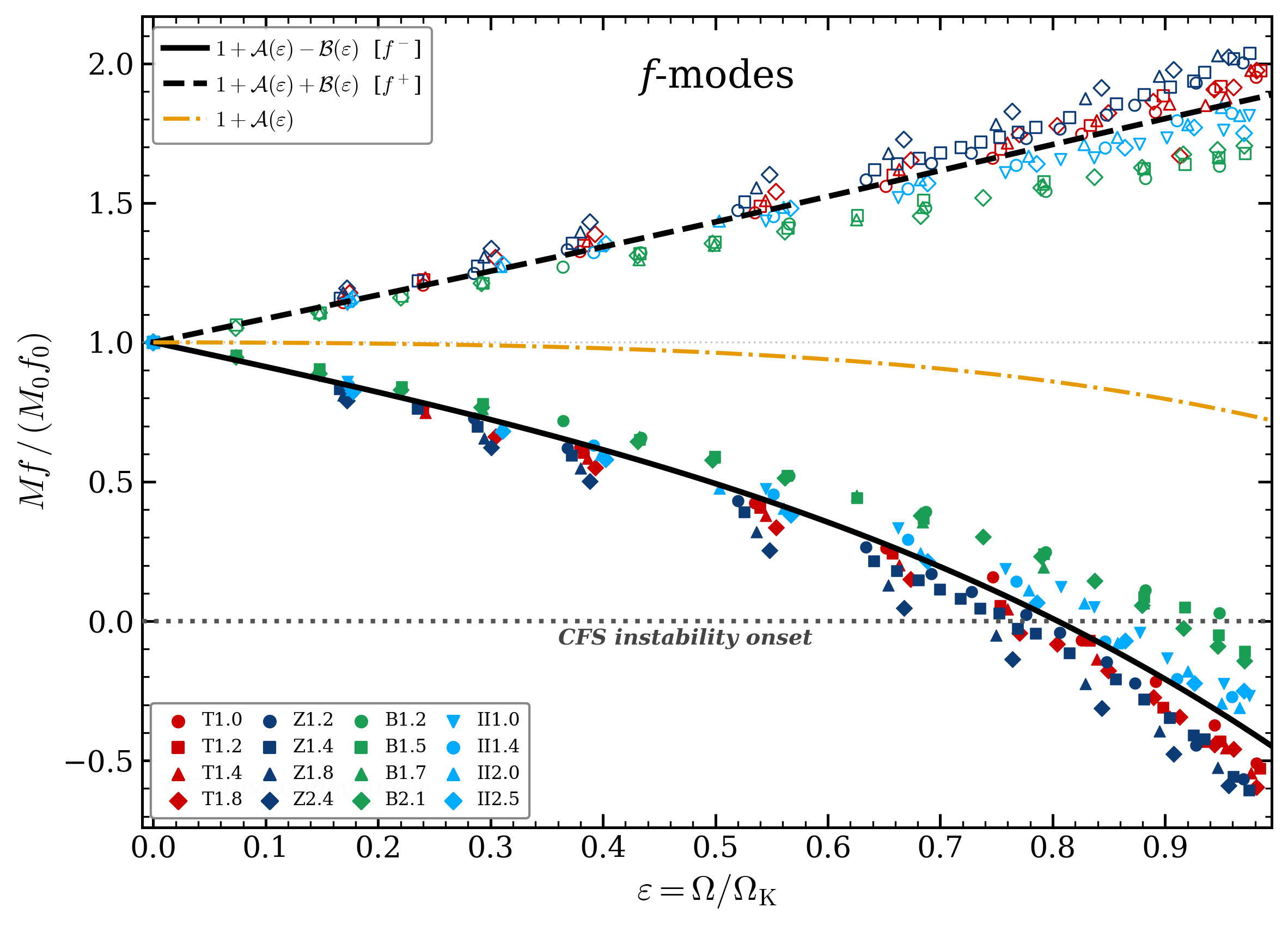}
    \includegraphics[width=0.9\columnwidth]{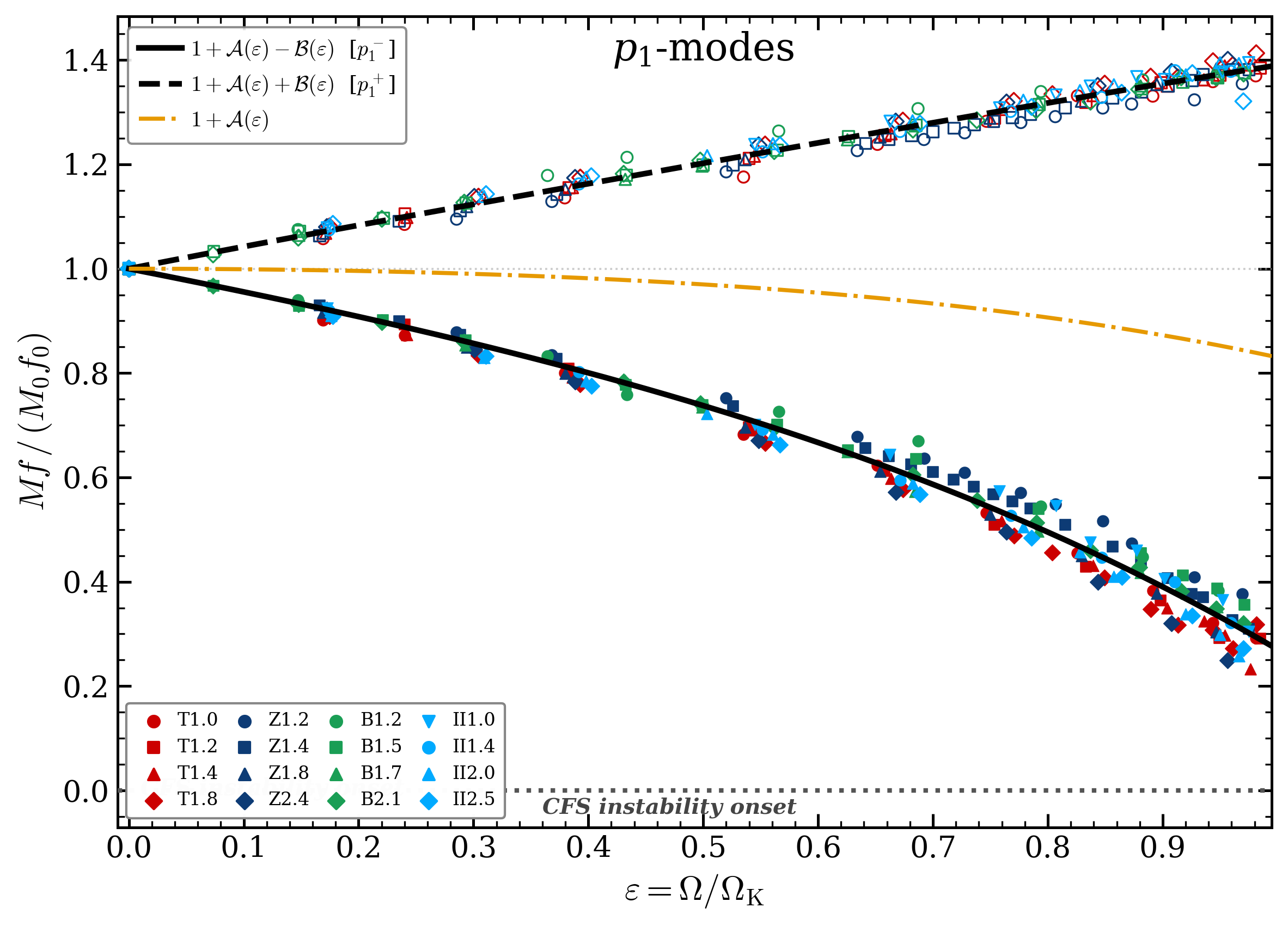}
    \caption{
    Normalized quantity $Mf/(M_0f_0)$ for the $f$- and
$p_1$-modes as a function of $\varepsilon=\Omega/\Omega_{\rm K}$
for all sixteen stellar sequences, colour-coded by equation of state
    (lower-left legend). Filled markers indicate the
    counter-rotating branch ($f^-$, $p_1^-$) and open markers the
    co-rotating branch ($f^+$, $p_1^+$). The solid and dashed black lines
    show the purely $\varepsilon$-dependent universal fits of
    Eq.~\eqref{eq:fmode_Mf_noC} with the coefficients of
    Table~\ref{tab:symm_fits}.
    The golden dash-dotted line shows
    $1+\mathcal{A}(\varepsilon)$, the dotted grey
    line at unity marks the non-rotating reference, and the
    dotted line at zero marks the CFS instability onset. The
    visible scatter of individual equations of state around the
    universal curves illustrates the residual compactness
    dependence not captured by this simplified form.
    \emph{Upper panel:} the $f$-mode; \emph{lower panel:} the
    $p_1$-mode, in both cases with the coefficients listed in
    Table~\ref{tab:symm_fits}.
    }
    \label{fig:fmode_Mf_noC}
\end{figure}

Once the oscillation frequencies have been identified, the stellar parameters can be inferred through asteroseismological relations \cite{1996PhRvL..77.4134A,1998MNRAS.299.1059A,2001MNRAS.320..307K}. Accounting for the effects of rotation is considerably more challenging, although several asteroseismological relations for the $f$-mode have already been proposed using data obtained from linear perturbation theory, either in the Cowling approximation or with the spacetime perturbations included \cite{2008PhRvD..78f4063G,2011PhRvL.107j1102G,2013PhRvD..88d4052D,2020PhRvL.125k1106K,2020PhRvD.102f4026K}. Here, using results from fully nonlinear simulations, we present new asteroseismological relations for both the $f$- and $p_1$-modes. In particular, by introducing the normalized mode frequency $Mf/(M_0f_0)$, where $M_0$ and $f_0$ are, respectively, the mass and mode frequency of the corresponding non-rotating model, we obtain accurate fitting formulae in terms of the normalized rotation rate, $\varepsilon=\Omega/\Omega_{\rm K}$.

The normalized $f$- and $p_1$-mode frequencies for both the co- and counter-rotating branches across all sixteen stellar sequences are described by the parametrization
\begin{equation}
    \frac{Mf}{M_0 f_0}   = 1 + \mathcal{A}(\varepsilon)
                         \pm \mathcal{B}(\varepsilon)\,,
    \label{eq:fmode_Mf_noC}
\end{equation}
where $\varepsilon=\Omega/\Omega_{\rm K}$. The plus sign corresponds to the
co-rotating $f^+$ and $p_1^+$ branches, while the minus sign corresponds to
the counter-rotating $f^-$ and $p_1^-$ branches.
As already observed for the $w$-modes, at relatively slow rotation
rates ($\varepsilon\lesssim0.4$) one has
$|\mathcal{A}|\ll|\mathcal{B}|$, so that the two branches are shifted
almost symmetrically about the non-rotating frequency; the asymmetry
introduced by the centroid term $\mathcal{A}$ becomes appreciable only
at higher rotation rates.
The resulting coefficients, together with the quality of the fits
evaluated over the sixteen rotating sequences, are collected in
Table~\ref{tab:symm_fits}; rounded to two decimals, they give
\begingroup
\begin{align}
    \mathcal{A}_f &= -0.10\,\varepsilon^{2} - 0.18\,\varepsilon^{4}\,, \nonumber\\
    \mathcal{B}_f &= \phantom{-}0.86\,\varepsilon + 0.32\,\varepsilon^{3}\,,
    \label{eq:fmode_coeff}\\[4pt]
    \mathcal{A}_{p_1} &= -0.10\,\varepsilon^{2} - 0.07\,\varepsilon^{4}\,, \nonumber\\
    \mathcal{B}_{p_1} &= \phantom{-}0.43\,\varepsilon + 0.13\,\varepsilon^{3}\,.
    \label{eq:p1mode_coeff}
\end{align}
\endgroup

\begin{table}[th]
\centering
\caption{Coefficients and quality of the symmetry-respecting universal
relations \eqref{eq:wmode_Ytil}, \eqref{eq:fmode_Mf_noC} and \eqref{eq:fmode_meandensity} with
$\mathcal{A}(\varepsilon)=a_2\varepsilon^2+a_4\varepsilon^4$ and
$\mathcal{B}(\varepsilon)=b_1\varepsilon+b_3\varepsilon^3$.
The upper and lower signs refer to the co- and
counter-rotating branches, respectively; $N_{\rm d}$ is the number of
stellar configurations entering each fit\ (for the $w$-modes, the number of $w^-$ values;
there are $\gwNP$ $w^+$ values). The $w$ row is the fit of the pulse-excited $w$-modes of Sec.~\ref{sec:wmodes}.
The 3rd row for ${\tilde f}$ corresponds to the alternative fitting discussed in Sec.~\ref{sec:IV-B}.}
\label{tab:symm_fits}
\begin{ruledtabular}
\begin{tabular}{lccccccccc}
 & & & & & & \multicolumn{2}{c}{$\mathcal{R}^{2}$}
           & \multicolumn{2}{c}{$\sigma_{\rm rms}$} \\
\cline{7-8}\cline{9-10}
 & $N_{\rm d}$ & $a_2$ & $a_4$ & $b_1$ & $b_3$
     & $-$ & $+$ & $-$ & $+$ \\
\hline
$w$: & $\gwNM$ & $\gwATwoS$ & $\gwAFourS$ & $\gwABOne$ & $\gwABThree$
      & $\gwRsqM$ & $\gwRsqP$ & $\gwRmsM$ & $\gwRmsP$ \\
$f$:   & $196$ & $-0.104$ & $-0.181$ & $0.859$ & $0.319$
      & $0.938$ & $0.919$ & $0.115$ & $0.083$ \\
${\tilde f}$:
      & $196$ & $-0.483$ & $-0.773$ & $1.232$ & $0.388$
      & $0.978$ & $0.922$ & $0.082$ & $0.053$ \\
$p_1$: & $196$ & $-0.104$ & $-0.066$ & $0.433$ & $0.127$
      & $0.986$ & $0.986$ & $0.027$ & $0.014$ \\
\end{tabular}
\end{ruledtabular}
\end{table}

 The relation is appreciably more accurate for
the $p_1$-modes than for the $f$-modes --- the rms residual is smaller by
a factor of four to six --- indicating that
Eq.~\eqref{eq:fmode_Mf_noC} provides an almost universal,
equation-of-state-independent description of the rotational sequences of
the pressure modes, while for the $f$-modes some residual dependence
survives the normalization.

The residual scatter is, however, distributed very differently between
the two mode families. As Fig.~\ref{fig:fmode_Mf_noC} shows, the
$p_1$-mode data of all four polytropic families collapse onto the
universal curves with no discernible family-by-family systematics,
whereas the $f$-mode data fan out visibly at large $\varepsilon$, with
the soft B-family lying above and the stiff Z-family below the mean
relation. The residual dependence is therefore not random but ordered by
the stiffness of the equation of state.

\subsection{ An alternative parametrization for the $f$-mode relation}
\label{sec:IV-B}

A drawback of parametrising the rotation by $\varepsilon=\Omega/\Omega_{\rm
K}$ is that the mass-shedding frequency of a given star is not an
observable: applying the relation to a detected signal would require
$\Omega_{\rm K}$ to be known independently. This can be avoided by
normalising the spin instead by the dynamical frequency of the
non-rotating configuration, and defining
\begin{equation}
    \bar{\varepsilon} \equiv \frac{\Omega}{\sqrt{G M_0/R_0^{3}}}\,,
    \label{eq:eps_bar}
\end{equation}
which is constructed from properties of the corresponding
non-rotating configuration.
 The two
parameters are closely related: fitting the mass-shedding frequencies of
our sequences we obtain
\begin{equation}
    \Omega_{\rm K} = \left(0.696 \pm 0.02\right)\sqrt{G M_0/R_0^{3}}\,.
    \label{eq:OmegaK}
\end{equation}
This result is in agreement with what is already known for spinning neutron
stars~\cite{2017LRR....20....7P,2013rrs..book.....F}.
This type of normalisation was already used in \cite{2013PhRvD..88d4052D}, and emanates from assumptions and results which are already known from Newtonian theory.

Expressed in terms of $\bar{\varepsilon}$, and normalising the frequency simply by its non-rotating value, the $f$-mode relation becomes
\begin{equation}
    \frac{f^{\pm}}{f_0} = 1 + \mathcal{A}(\bar{\varepsilon})
                            \pm \mathcal{B}(\bar{\varepsilon})\,,
    \label{eq:fmode_meandensity}
\end{equation}
with, imposing the same parity constraint as before,
\begin{equation}
    \mathcal{A}(\bar{\varepsilon}) =
    -0.48\,\bar{\varepsilon}^{2}                                   -0.77\,\bar{\varepsilon}^{4}\,,
\quad
    \mathcal{B}(\bar{\varepsilon}) = 1.23\,\bar{\varepsilon} +0.39\,\bar{\varepsilon}^{3}\,.
    \label{eq:fmode_md_B}
\end{equation}
\begin{figure}[th]
    \centering
    \includegraphics[width=\columnwidth]{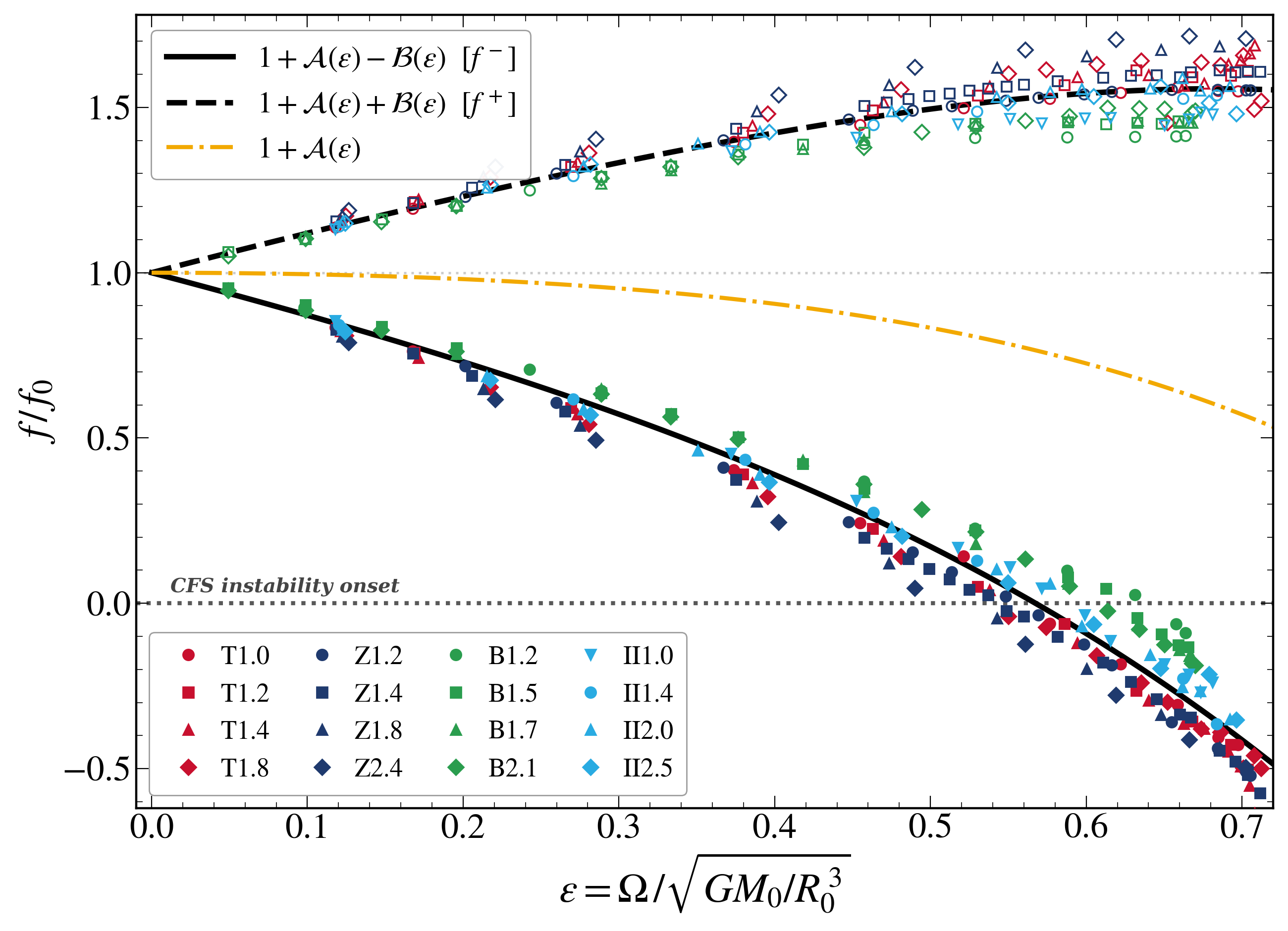}
    \caption{Normalised $f$-mode frequency $f/f_0$ as a function of the
    mean-density rotation parameter
    $\bar{\varepsilon}=\Omega/\sqrt{GM_0/R_0^{3}}$, for the sixteen
    sequences entering the fit, colour-coded by polytropic family (red:
    T, dark blue: Z, green: B, light blue: II). Filled and open symbols
    denote the counter-rotating ($f^-$) and co-rotating ($f^+$)
    branches. The solid and dashed black curves show the universal
    relation of Eq.~\eqref{eq:fmode_meandensity} with the coefficients shown in \eqref{eq:fmode_md_B}, and the golden
    dash-dotted curve the branch-averaged shift
    $1+\mathcal{A}(\bar{\varepsilon})$. The dotted grey line at unity marks the non-rotating reference and the dotted line at zero the
    onset of the CFS instability. Because
    $\sqrt{GM_0/R_0^{3}}$ exceeds the true mass-shedding frequency,
    $\bar{\varepsilon}$ reaches only $\simeq0.7$ at the Keplerian limit.}
    \label{fig:fmode_meandensity}
\end{figure}

As Fig.~\ref{fig:fmode_meandensity} shows, this form describes the data
appreciably better than the $Mf/(M_0f_0)$ parametrization of
Table~\ref{tab:symm_fits}.
The improvement is concentrated at large rotation rates, where the family-by-family spread visible in Fig.~\ref{fig:fmode_Mf_noC} is largely removed --- consistent
with the interpretation given above, since the rotational deformation
that drives that spread is itself governed by the mean density. We note
that the same substitution does \emph{not} benefit the $p_1$-modes, for
which the mass normalisation remains essential: replacing
$Mf/(M_0f_0)$ by $f/f_0$ degrades the co-rotating branch to
$\mathcal{R}^{2}=0.80$. The two fluid families are therefore best
described by different scalings, in line with the different physical
mechanisms that set their frequencies.

Equation~\eqref{eq:fmode_meandensity} is of direct practical use: given the spin frequency
and the properties $M_0$, $R_0$, and $f_0$ of the corresponding
non-rotating configuration, it predicts the two $f$-mode
frequencies. Conversely, a measurement of the frequency doublet
determines $\bar{\varepsilon}$ and the non-rotating frequency
$f_0$; an independent estimate of the mean density
$M_0/R_0^3$ then converts $\bar{\varepsilon}$ into the physical
spin frequency.

Our $f$-mode data can also be compared directly with the relation obtained from linear perturbation
theory for realistic and polytropic equations of state~\cite{2021FrASS...8..166K},
$\sigma/\sigma_0=1+a_1x+a_2x^2$, where $\sigma/\sigma_0=f/f_0$ and $x=2\pi f_{\rm rot}/f_0$, with $a_1=-0.193$,
$a_2=-0.029$ for the counter-rotating and $a_1=0.220$, $a_2=-0.017$ for the co-rotating branch. The same fit to the
sixteen sequences of Fig.~\ref{fig:fmode_Mf_noC} gives $a_1=-0.194$, $a_2=-0.033$ and $a_1=0.218$, $a_2=-0.019$.
Over the range of our data, $x\leq4.7$, the two relations differ by at most $0.08$ ($f^-$) and $0.04$ ($f^+$) in
$f/f_0$, and they place the zero crossing of $f^-$ at $x=3.31$ and $3.41$, respectively. The linear relation describes
our data with an rms residual of $0.06$ ($f^-$) and $0.05$ ($f^+$), compared with $0.04$ for our own fit.

Alternative formulae can also be derived in terms of other
rotation-related parameters such as $T/W$ or the axis ratio. Furthermore, a small improvement can be made in Eq.~\eqref{eq:fmode_Mf_noC} if $\mathcal{A}$ and $\mathcal{B}$ are functions of both $\varepsilon$ and $C=M/R$. Such alternative formulae will be examined and evaluated once full sets of data for realistic equations of state will be available.

As a final comment, we note that relations connecting $M_0f_0$ or
$R_0f_0$ with the compactness can be constructed for all three families
of modes discussed here --- the $w$-mode scaling of
Eq.~\eqref{eq:wmode_scaling} being precisely of this type --- and that
such relations were already established for non-rotating stars by
Andersson \& Kokkotas \cite{1998MNRAS.299.1059A}. Several of the
equations of state employed there are, however, by now superseded, and
the fitted coefficients depend in any case on the sample of stellar
models and on whether the frequency is scaled by $M_0$ or by $R_0$. It
is therefore preferable to re-derive such relations for the particular
equation-of-state families and normalisation adopted in a given study,
rather than to adopt published coefficients uncritically.

\section{Conclusions} \label{sec:conclusions}

We have presented fully nonlinear simulations of the oscillations of
rapidly rotating relativistic stars, spanning four polytropic families
and covering the whole range of rotation rates from the static limit up
to mass shedding. The principal result is the first extraction of
$w$-modes from \emph{rotating} neutron stars within a fully nonlinear
framework. Because the perturbed initial data do not satisfy the constraint equations, the
early transient of $\Psi_4$ in the density-perturbed evolutions also contains the response of the spacetime to
the constraint violation; we have therefore extracted the $w$-modes from separate evolutions in which they are
excited by a Gaussian gravitational-wave pulse. For the non-rotating stars, the frequencies obtained in this way
agree with linear perturbation theory to better than $\gwLinDfMax\%$.
The counter- and co-rotating branches split strongly with
rotation: the counter-rotating frequency decreases from $\gwFzeroMin$--$\gwFzeroMax$~kHz in the
non-rotating limit to about $\gwFMMin$~kHz near the Keplerian limit, moving towards the band of next-generation
detectors~\cite{2026APSOS...100121T}, while the co-rotating frequency rises to at most $\gwFPMax$~kHz.
Their extraction is nevertheless intrinsically difficult: being spacetime
oscillations damped by the radiation they emit, the $w$-modes have
quality factors of order unity ($Q\simeq\gwQzeroMin$--$\gwQzeroMax$ in the non-rotating stars)
and survive for only one or two cycles
before the much longer-lived fluid oscillations dominate the signal.

Rotation also changes the damping of the $w$-modes. As the counter-rotating mode moves to lower
frequencies, its damping time grows, up to $\gwTTMMax$ times its non-rotating value near the Keplerian limit
($Q\leq\gwQMMax$), whereas the co-rotating mode remains short lived. The damping rates of the two branches separate
in proportion to the angular momentum of the star: in units of $1/M$, half their difference equals $\gwDsBeta\,j$,
with $j=J/M^2$, for all equations of state and compactnesses (spread of $\gwDsSpread\%$ between the sequences),
while the non-rotating damping time depends on the compactness alone. For applications, an empirical rescaling with
the fourth power of the mode frequency brings the damping times of both branches to within $0.5$--$1.3$ times the
non-rotating value (Sec.~\ref{sec:wdamping}).
The comparison with the fundamental quasinormal mode of a Kerr black hole of the
same mass and angular momentum shows that the frequencies of both objects split in the same sense; once normalised
by their non-rotating values, the stellar frequencies follow the Kerr curves with an rms deviation of
$\gwNormRmsP\%$ for the co-rotating and $\gwNormRmsM\%$ for the counter-rotating branch. This suggests that the
splitting of the $w$-modes, like that of the black-hole modes, is set mainly by the angular momentum of the
spacetime rather than by the rotation of the fluid. The damping behaves differently: for the black hole it is the
co-rotating mode that becomes long lived, for the star the counter-rotating one, and the damping rates of the two
Kerr modes hardly differ; the splitting of the stellar damping rates, however, coincides with the rotational
splitting of the frequency of the Kerr mode.

For the fluid modes, rotation drives the counter-rotating branches
downwards so strongly that the ordering of the non-rotating spectrum is
inverted: near mass shedding the $p_1^{-}$-mode falls to
$0.8$--$2.0$~kHz, below the co-rotating $f^{+}$-mode, which brings the first pressure overtone much closer
to the most sensitive band of current detectors than the non-rotating spectrum would suggest. The counter-rotating
$f$-mode crosses zero frequency in the inertial frame in every sequence considered here, so that
every sequence satisfies the necessary condition for the CFS instability before reaching mass shedding.
Because the gravitational growth time falls steeply with decreasing
harmonic index, the quadrupole --- which is also the mode our
simulations follow --- is the last to become unstable but the fastest to grow once it does, and is
therefore the one most likely to be astrophysically relevant in a
long-lived merger remnant~\cite{2013PhRvD..88d4052D,2015PhRvD..92j4040D}.

We have used these results to construct universal relations for all
three mode families. Requiring invariance under a reversal of the sense of
rotation constrains the functional form of such relations: the
mean shift of the two branches must be an even function, and their splitting an odd function, of the
rotation parameter. Imposing this parity from the outset yields
four-parameter relations that reproduce the $w$- and $p_1$-mode data to a few per cent and the
$f$-mode data to about ten per cent; for the $w$-modes we have verified that the constraint costs nothing in
accuracy compared with unconstrained fits with the same number of parameters. The two fluid modes, $f$ and
$p_1$, encode the equation of state in different ways. For the $p_1$-mode, the dependence on the equation of state is carried almost
entirely by the non-rotating frequency, so that the normalised rotational shift $Mf/(M_0f_0)$ is nearly universal.
For the $f$-mode, whose frequency reflects the mean density, a residual dependence on the stiffness survives this
normalisation; it is largely removed when the rotation rate is measured in units of the dynamical frequency
$(GM_0/R_0^{3})^{1/2}$ of the non-rotating star. The $f$- and $p_1$-modes
therefore provide complementary information, and a simultaneous
identification of both would over-determine the stellar parameters.

It is noteworthy that, although the analysis of the density oscillations in the stellar interior reveals
several additional modes, as well as candidate combination frequencies close to sums and differences of the
primary mode frequencies (Sec.~\ref{sec:method}), these features are barely discernible in the radiated signal,
$\Psi_4$. This is an important observation, as it suggests that only a small number of characteristic
modes, and possibly some of their combination frequencies, are likely to be identifiable in an observed
gravitational-wave signal.

Our models are uniformly rotating and described by polytropic equations
of state. While the trends identified above rest on mechanisms that are
not specific to polytropes, their quantitative form for realistic matter
remains to be established, as does the effect of differential rotation.
Work extending the present analysis in both directions is in progress,
together with a study of further families of fluid and spacetime modes
and of the candidate combination frequencies: if they arise from nonlinear mode coupling, those at the
difference of two mode frequencies may fall well inside the most sensitive band of current instruments.

\acknowledgments

We are indebted to the anonymous referee for the suggestion that the initial burst might be
dominated by a transient that arises because the initial-value problem was not solved for the perturbed initial
data. This suggestion led to significant changes in the paper, especially in the sections on the $w$-modes: it
allowed a more reliable estimation of their frequencies and damping times, as well as a comparison of the effect
of rotation on the $w$-modes of neutron stars with its effect on the quasinormal modes of rotating (Kerr) black
holes. We would also like to thank Prof. Bernard F. Schutz for encouraging us to undertake this study.

The authors acknowledge support by the High Performance and Cloud Computing Group
at the Zentrum f\"ur Datenverarbeitung of the University of T\"ubingen, the state of Baden-W\"urttemberg through bwHPC and the German Research Foundation (DFG)
through grant no INST 37/935-1 FUGG. KDK acknowledges funding from the European Union’s Horizon MSCA-2022 research and innovation programme “EinsteinWaves” under grant agreement No. 101131233.

The simulations, the codes, the analysis scripts and the text of this work were prepared
predominantly by the authors. In the additional work that followed the referee's report, the authors used the AI
systems Claude (Anthropic; models Claude Opus~5.5 and  Fable~5.2) and ChatGPT
(OpenAI; model GPT-6). These AI tools assisted with selected aspects of the simulation setup, with running scripts to post-process the simulation data and generate the figures, and with proofreading the manuscript.  All
scientific analyses, calculations, interpretations and conclusions were independently reviewed and verified by the
authors, who take full responsibility for the content of this work.
\section*{Data availability}
The $f$-, $p$- and $w$-mode data of the polytropic models of this paper are available from the
authors upon request. Once the ongoing evolutions are completed, all data will be organized in a GitHub repository
with free access.

 \bibliography{biblio, biblio_others.bib}

@ARTICLE{1992MNRAS.255..119K,
       author = {{Kokkotas}, K.~D. and {Schutz}, B.~F.},
        title = "{W-modes - A new family of normal modes of pulsating relativistic stars}",
      journal = {\mnras},
         year = 1992,
        month = mar,
       volume = {255},
        pages = {119-128},
          doi = {10.1093/mnras/255.1.119},
       adsurl = {https://ui.adsabs.harvard.edu/abs/1992MNRAS.255..119K}
}

@ARTICLE{1991CQGra...8.2217K,
       author = {{Kokkotas}, K.~D.},
        title = "{Normal modes of the Kerr black hole}",
      journal = {Classical and Quantum Gravity},
         year = 1991,
        month = dec,
       volume = {8},
       number = {12},
        pages = {2217-2224},
          doi = {10.1088/0264-9381/8/12/006},
       adsurl = {https://ui.adsabs.harvard.edu/abs/1991CQGra...8.2217K}
}

@ARTICLE{1995MNRAS.274.1039A,
       author = {{Andersson}, Nils and {Kokkotas}, Kostas D. and {Schutz}, Bernard F.},
        title = "{A new numerical approach to the oscillation modes of relativistic stars}",
      journal = {\mnras},
         year = 1995,
        month = jun,
       volume = {274},
       number = {4},
        pages = {1039-1048},
          doi = {10.1093/mnras/274.4.1039},
archivePrefix = {arXiv},
       eprint = {gr-qc/9503014},
 primaryClass = {gr-qc},
       adsurl = {https://ui.adsabs.harvard.edu/abs/1995MNRAS.274.1039A}
}

@ARTICLE{1996PhRvL..77.4134A,
       author = {{Andersson}, Nils and {Kokkotas}, Kostas D.},
        title = "{Gravitational Waves and Pulsating Stars: What Can We Learn from Future Observations?}",
      journal = {\prl},
         year = 1996,
        month = nov,
       volume = {77},
       number = {20},
        pages = {4134-4137},
          doi = {10.1103/PhysRevLett.77.4134},
archivePrefix = {arXiv},
       eprint = {gr-qc/9610035},
 primaryClass = {gr-qc},
       adsurl = {https://ui.adsabs.harvard.edu/abs/1996PhRvL..77.4134A}
}

@ARTICLE{1998MNRAS.299.1059A,
       author = {{Andersson}, Nils and {Kokkotas}, Kostas D.},
        title = "{Towards gravitational wave asteroseismology}",
      journal = {\mnras},
         year = 1998,
        month = oct,
       volume = {299},
       number = {4},
        pages = {1059-1068},
          doi = {10.1046/j.1365-8711.1998.01840.x},
archivePrefix = {arXiv},
       eprint = {gr-qc/9711088},
 primaryClass = {gr-qc},
       adsurl = {https://ui.adsabs.harvard.edu/abs/1998MNRAS.299.1059A}
}

@ARTICLE{1998PhRvD..58l4012A,
       author = {{Allen}, Gabrielle and {Andersson}, Nils and {Kokkotas}, Kostas D. and {Schutz}, Bernard F.},
        title = "{Gravitational waves from pulsating stars: Evolving the perturbation equations for a relativistic star}",
      journal = {\prd},
         year = 1998,
        month = dec,
       volume = {58},
       number = {12},
          eid = {124012},
        pages = {124012},
          doi = {10.1103/PhysRevD.58.124012},
archivePrefix = {arXiv},
       eprint = {gr-qc/9704023},
 primaryClass = {gr-qc},
       adsurl = {https://ui.adsabs.harvard.edu/abs/1998PhRvD..58l4012A}
}

@ARTICLE{1999LRR.....2....2K,
       author = {{Kokkotas}, Kostas D. and {Schmidt}, Bernd G.},
        title = "{Quasi-Normal Modes of Stars and Black Holes}",
      journal = {Living Reviews in Relativity},
         year = 1999,
        month = dec,
       volume = {2},
       number = {1},
          eid = {2},
        pages = {2},
          doi = {10.12942/lrr-1999-2},
archivePrefix = {arXiv},
       eprint = {gr-qc/9909058},
 primaryClass = {gr-qc},
       adsurl = {https://ui.adsabs.harvard.edu/abs/1999LRR.....2....2K}
}

@ARTICLE{2000MNRAS.313..678F,
       author = {{Font}, Jos{\'e} A. and {Stergioulas}, Nikolaos and {Kokkotas}, Kostas D.},
        title = "{Non-linear hydrodynamical evolution of rotating relativistic stars: numerical methods and code tests}",
      journal = {\mnras},
         year = 2000,
        month = apr,
       volume = {313},
       number = {4},
        pages = {678-688},
          doi = {10.1046/j.1365-8711.2000.03254.x},
archivePrefix = {arXiv},
       eprint = {gr-qc/9908010},
 primaryClass = {gr-qc},
       adsurl = {https://ui.adsabs.harvard.edu/abs/2000MNRAS.313..678F}
}

@ARTICLE{2001MNRAS.320..307K,
       author = {{Kokkotas}, K.~D. and {Apostolatos}, T.~A. and {Andersson}, N.},
        title = "{The inverse problem for pulsating neutron stars: a `fingerprint analysis' for the supranuclear equation of state}",
      journal = {\mnras},
         year = 2001,
        month = jan,
       volume = {320},
       number = {3},
        pages = {307-315},
          doi = {10.1046/j.1365-8711.2001.03945.x},
archivePrefix = {arXiv},
       eprint = {gr-qc/9901072},
 primaryClass = {gr-qc},
       adsurl = {https://ui.adsabs.harvard.edu/abs/2001MNRAS.320..307K}
}

@ARTICLE{2004PhRvD..70d3003K,
       author = {{Kokkotas}, K.~D. and {Ruoff}, J. and {Andersson}, N.},
        title = "{w-mode instability of ultracompact relativistic stars}",
      journal = {\prd},
         year = 2004,
        month = aug,
       volume = {70},
       number = {4},
          eid = {043003},
        pages = {043003},
          doi = {10.1103/PhysRevD.70.043003},
archivePrefix = {arXiv},
       eprint = {astro-ph/0212429},
 primaryClass = {astro-ph},
       adsurl = {https://ui.adsabs.harvard.edu/abs/2004PhRvD..70d3003K}
}

@ARTICLE{2005IJMPD..14..543S,
       author = {{Stavridis}, Adamantios and {Kokkotas}, Kostas D.},
        title = "{Evolution Equations for Slowly Rotating Stars}",
      journal = {International Journal of Modern Physics D},
         year = 2005,
        month = jan,
       volume = {14},
       number = {3-04},
        pages = {543-571},
          doi = {10.1142/S021827180500592X},
archivePrefix = {arXiv},
       eprint = {gr-qc/0411019},
 primaryClass = {gr-qc},
       adsurl = {https://ui.adsabs.harvard.edu/abs/2005IJMPD..14..543S}
}

@INPROCEEDINGS{2006AIPC..848..730S,
       author = {{Stergioulas}, Nikolaos and {Kokkotas}, Kostas D. and {Hawke}, Ian},
        title = "{W-Modes in Rotating Relativistic Stars}",
    booktitle = {Recent Advances in Astronomy and Astrophysics},
         year = 2006,
       editor = {{Solomos}, Nikolaos},
       series = {American Institute of Physics Conference Series},
       volume = {848},
        month = aug,
    publisher = {AIP},
        pages = {730-737},
          doi = {10.1063/1.2348051},
       adsurl = {https://ui.adsabs.harvard.edu/abs/2006AIPC..848..730S}
}

@ARTICLE{2008PhRvD..78f4063G,
       author = {{Gaertig}, Erich and {Kokkotas}, Kostas D.},
        title = "{Oscillations of rapidly rotating relativistic stars}",
      journal = {\prd},
         year = 2008,
        month = sep,
       volume = {78},
       number = {6},
          eid = {064063},
        pages = {064063},
          doi = {10.1103/PhysRevD.78.064063},
archivePrefix = {arXiv},
       eprint = {0809.0629},
 primaryClass = {gr-qc},
       adsurl = {https://ui.adsabs.harvard.edu/abs/2008PhRvD..78f4063G}
}

@ARTICLE{2010PhRvD..81h4019K,
       author = {{Kr{\"u}ger}, Christian and {Gaertig}, Erich and {Kokkotas}, Kostas D.},
        title = "{Oscillations and instabilities of fast and differentially rotating relativistic stars}",
      journal = {\prd},
         year = 2010,
        month = apr,
       volume = {81},
       number = {8},
          eid = {084019},
        pages = {084019},
          doi = {10.1103/PhysRevD.81.084019},
archivePrefix = {arXiv},
       eprint = {0911.2764},
 primaryClass = {astro-ph.SR},
       adsurl = {https://ui.adsabs.harvard.edu/abs/2010PhRvD..81h4019K}
}

@ARTICLE{2010PhRvD..82j4036K,
       author = {{Kastaun}, Wolfgang and {Willburger}, Beatrix and {Kokkotas}, Kostas D.},
        title = "{Saturation amplitude of the f-mode instability}",
      journal = {\prd},
         year = 2010,
        month = nov,
       volume = {82},
       number = {10},
          eid = {104036},
        pages = {104036},
          doi = {10.1103/PhysRevD.82.104036},
archivePrefix = {arXiv},
       eprint = {1006.3885},
 primaryClass = {gr-qc},
       adsurl = {https://ui.adsabs.harvard.edu/abs/2010PhRvD..82j4036K}
}

@ARTICLE{2012MNRAS.423..811C,
       author = {{Colaiuda}, A. and {Kokkotas}, K.~D.},
        title = "{Coupled polar-axial magnetar oscillations}",
      journal = {\mnras},
         year = 2012,
        month = jun,
       volume = {423},
       number = {1},
        pages = {811-821},
          doi = {10.1111/j.1365-2966.2012.20919.x},
archivePrefix = {arXiv},
       eprint = {1112.3561},
 primaryClass = {astro-ph.HE},
       adsurl = {https://ui.adsabs.harvard.edu/abs/2012MNRAS.423..811C}
}

@ARTICLE{2011PhRvL.107j1102G,
       author = {{Gaertig}, E. and {Glampedakis}, K. and {Kokkotas}, K.~D. and {Zink}, B.},
        title = "{f-Mode Instability in Relativistic Neutron Stars}",
      journal = {\prl},
         year = 2011,
        month = sep,
       volume = {107},
       number = {10},
          eid = {101102},
        pages = {101102},
          doi = {10.1103/PhysRevLett.107.101102},
archivePrefix = {arXiv},
       eprint = {1106.5512},
 primaryClass = {astro-ph.SR},
       adsurl = {https://ui.adsabs.harvard.edu/abs/2011PhRvL.107j1102G}
}

@ARTICLE{2013PhRvD..88d4052D,
       author = {{Doneva}, Daniela D. and {Gaertig}, Erich and {Kokkotas}, Kostas D. and {Kr{\"u}ger}, Christian},
        title = "{Gravitational wave asteroseismology of fast rotating neutron stars with realistic equations of state}",
      journal = {\prd},
         year = 2013,
        month = aug,
       volume = {88},
       number = {4},
          eid = {044052},
        pages = {044052},
          doi = {10.1103/PhysRevD.88.044052},
archivePrefix = {arXiv},
       eprint = {1305.7197},
 primaryClass = {astro-ph.SR},
       adsurl = {https://ui.adsabs.harvard.edu/abs/2013PhRvD..88d4052D}
}

@ARTICLE{2015PhRvD..92j4040D,
       author = {{Doneva}, Daniela D. and {Kokkotas}, Kostas D. and {Pnigouras}, Pantelis},
        title = "{Gravitational wave afterglow in binary neutron star mergers}",
      journal = {\prd},
         year = 2015,
        month = nov,
       volume = {92},
       number = {10},
          eid = {104040},
        pages = {104040},
          doi = {10.1103/PhysRevD.92.104040},
archivePrefix = {arXiv},
       eprint = {1510.00673},
 primaryClass = {gr-qc},
       adsurl = {https://ui.adsabs.harvard.edu/abs/2015PhRvD..92j4040D}
}

@ARTICLE{2020PhRvL.125k1106K,
       author = {{Kr{\"u}ger}, Christian J. and {Kokkotas}, Kostas D.},
        title = "{Fast Rotating Relativistic Stars: Spectra and Stability without Approximation}",
      journal = {\prl},
         year = 2020,
        month = sep,
       volume = {125},
       number = {11},
          eid = {111106},
        pages = {111106},
          doi = {10.1103/PhysRevLett.125.111106},
archivePrefix = {arXiv},
       eprint = {1910.08370},
 primaryClass = {gr-qc},
       adsurl = {https://ui.adsabs.harvard.edu/abs/2020PhRvL.125k1106K}
}

@ARTICLE{2020PhRvD.102f4026K,
       author = {{Kr{\"u}ger}, Christian J. and {Kokkotas}, Kostas D.},
        title = "{Dynamics of fast rotating neutron stars: An approach in the Hilbert gauge}",
      journal = {\prd},
         year = 2020,
        month = sep,
       volume = {102},
       number = {6},
          eid = {064026},
        pages = {064026},
          doi = {10.1103/PhysRevD.102.064026},
archivePrefix = {arXiv},
       eprint = {2008.04127},
 primaryClass = {gr-qc},
       adsurl = {https://ui.adsabs.harvard.edu/abs/2020PhRvD.102f4026K}
}

@ARTICLE{2021FrASS...8..166K,
       author = {{Kr{\"u}ger}, Christian J. and {Kokkotas}, Kostas D. and {Manoharan}, Praveen and {V{\"o}lkel}, Sebastian H.},
        title = "{Fast Rotating Neutron Stars: Oscillations and Instabilities}",
      journal = {Frontiers in Astronomy and Space Sciences},
         year = 2021,
        month = sep,
       volume = {8},
          eid = {166},
        pages = {166},
          doi = {10.3389/fspas.2021.736918},
archivePrefix = {arXiv},
       eprint = {2110.00393},
 primaryClass = {gr-qc},
       adsurl = {https://ui.adsabs.harvard.edu/abs/2021FrASS...8..166K}
}

@ARTICLE{2025arXiv251216971D,
       author = {{Dietrich}, Tim and {Hinderer}, Tanja and {Oertel}, Micaela and {Torres}, Conrado A. and {Andersson}, Nils and {Barta}, D{\'a}niel and {Bauswein}, Andreas and {Bonga}, B{\'e}atrice and {Branchesi}, Marica and {Fiorella Burgio}, G. and {Burrello}, Stefano and {Char}, Prasanta and {Chaty}, Sylvain and {Colonna}, Maria and {Doneva}, Daniela and {Fantina}, Anthea F. and {Fischer}, Tobias and {Garcia-Bellido}, Juan and {Ghosh}, Archisman and {Giacomazzo}, Bruno and {Gittins}, Fabian and {Graber}, Vanessa and {Gulminelli}, Francesca and {Harms}, Jan and {Kokkotas}, Kostas and {Llanes-Estrada}, Felipe J. and {Maggiore}, Michele and {Martinez-Pinedo}, Gabriel and {Maselli}, Andrea and {Mondal}, Chiranjib and {Nissanke}, Samaya and {Perez Garcia}, M Angeles and {Palomba}, Cristiano and {Pnigouras}, Pantelis and {Puecher}, Anna and {Punturo}, Michele and {Raduta}, Adriana R. and {Sagun}, Violetta and {Sedrakian}, Armen and {Stergioulas}, Nikolaos and {Tolos}, Laura and {Yakut}, Kadri and {Yazadjiev}, Stoytcho},
        title = "{ESO Expanding Horizon White Paper: Revealing the properties of matter at supranuclear densities with gravitational waves}",
      journal = {arXiv e-prints},
         year = 2025,
        month = dec,
          eid = {arXiv:2512.16971},
        pages = {arXiv:2512.16971},
          doi = {10.48550/arXiv.2512.16971},
archivePrefix = {arXiv},
       eprint = {2512.16971},
 primaryClass = {astro-ph.IM},
       adsurl = {https://ui.adsabs.harvard.edu/abs/2025arXiv251216971D}
}

@article{ThorneCampolattaro1967,
  author  = {Thorne, K. S. and Campolattaro, A.},
  title   = {Non-Radial Pulsation of General-Relativistic Stellar Models. I. Analytic Analysis for $L\geq 2$},
  journal = {The Astrophysical Journal},
  volume  = {149},
  pages   = {591--611},
  year    = {1967},
  doi     = {10.1086/149288}
}

@ARTICLE{1983ApJS...53...73L,
       author = {{Lindblom}, L. and {Detweiler}, S.~L.},
        title = "{The quadrupole oscillations of neutron stars.}",
      journal = {\apjs},
         year = 1983,
        month = sep,
       volume = {53},
        pages = {73-92},
          doi = {10.1086/190884},
       adsurl = {https://ui.adsabs.harvard.edu/abs/1983ApJS...53...73L}
}

@ARTICLE{2001PhRvD..63f4018R,
       author = {{Ruoff}, Johannes},
        title = "{New approach to the evolution of neutron star oscillations}",
      journal = {\prd},
         year = 2001,
        month = mar,
       volume = {63},
       number = {6},
          eid = {064018},
        pages = {064018},
          doi = {10.1103/PhysRevD.63.064018},
archivePrefix = {arXiv},
       eprint = {gr-qc/0003088},
 primaryClass = {gr-qc},
       adsurl = {https://ui.adsabs.harvard.edu/abs/2001PhRvD..63f4018R}
}

@ARTICLE{2001MNRAS.325.1463F,
       author = {{Font}, Jos{\'e} A. and {Dimmelmeier}, Harald and {Gupta}, Anshu and {Stergioulas}, Nikolaos},
        title = "{Axisymmetric modes of rotating relativistic stars in the Cowling approximation}",
      journal = {\mnras},
         year = 2001,
        month = aug,
       volume = {325},
       number = {4},
        pages = {1463-1470},
          doi = {10.1046/j.1365-8711.2001.04555.x},
archivePrefix = {arXiv},
       eprint = {astro-ph/0012477},
 primaryClass = {astro-ph},
       adsurl = {https://ui.adsabs.harvard.edu/abs/2001MNRAS.325.1463F}
}

@ARTICLE{2001PhRvL..86.1148S,
       author = {{Stergioulas}, N. and {Font}, Jos{\'e} A.},
        title = "{Nonlinear r-Modes in Rapidly Rotating Relativistic Stars}",
      journal = {\prl},
         year = 2001,
        month = feb,
       volume = {86},
       number = {7},
        pages = {1148-1151},
          doi = {10.1103/PhysRevLett.86.1148},
archivePrefix = {arXiv},
       eprint = {gr-qc/0007086},
 primaryClass = {gr-qc},
       adsurl = {https://ui.adsabs.harvard.edu/abs/2001PhRvL..86.1148S}
}

@ARTICLE{2002PhRvD..65h4024F,
       author = {{Font}, Jos{\'e} A. and {Goodale}, Tom and {Iyer}, Sai and {Miller}, Mark and {Rezzolla}, Luciano and {Seidel}, Edward and {Stergioulas}, Nikolaos and {Suen}, Wai-Mo and {Tobias}, Malcolm},
        title = "{Three-dimensional numerical general relativistic hydrodynamics. II. Long-term dynamics of single relativistic stars}",
      journal = {\prd},
         year = 2002,
        month = apr,
       volume = {65},
       number = {8},
          eid = {084024},
        pages = {084024},
          doi = {10.1103/PhysRevD.65.084024},
archivePrefix = {arXiv},
       eprint = {gr-qc/0110047},
 primaryClass = {gr-qc},
       adsurl = {https://ui.adsabs.harvard.edu/abs/2002PhRvD..65h4024F}
}

@ARTICLE{2005MNRAS.357.1029T,
       author = {{Tsui}, L.~K. and {Leung}, P.~T.},
        title = "{Universality in quasi-normal modes of neutron stars}",
      journal = {\mnras},
         year = 2005,
        month = mar,
       volume = {357},
       number = {3},
        pages = {1029-1037},
          doi = {10.1111/j.1365-2966.2005.08710.x},
archivePrefix = {arXiv},
       eprint = {gr-qc/0412024},
 primaryClass = {gr-qc},
       adsurl = {https://ui.adsabs.harvard.edu/abs/2005MNRAS.357.1029T}
}

@ARTICLE{2005ApJ...631..495T,
       author = {{Tsui}, L.~K. and {Leung}, P.~T.},
        title = "{Perturbative Analysis of Universality and Individuality in Gravitational Waves from Neutron Stars}",
      journal = {\apj},
         year = 2005,
        month = sep,
       volume = {631},
       number = {1},
        pages = {495-505},
          doi = {10.1086/432525},
archivePrefix = {arXiv},
       eprint = {gr-qc/0505113},
 primaryClass = {gr-qc},
       adsurl = {https://ui.adsabs.harvard.edu/abs/2005ApJ...631..495T}
}

@ARTICLE{2005ApJ...632L.111S,
       author = {{Strohmayer}, Tod E. and {Watts}, Anna L.},
        title = "{Discovery of Fast X-Ray Oscillations during the 1998 Giant Flare from SGR 1900+14}",
      journal = {\apjl},
         year = 2005,
        month = oct,
       volume = {632},
       number = {2},
        pages = {L111-L114},
          doi = {10.1086/497911},
archivePrefix = {arXiv},
       eprint = {astro-ph/0508206},
 primaryClass = {astro-ph},
       adsurl = {https://ui.adsabs.harvard.edu/abs/2005ApJ...632L.111S}
}

@ARTICLE{2005PhRvL..95o1101T,
       author = {{Tsui}, L.~K. and {Leung}, P.~T.},
        title = "{Probing the Interior of Neutron Stars with Gravitational Waves}",
      journal = {\prl},
         year = 2005,
        month = oct,
       volume = {95},
       number = {15},
          eid = {151101},
        pages = {151101},
          doi = {10.1103/PhysRevLett.95.151101},
archivePrefix = {arXiv},
       eprint = {astro-ph/0506681},
 primaryClass = {astro-ph},
       adsurl = {https://ui.adsabs.harvard.edu/abs/2005PhRvL..95o1101T}
}

@ARTICLE{2006MNRAS.368.1609D,
       author = {{Dimmelmeier}, Harald and {Stergioulas}, Nikolaos and {Font}, Jos{\'e} A.},
        title = "{Non-linear axisymmetric pulsations of rotating relativistic stars in the conformal flatness approximation}",
      journal = {\mnras},
         year = 2006,
        month = jun,
       volume = {368},
       number = {4},
        pages = {1609-1630},
          doi = {10.1111/j.1365-2966.2006.10274.x},
archivePrefix = {arXiv},
       eprint = {astro-ph/0511394},
 primaryClass = {astro-ph},
       adsurl = {https://ui.adsabs.harvard.edu/abs/2006MNRAS.368.1609D}
}

@ARTICLE{2020PhRvD.101f4052D,
       author = {{De Pietri}, Roberto and {Feo}, Alessandra and {Font}, Jos{\'e} A. and {L{\"o}ffler}, Frank and {Pasquali}, Michele and {Stergioulas}, Nikolaos},
        title = "{Numerical-relativity simulations of long-lived remnants of binary neutron star mergers}",
      journal = {\prd},
         year = 2020,
        month = mar,
       volume = {101},
       number = {6},
          eid = {064052},
        pages = {064052},
          doi = {10.1103/PhysRevD.101.064052},
archivePrefix = {arXiv},
       eprint = {1910.04036},
 primaryClass = {gr-qc},
       adsurl = {https://ui.adsabs.harvard.edu/abs/2020PhRvD.101f4052D}
}

@ARTICLE{2010PhRvD..81h4055Z,
       author = {{Zink}, Burkhard and {Korobkin}, Oleg and {Schnetter}, Erik and {Stergioulas}, Nikolaos},
        title = "{Frequency band of the f-mode Chandrasekhar-Friedman-Schutz instability}",
      journal = {\prd},
         year = 2010,
        month = apr,
       volume = {81},
       number = {8},
          eid = {084055},
        pages = {084055},
          doi = {10.1103/PhysRevD.81.084055},
archivePrefix = {arXiv},
       eprint = {1003.0779},
 primaryClass = {astro-ph.SR},
       adsurl = {https://ui.adsabs.harvard.edu/abs/2010PhRvD..81h4055Z}
}

@ARTICLE{2013PhRvD..88b3009Y,
       author = {{Yagi}, Kent and {Yunes}, Nicol{\'a}s},
        title = "{I-Love-Q relations in neutron stars and their applications to astrophysics, gravitational waves, and fundamental physics}",
      journal = {\prd},
         year = 2013,
        month = jul,
       volume = {88},
       number = {2},
          eid = {023009},
        pages = {023009},
          doi = {10.1103/PhysRevD.88.023009},
archivePrefix = {arXiv},
       eprint = {1303.1528},
 primaryClass = {gr-qc},
       adsurl = {https://ui.adsabs.harvard.edu/abs/2013PhRvD..88b3009Y}
}

@ARTICLE{2013Sci...341..365Y,
       author = {{Yagi}, Kent and {Yunes}, Nicol{\'a}s},
        title = "{I-Love-Q: Unexpected Universal Relations for Neutron Stars and Quark Stars}",
      journal = {Science},
         year = 2013,
        month = jul,
       volume = {341},
       number = {6144},
        pages = {365-368},
          doi = {10.1126/science.1236462},
archivePrefix = {arXiv},
       eprint = {1302.4499},
 primaryClass = {gr-qc},
       adsurl = {https://ui.adsabs.harvard.edu/abs/2013Sci...341..365Y}
}

@ARTICLE{2013MNRAS.430.1811G,
       author = {{Gabler}, Michael and {Cerd{\'a}-Dur{\'a}n}, Pablo and {Font}, Jos{\'e} A. and {M{\"u}ller}, Ewald and {Stergioulas}, Nikolaos},
        title = "{Magneto-elastic oscillations of neutron stars: exploring different magnetic field configurations}",
      journal = {\mnras},
         year = 2013,
        month = apr,
       volume = {430},
       number = {3},
        pages = {1811-1831},
          doi = {10.1093/mnras/sts721},
archivePrefix = {arXiv},
       eprint = {1208.6443},
 primaryClass = {astro-ph.SR},
       adsurl = {https://ui.adsabs.harvard.edu/abs/2013MNRAS.430.1811G}
}

@ARTICLE{2026JCAP...03..081A,
 author = {{Abac}, Adrian and {Abramo}, Raul and  {et. al.}},
      title = "{The Science of the Einstein Telescope}",
      journal = {\jcap},
         year = 2026,
        month = mar,
       volume = {2026},
       number = {3},
          eid = {081},
        pages = {081},
          doi = {10.1088/1475-7516/2026/03/081},
archivePrefix = {arXiv},
       eprint = {2503.12263},
 primaryClass = {gr-qc},
       adsurl = {https://ui.adsabs.harvard.edu/abs/2026JCAP...03..081A}
}

@article{Hall2022CE,
  author = {Hall, Evan D. and others},
  title = {Cosmic Explorer: A Next-Generation Ground-Based Gravitational-Wave Observatory},
  journal = {Galaxies},
  volume = {10},
  number = {4},
  pages = {90},
  year = {2022},
  doi = {10.3390/galaxies10040090}
}

@article{Loffler2012ETK,
  author = {L{\"o}ffler, Frank and Faber, Joshua and Bentivegna, Eloisa and
            Bode, Tanja and Diener, Peter and Haas, Roland and
            Hinder, Ian and Mundim, Bruno C. and Ott, Christian D. and
            Schnetter, Erik and Allen, Gabrielle and Campanelli, Manuela and
            Laguna, Pablo},
  title = {The Einstein Toolkit: A Community Computational Infrastructure
           for Relativistic Astrophysics},
  journal = {Classical and Quantum Gravity},
  volume = {29},
  number = {11},
  pages = {115001},
  year = {2012},
  doi = {10.1088/0264-9381/29/11/115001}
}

@software{EinsteinToolkit2025,
  author       = {{Einstein Toolkit Consortium}},
  title        = {The Einstein Toolkit},
  year         = {2025},
  publisher    = {Zenodo},
  doi          = {10.5281/zenodo.15520463}
}

@article{Stergioulas1995RNS,
  author = {Stergioulas, Nikolaos and Friedman, John L.},
  title = {Comparing Models of Rapidly Rotating Relativistic Stars Constructed by Two Numerical Methods},
  journal = {Astrophysical Journal},
  volume = {444},
  pages = {306--311},
  year = {1995},
  doi = {10.1086/175605}
}

@article{Stergioulas2003RotatingStars,
  author = {Stergioulas, Nikolaos},
  title = {Rotating Stars in Relativity},
  journal = {Living Reviews in Relativity},
  volume = {6},
  number = {3},
  year = {2003},
  doi = {10.12942/lrr-2003-3}
}

@inproceedings{Kokkotas:1995av,
    author = "Kokkotas, K. D.",
    title = "{Pulsating relativistic stars}",
    booktitle = "{Les Houches School of Physics: Astrophysical Sources of Gravitational Radiation}",
    eprint = "gr-qc/9603024",
    archivePrefix = "arXiv",
    pages = "89--102",
    month = "9",
    year = "1995"
}

@ARTICLE{1993PhRvD..48.3467L,
       author = {{Leins}, M. and {Nollert}, H.-P. and {Soffel}, M.~H.},
        title = "{Nonradial oscillations of neutron stars: A new branch of strongly damped normal modes}",
      journal = {\prd},
         year = 1993,
        month = oct,
       volume = {48},
       number = {8},
        pages = {3467-3472},
          doi = {10.1103/PhysRevD.48.3467},
       adsurl = {https://ui.adsabs.harvard.edu/abs/1993PhRvD..48.3467L}
}

@ARTICLE{2017LRR....20....7P,
       author = {{Paschalidis}, Vasileios and {Stergioulas}, Nikolaos},
        title = "{Rotating stars in relativity}",
      journal = {Living Reviews in Relativity},
         year = 2017,
        month = dec,
       volume = {20},
       number = {1},
          eid = {7},
        pages = {7},
          doi = {10.1007/s41114-017-0008-x},
archivePrefix = {arXiv},
       eprint = {1612.03050},
 primaryClass = {astro-ph.HE},
       adsurl = {https://ui.adsabs.harvard.edu/abs/2017LRR....20....7P}
}

@phdthesis{2017Thanasis,
  author  = {Athanasios Stavropoulos},
  title   = {Gravitational Wave Asteroseismology from Rapidly Rotating Neutron Stars},
  school  = {{Georgia Institute of Technology}},
  address = {Atlanta, Georgia, USA},
  year    = {2017}
}

@ARTICLE{2026A&A...708A.133J,
       author = {{Jaraba}, Santiago and {Novak}, J{\'e}r{\^o}me and {Oertel}, Micaela},
        title = "{Numerical simulations of oscillating and differentially rotating neutron stars}",
      journal = {\aap},
         year = 2026,
        month = apr,
       volume = {708},
          eid = {A133},
        pages = {A133},
          doi = {10.1051/0004-6361/202658989},
archivePrefix = {arXiv},
       eprint = {2601.10550},
 primaryClass = {gr-qc},
       adsurl = {https://ui.adsabs.harvard.edu/abs/2026A&A...708A.133J}
}

@article{Sarkar1995MatrixPencil,
  author  = {Sarkar, T. K. and Pereira-Filho, O. M.},
  title   = {Using the Matrix Pencil Method to Estimate the Parameters of a Sum of Complex Exponentials},
  journal = {IEEE Antennas and Propagation Magazine},
  year    = {1995},
  volume  = {37},
  number  = {1},
  pages   = {48--55},
  doi     = {10.1109/74.370583}
}

@ARTICLE{2021MNRAS.503..850I,
       author = {{Iosif}, Panagiotis and {Stergioulas}, Nikolaos},
        title = "{Equilibrium sequences of differentially rotating stars with post-merger-like rotational profiles}",
      journal = {\mnras},
         year = 2021,
        month = may,
       volume = {503},
       number = {1},
        pages = {850-866},
          doi = {10.1093/mnras/stab392},
archivePrefix = {arXiv},
       eprint = {2011.10612},
 primaryClass = {gr-qc},
       adsurl = {https://ui.adsabs.harvard.edu/abs/2021MNRAS.503..850I}
}

@ARTICLE{2017PhRvD..96d3004H,
       author = {{Hanauske}, Matthias and {Takami}, Kentaro and {Bovard}, Luke and {Rezzolla}, Luciano and {Font}, Jos{\'e} A. and {Galeazzi}, Filippo and {St{\"o}cker}, Horst},
        title = "{Rotational properties of hypermassive neutron stars from binary mergers}",
      journal = {\prd},
         year = 2017,
        month = aug,
       volume = {96},
       number = {4},
          eid = {043004},
        pages = {043004},
          doi = {10.1103/PhysRevD.96.043004},
archivePrefix = {arXiv},
       eprint = {1611.07152},
 primaryClass = {gr-qc},
       adsurl = {https://ui.adsabs.harvard.edu/abs/2017PhRvD..96d3004H}
}

@ARTICLE{2002A&A...388..917D,
       author = {{Dimmelmeier}, H. and {Font}, J.~A. and {M{\"u}ller}, E.},
        title = "{Relativistic simulations of rotational core collapse I. Methods, initial models, and code tests}",
      journal = {\aap},
         year = 2002,
        month = jun,
       volume = {388},
        pages = {917-935},
          doi = {10.1051/0004-6361:20020563},
archivePrefix = {arXiv},
       eprint = {astro-ph/0204288},
 primaryClass = {astro-ph},
       adsurl = {https://ui.adsabs.harvard.edu/abs/2002A&A...388..917D}
}

@ARTICLE{2002A&A...393..523D,
       author = {{Dimmelmeier}, H. and {Font}, J.~A. and {M{\"u}ller}, E.},
        title = "{Relativistic simulations of rotational core collapse II. Collapse dynamics and gravitational radiation}",
      journal = {\aap},
         year = 2002,
        month = oct,
       volume = {393},
        pages = {523-542},
          doi = {10.1051/0004-6361:20021053},
archivePrefix = {arXiv},
       eprint = {astro-ph/0204289},
 primaryClass = {astro-ph},
       adsurl = {https://ui.adsabs.harvard.edu/abs/2002A&A...393..523D}
}

@ARTICLE{2012PhRvD..86f3001B,
       author = {{Bauswein}, A. and {Janka}, H.-T. and {Hebeler}, K. and {Schwenk}, A.},
        title = "{Equation-of-state dependence of the gravitational-wave signal from the ring-down phase of neutron-star mergers}",
      journal = {\prd},
         year = 2012,
        month = sep,
       volume = {86},
       number = {6},
          eid = {063001},
        pages = {063001},
          doi = {10.1103/PhysRevD.86.063001},
archivePrefix = {arXiv},
       eprint = {1204.1888},
 primaryClass = {astro-ph.SR},
       adsurl = {https://ui.adsabs.harvard.edu/abs/2012PhRvD..86f3001B}
}

@ARTICLE{2011MNRAS.418..427S,
       author = {{Stergioulas}, Nikolaos and {Bauswein}, Andreas and {Zagkouris}, Kimon and {Janka}, Hans-Thomas},
        title = "{Gravitational waves and non-axisymmetric oscillation modes in mergers of compact object binaries}",
      journal = {\mnras},
         year = 2011,
        month = nov,
       volume = {418},
       number = {1},
        pages = {427-436},
          doi = {10.1111/j.1365-2966.2011.19493.x},
archivePrefix = {arXiv},
       eprint = {1105.0368},
 primaryClass = {gr-qc},
       adsurl = {https://ui.adsabs.harvard.edu/abs/2011MNRAS.418..427S}
}

@ARTICLE{2009PhRvD..79j4003B,
       author = {{Bondarescu}, Ruxandra and {Teukolsky}, Saul A. and {Wasserman}, Ira},
        title = "{Spinning down newborn neutron stars: Nonlinear development of the r-mode instability}",
      journal = {\prd},
         year = 2009,
        month = may,
       volume = {79},
       number = {10},
          eid = {104003},
        pages = {104003},
          doi = {10.1103/PhysRevD.79.104003},
archivePrefix = {arXiv},
       eprint = {0809.3448},
 primaryClass = {astro-ph},
       adsurl = {https://ui.adsabs.harvard.edu/abs/2009PhRvD..79j4003B}
}

@ARTICLE{2026PhRvD.113f4036F,
       author = {{Fontbut{\'e}}, Joan and {Bernuzzi}, Sebastiano and {Albanesi}, Simone and {Radice}, David and {Rashti}, Alireza and {Cook}, William and {Daszuta}, Boris and {Nagar}, Alessandro},
        title = "{Covariant and gauge-invariant metric-based gravitational-waves extraction in numerical relativity}",
      journal = {\prd},
         year = 2026,
        month = mar,
       volume = {113},
       number = {6},
          eid = {064036},
        pages = {064036},
          doi = {10.1103/ndls-mfrn},
archivePrefix = {arXiv},
       eprint = {2508.03799},
 primaryClass = {gr-qc},
       adsurl = {https://ui.adsabs.harvard.edu/abs/2026PhRvD.113f4036F}
}

@ARTICLE{2020JHEAp..27...33L,
       author = {{Lucca}, Matteo and {Sagunski}, Laura},
        title = "{The lifetime of binary neutron star merger remnants}",
      journal = {Journal of High Energy Astrophysics},
         year = 2020,
       volume = {27},
        pages = {33--37},
          doi = {10.1016/j.jheap.2020.04.003},
archivePrefix = {arXiv},
       eprint = {1909.08631},
 primaryClass = {astro-ph.HE}
}

@ARTICLE{2019ApJ...876..139G,
       author = {{Gill}, Ramandeep and {Nathanail}, Antonios and
                 {Rezzolla}, Luciano},
        title = "{When Did the Remnant of GW170817 Collapse to a Black Hole?}",
      journal = {\apj},
         year = 2019,
        month = may,
       volume = {876},
       number = {2},
          eid = {139},
        pages = {139},
          doi = {10.3847/1538-4357/ab16da},
archivePrefix = {arXiv},
       eprint = {1901.04138},
 primaryClass = {astro-ph.HE}
}

@article{q1ys-h13y,
  title = {Fundamental modes of rotating neutron stars with various degrees of differential rotation in dynamical spacetimes},
  author = {Yip, Anson Ka Long and Cheong, Patrick Chi-Kit and Li, Tjonnie Guang Feng},
  journal = {Phys. Rev. D},
  volume = {112},
  issue = {6},
  pages = {063057},
  numpages = {11},
  year = {2025},
  month = {Sep},
  publisher = {American Physical Society},
  doi = {10.1103/q1ys-h13y},
  url = {https://link.aps.org/doi/10.1103/q1ys-h13y}
}

@Article{Baiotti:2004wn,
  requested-for ="EinsteinEvolve/GRHydro",
  author =       "Luca Baiotti and Ian Hawke and Pedro J. Montero and
                  Frank L{\"o}ffler and Luciano Rezzolla and Nikolaos
                  Stergioulas and Jose A. Font and Ed Seidel",
  title =        "{Three-dimensional relativistic simulations of
                  rotating neutron star collapse to a Kerr black
                  hole}",
  journal =      "Phys. Rev. D",
  volume =       71,
  year =         2005,
  pages =        024035,
  eprint =       "arXiv:gr-qc/0403029",
  adsurl =
                  {https://www.slac.stanford.edu/spires/find/hep/www?rawcmd=find+doi+10.1103/PhysRevD.71.024035},
  doi =          "10.1103/PhysRevD.71.024035",
  SLACcitation = "%%CITATION = GR-QC/0403029;%%"
}

@Misc{EinsteinToolkit:2026_05,
  requested-for ={EinsteinToolkit},
  author       = {Steven R. Brandt and Beyhan Karakas and Cheng-Hsin Cheng and Peter Diener and Deborah Ferguson and
                  Noora Ghadiri and Roland Haas and Rahime Matur and Maxwell Rizzo and Lucas Timotheo Sanches and Yuvraj Sharma and
                  Bing-Jyun Tsao and Leonardo Werneck and David Boyer and Gabriele Bozzola and Marco Brito and Samuel Cupp and
                  Zachariah Etienne and Bruno Giacomazzo and Liwei Ji and Benjamin Meyers and Max Morris and Jordan Nicoules and
                  Chloe B. Richards and Erik Schnetter and Samuel Tootle and Miguel Alcubierre and Daniela Alic and Gabrielle Allen and
                  Marcus Ansorg and Federico G. Lopez Armengol and Maria Babiuc-Hamilton and Luca Baiotti and Werner Benger and
                  Eloisa Bentivegna and Sebastiano Bernuzzi and Krishiv Bhatia and Tanja Bode and Brockton Brendal and
                  Bernd Bruegmann and Manuela Campanelli and Michail Chabanov and Federico Cipolletta and Giovanni Corvino and
                  Roberto De Pietri and Alexandru Dima and Harry Dimmelmeier and Jake Doherty and Rion Dooley and Nils Dorband and
                  Matthew Elley and Yaakoub El Khamra and Lorenzo Ennoggi and Joshua Faber and Giuseppe Ficarra and Toni Font and
                  Joachim Frieben and Tom Goodale and Carsten Gundlach and Ian Hawke and Scott Hawley and Ian Hinder and
                  E. A. Huerta and Sascha Husa and Taishi Ikeda and Sai Iyer and Terrence Pierre Jacques and Daniel Johnson and
                  Abhishek V. Joshi and Jay Kalinani and Anuj Kankani and Wolfgang Kastaun and Thorsten Kellermann and
                  Andrew Knapp and Michael Koppitz and Pablo Laguna and Gerd Lanferman and Paul Lasky and Frank Loffler and
                  Hayley Macpherson and Ivan Markin and Joan Masso and Lars Menger and Andre Merzky and Jonah Maxwell Miller and
                  Mark Miller and Philipp Moesta and Pedro Montero and Bruno Mundim and Patrick Nelson and Andrea Nerozzi and
                  Scott C. Noble and Christian Ott and Ludwig Jens Papenfort and Ravi Paruchuri and Michal Pirog and
                  Denis Pollney and Daniel Price and David Radice and Thomas Radke and Christian Reisswig and
                  Luciano Rezzolla and David Rideout and Matei Ripeanu and Lorenzo Sala and Jascha A Schewtschenko and
                  Bernard Schutz and Ed Seidel and Eric Seidel and John Shalf and Swapnil Shankar and Ken Sible and
                  Ulrich Sperhake and Nikolaos Stergioulas and Wai-Mo Suen and Bela Szilagyi and Ryoji Takahashi and
                  Michael Thomas and Jonathan Thornburg and Chi Tian and Wolfgang Tichy and Malcolm Tobias and
                  Aaryn Tonita and Paul Walker and Mew-Bing Wan and Barry Wardell and Helvi Witek and Yumeng Xu and
                  Miguel Zilhao and Burkhard Zink and Yosef Zlochower},
  title        = {The Einstein Toolkit},
  month        = jul,
  year         = 2026,
  publisher    = {Zenodo},
  version      = {The "Hypatia" release, ET\_2026\_05},
  doi          = {10.5281/zenodo.21298233},
  url          = {https://doi.org/10.5281/zenodo.21298233},
}

@article{Teukolsky:1982nz,
    author = "Teukolsky, Saul A.",
    title = "{Linearized quadrupole waves in general relativity and the motion of test particles}",
    journal = "Phys. Rev. D",
    volume = "26",
    pages = "745--750",
    year = "1982",
    doi = "10.1103/PhysRevD.26.745"
}

@article{Leaver:1985ax,
    author = "Leaver, E. W.",
    title = "{An analytic representation for the quasi-normal modes of Kerr black holes}",
    journal = "Proc. R. Soc. Lond. A",
    volume = "402",
    pages = "285--298",
    year = "1985",
    doi = "10.1098/rspa.1985.0119"
}

@article{Cardoso:2008bp,
    author = "Cardoso, Vitor and Miranda, Alex S. and Berti, Emanuele and Witek, Helvi and Zanchin, Vilson T.",
    title = "{Geodesic stability, Lyapunov exponents and quasinormal modes}",
    eprint = "0812.1806",
    archivePrefix = "arXiv",
    primaryClass = "hep-th",
    journal = "Phys. Rev. D",
    volume = "79",
    pages = "064016",
    year = "2009"
}

@ARTICLE{2018PhRvL.120v1101D,
       author = {{De Pietri}, Roberto and {Feo}, Alessandra and {Font}, Jos{\'e} A. and {L{\"o}ffler}, Frank and
                 {Maione}, Francesco and {Pasquali}, Michele and {Stergioulas}, Nikolaos},
        title = "{Convective Excitation of Inertial Modes in Binary Neutron Star Mergers}",
      journal = {\prl},
         year = 2018,
       volume = {120},
       number = {22},
          eid = {221101},
        pages = {221101},
          doi = {10.1103/PhysRevLett.120.221101},
archivePrefix = {arXiv},
       eprint = {1802.03288},
 primaryClass = {gr-qc}
}

@ARTICLE{2001IJMPD..10..381A,
       author = {{Andersson}, Nils and {Kokkotas}, Kostas D.},
        title = "{The R-Mode Instability in Rotating Neutron Stars}",
      journal = {International Journal of Modern Physics D},
         year = 2001,
        month = jan,
       volume = {10},
       number = {4},
        pages = {381-441},
          doi = {10.1142/S0218271801001062},
archivePrefix = {arXiv},
       eprint = {gr-qc/0010102},
 primaryClass = {gr-qc},
       adsurl = {https://ui.adsabs.harvard.edu/abs/2001IJMPD..10..381A}
}

@ARTICLE{1999ApJ...521..764L,
       author = {{Lockitch}, Keith H. and {Friedman}, John L.},
        title = "{Where are the R-Modes of Isentropic Stars?}",
      journal = {\apj},
         year = 1999,
       volume = {521},
        pages = {764-788},
          doi = {10.1086/307580},
archivePrefix = {arXiv},
       eprint = {gr-qc/9812019},
 primaryClass = {gr-qc}
}

@ARTICLE{2001PhRvD..63b4019L,
       author = {{Lockitch}, Keith H. and {Andersson}, Nils and {Friedman}, John L.},
        title = "{Rotational modes of relativistic stars: Analytic results}",
      journal = {\prd},
         year = 2001,
       volume = {63},
       number = {2},
          eid = {024019},
        pages = {024019},
          doi = {10.1103/PhysRevD.63.024019},
archivePrefix = {arXiv},
       eprint = {gr-qc/0008019},
 primaryClass = {gr-qc}
}

@ARTICLE{2008PhRvD..77l4019K,
       author = {{Kastaun}, Wolfgang},
        title = "{Inertial modes of rigidly rotating neutron stars in Cowling approximation}",
      journal = {\prd},
         year = 2008,
       volume = {77},
       number = {12},
          eid = {124019},
        pages = {124019},
          doi = {10.1103/PhysRevD.77.124019},
archivePrefix = {arXiv},
       eprint = {0804.1151},
 primaryClass = {gr-qc}
}

@BOOK{2013rrs..book.....F,
       author = {{Friedman}, John L. and {Stergioulas}, Nikolaos},
        title = "{Rotating Relativistic Stars}",
    publisher = {Cambridge University Press},
      address = {Cambridge},
       series = {Cambridge Monographs on Mathematical Physics},
         year = 2013,
          doi = {10.1017/CBO9780511977596}
}

@ARTICLE{2026APSOS...100121T,
       author = {{Tinto}, Massimo and {Dhurandhar}, Sanjeev and {Raj}, Harshit},
        title = "{Detection of gravitational wave modes in third generation detectors}",
      journal = {APS Open Science},
         year = 2026,
        month = sep,
       volume = {1},
          eid = {000121},
        pages = {000121},
          doi = {10.1103/gk3w-ngxw},
archivePrefix = {arXiv},
       eprint = {2603.20928},
 primaryClass = {gr-qc},
       adsurl = {https://ui.adsabs.harvard.edu/abs/2026APSOS...100121T}
}

@ARTICLE{1990PhRvD..41..374S,
       author = {{Seidel}, Edward and {Iyer}, Sai},
        title = "{Black-hole normal modes: A WKB approach. IV. Kerr black holes}",
      journal = {\prd},
         year = 1990,
        month = jan,
       volume = {41},
       number = {2},
        pages = {374-382},
          doi = {10.1103/PhysRevD.41.374},
       adsurl = {https://ui.adsabs.harvard.edu/abs/1990PhRvD..41..374S}
}

@ARTICLE{1991ApJ...373..213I,
       author = {{Ipser}, James R. and {Lindblom}, Lee},
        title = "{The Oscillations of Rapidly Rotating Newtonian Stellar Models. II. Dissipative Effects}",
      journal = {\apj},
         year = 1991,
        month = may,
       volume = {373},
        pages = {213},
       adsurl = {https://ui.adsabs.harvard.edu/abs/1991ApJ...373..213I}
}

\appendix

\section{Numerical setup} \label{app:numerics}

Two sets of evolutions enter this work: the density-perturbed evolutions, from which the fluid modes of
Sec.~\ref{sec:fluid} are extracted, and the pulse-excited evolutions, from which the $w$-modes of
Sec.~\ref{sec:wmodes} are extracted (Appendix~\ref{app:gaussian}). Both use the evolution scheme and the
refinement hierarchy described below; they differ in the initial perturbation, in the position of the outer
boundary and in the extraction radii. The density-perturbed evolutions were performed twice: in
addition to the original set, fifteen sequences of the B, II, T and Z families were evolved a second time ($135$
evolutions) with the perturbation of Eq.~\eqref{eq:perturbation} confined to the star, so that it peaks at about half
the stellar radius (Appendix~\ref{app:perturbation}); the pulse-excited set comprises \gwNruns{} evolutions.
This appendix also collects the tests of the numerical setup: outer boundary
and extraction radius (Appendix~\ref{app:boundary}), spatial resolution and placement of the refinement boundaries
(Appendix~\ref{app:resolution}), time step (Appendix~\ref{app:convergence}), and an evolution of an unperturbed
star (Appendix~\ref{app:control}).

\subsection{Evolution scheme}
\label{app:scheme}

The spacetime is evolved with \texttt{ML\_BSSN} in the BSSN
formulation, using $1+\log$ slicing for the lapse and a
$\Gamma$-driver condition for the shift, with the advection terms
retained in both gauge equations. The relativistic hydrodynamics is
solved with \texttt{GRHydro} using WENO reconstruction of the primitive
variables and an HLLE approximate Riemann solver; the reconstruction is
applied to $W v^{i}$ rather than to $v^{i}$ in order to improve
robustness at large Lorentz factors. Both sectors are integrated with a
fourth-order Runge--Kutta scheme and a Berger--Oliger time refinement factor of two between successive levels,
so that the Courant factor $\Delta t/\Delta x$ is the same on all levels. We use $\Delta t/\Delta x=0.25$; for
some sequences and for several of the most rapidly rotating models it was reduced to $0.20$ or $0.15$ for
stability.  Prolongation between levels is fifth
order in space and second order in time, with three ghost zones, and the outer boundary is
treated with radiative (\texttt{NewRad}) conditions. An artificial
atmosphere with $\rho_{\rm atm}/\rho_c \sim 10^{-8}$ fills the exterior.

Since the imposed perturbation has $(\ell,|m|)=(2,2)$ symmetry, only
half of the domain is evolved in the azimuthal direction, a
$\pi$-rotation symmetry being imposed about the rotation axis together
with a reflection symmetry across the equatorial plane. Odd azimuthal numbers $m$ are therefore excluded by
construction (we find $|\Psi_4^{33}|\sim10^{-11}$, compared with $|\Psi_4^{22}|\sim10^{-7}$). The Cartesian grid
and the cubic refinement boxes are in addition invariant under rotations by $\pi/2$\ about the
rotation axis. The truncation errors made in representing the axisymmetric equilibrium on this grid share this
fourfold symmetry and can therefore contain only azimuthal components with $m$ a multiple of four
($m=0,\pm4,\pm8,\dots$). The grid can thus excite axisymmetric ($m=0$) oscillations and contaminate the
$\ell=m=4$ component of $\Psi_4$, but it does not contribute to the $m=\pm2$ modes studied here, which are
excited by the imposed perturbation alone; the unperturbed control run of Appendix~\ref{app:control}
confirms this.

\subsection{Mesh refinement hierarchy and wave extraction}
\label{app:grid}

The grid structure is summarised in Table~\ref{tab:grid}. Five nested
levels are centred on the star, each halving the grid spacing of the
previous one. The half-widths are coordinate extents. The coarsest level extends to $92\,M_\odot$ in the
density-perturbed evolutions and to $250\,M_\odot$ in the pulse-excited ones; the finer levels are the same in
both sets.

The circumferential equatorial radii of our models lie in the range $R_e\simeq6.8$--$12.7\,M_\odot$
($10$--$19$~km)%
; the corresponding coordinate radii on the grid are smaller. For a nonrotating
star of mass $M$ and circumferential radius $R$ the coordinate (isotropic) radius is
$r=\frac12\big[R-M+\sqrt{R(R-2M)}\,\big]$, which ranges from $4.4$ (Z2.7) to $8.1\,M_\odot$ (B0.9) for our models.
With rotation the coordinate equatorial radius grows, by up to about $40\%$ (B1.7 and B2.1 at $r_p/r_e\simeq0.59$;
the largest value is $r_e\simeq10.9\,M_\odot$, for B0.9 at $r_p/r_e=0.62$), while the polar radius decreases.
 For the rotating models we
evaluate the same expression with the gravitational mass and the circumferential equatorial radius; for the models
re-evolved for this work it agrees with the coordinate radius measured from the density at $t=0$ to within
$0.3\,M_\odot$, i.e.\ about two finest-level spacings. The finest level (half-width $7\,M_\odot$,
$\Delta x\simeq185$~m) therefore contains the whole star for all models of the most compact sequences (Z1.8--Z2.7,
T2.0 and II2.5), and for the other sequences up to a rotation rate that decreases with decreasing
compactness. For the least compact sequences (B0.9, B1.2 and B1.4, and marginally II1.0) the outer equatorial
layers lie on the next level ($\Delta x\simeq370$~m) already without rotation; for the remaining sequences they
reach it between $r_p/r_e\simeq0.95$ and $0.6$, the earlier the less compact the star. The coordinate diameter of
the nonrotating models spans $70$ (Z2.7) to $130$ (B0.9) finest-level spacings.

In the density-perturbed evolutions $\Psi_4$ is extracted on coordinate spheres of radii $r=60$, $70$, $80$ and
$90\,M_\odot$ ($r=90\,M_\odot\simeq133$~km) and decomposed into spin-weighted spherical harmonics; the fluid-mode
frequencies are identified in the density multipoles inside the star and checked against the lines
of $\Psi_4^{22}$ at $r=70$ and $90$ (Appendix~\ref{app:extraction}). In the pulse-excited evolutions $\Psi_4$ is extracted at
$r=60$--$150\,M_\odot$ (Appendix~\ref{app:gw_setup}). For the $w$-mode frequencies found there,
$f\simeq4.7$--$10.4$~kHz, the wavelengths are $\lambda\simeq29$--$64$~km, so that the extraction sphere $r=90$ lies
at $2.1$--$4.6\,\lambda$, and the coarsest level ($\Delta x=2\,M_\odot\simeq2.95$~km), on which all extraction
spheres lie, resolves a wavelength with $10$--$22$ points. For the much longer wavelength of the fundamental fluid
mode ($\lambda\simeq150$~km at 2~kHz), the extraction sphere lies at $r_{\rm ext}\simeq\lambda$. Since the present
analysis focuses on mode frequencies rather than amplitudes, the latter should be regarded as indicative.

\begin{table}[t]
\centering
\caption{Fixed-mesh-refinement hierarchy. The half-width is the coordinate radius out to which each level extends;
lengths are given both in geometrised units and in physical units. The coarsest level extends to $92\,M_\odot$ in
the density-perturbed evolutions and to $250\,M_\odot$ in the pulse-excited evolutions. In the resolution test of
Appendix~\ref{app:resolution} all spacings are multiplied by $1.25$ or $0.8$, the half-widths are unchanged.}
\label{tab:grid}
\begin{ruledtabular}
\begin{tabular}{cccc}
level & $\Delta x\ [M_\odot]$ & $\Delta x\ [\mathrm{m}]$ &
half-width $[M_\odot]$ \\
\hline
0 & $2.000$ & $2953$ & $92$ / $250$ \\
1 & $1.000$ & $1477$ & $56$ \\
2 & $0.500$ & $\phantom{0}738$ & $28$ \\
3 & $0.250$ & $\phantom{0}369$ & $14$ \\
4 & $0.125$ & $\phantom{0}185$ & $\phantom{0}7$ \\
\end{tabular}
\end{ruledtabular}
\end{table}

\subsection{Outer boundary and extraction radius}
\label{app:boundary}

In the density-perturbed evolutions the outer boundary is at $92\,M_\odot$, only $2\,M_\odot$ outside the outermost
extraction sphere. A wave reflected at the boundary would reach $r=90$ about $4\,M_\odot$ after the outgoing
signal, but $r=70$ about $44\,M_\odot$ after it. Three tests show that the boundary does not affect our results.

\textit{Propagation between $r=70$ and $90$.} The extraction spheres lie on the coarsest level, and the
propagation between them measures the numerical dispersion and dissipation there. The amplitude follows $1/r$ to
within $0.5\%$ for $|f|\le9$~kHz and $1$--$3.5\%$ at $|f|=11$--$14.5$~kHz, the phases agree to $2^\circ$, and the
measured delay ($20.96\,M_\odot$) agrees with the expected one ($21.11\,M_\odot$) to $0.7\%$. Since the wave-zone
grid is stationary, such errors act as a linear time-invariant filter, which changes amplitudes and phases but not
the complex frequencies; accordingly, frequencies and damping times fitted at $r=70$ and $90$ agree. A reflected
wave would distort the signal at $r=90$ relative to that at $r=70$; the $1/r$ agreement therefore limits any
reflected contribution during the early transient to below about $1\%$ for $|f|\le9$~kHz.

\textit{Fluid modes.} The sequences Z1.4, Z1.8, Z2.4 and Z2.7 were evolved a second time with the outer boundary
at $180\,M_\odot$. These evolutions differ from the original ones also in the perturbation, which was confined to
the star (Appendix~\ref{app:perturbation}), so their comparison bounds the combined effect. Over the nine rotation
rates and the two branches of each sequence, the $f$- and $p_1$-mode frequencies of the two sets of evolutions,
interpolated to the same $r_p/r_e$, agree to a median of $0.2\%$ ($f$) and $0.5\%$ ($p_1$). The largest differences
are $2.6\%$ for $p_1$ and, for the counter-rotating $f$-branch of the most rapidly rotating models, where its
frequency is small, $5\%$ ($\le65$~Hz); frequencies within $0.3$~kHz of zero were not compared.

\textit{$w$-modes.} The pulse-excited evolutions have the outer boundary at $250\,M_\odot$, and the radiation
reflected there does not reach the extraction spheres before the end of the fitting windows. Moving the boundary
from $140$ (B0.9, B2.1) or $180\,M_\odot$ (Z2.7) to $250\,M_\odot$ changes $\Psi_4^{22}$ at $r=70$ and $90$ by at
most $3\times10^{-4}$ of its maximum, and the $w$-mode frequencies obtained at $r=70$, $80$, $90$, $120$ and $150$
agree to $0.01$--$0.05$~kHz (Appendix~\ref{app:gw_tests}).

\subsection{Spatial resolution and refinement placement}
\label{app:resolution}

\textit{Grid spacing.} We evolved the nonrotating T1.8 model and the T1.8 model at $r_p/r_e=0.80$, both excited
by the same gravitational-wave pulse, with all grid spacings scaled: coarse spacings $\Delta x=2.5$, $2.0$
(production) and $1.6\,M_\odot$, i.e.\ finest spacings $231$, $185$ and $148$~m, with the same refinement radii,
Courant factor and outer boundary (Table~\ref{tab:gw_res} and Fig.~\ref{fig:gw_res}). Between $\Delta x=2.5$ and
$1.6$ the $w$-mode frequencies change by at most $0.2\%$ ($w_0$: $0.04\%$) and the damping times by $0.7\%$ ($w_0$),
$3\%$ ($w^+$) and $4\%$ ($w^-$); Richardson extrapolation places the production values of $\tau_0$ and $f^-$ $0.2\%$
below the continuum limit. The pulse also excites the fluid modes, weakly. In the nonrotating model the $f$- and
$p_1$-lines of $\rho_{22}$ at $r=3.2$ shift by $+0.29\%$ and $+0.14\%$ ($f$) and by $+0.33\%$ and $+0.18\%$ ($p_1$)
between successive resolutions, i.e.\ they converge with order $\simeq3$ and $\simeq2.7$; extrapolation places the
production values $0.3\%$ ($f$) and $0.4\%$ ($p_1$) below the continuum limit. (The records end at $t=500$, which
limits the absolute accuracy of these lines, but the analysis window is the same for the three runs.) The drift of
the maximum rest-mass density by $t=300$ decreases from $3.0\%$ to $2.0\%$ and $1.35\%$.

\textit{Refinement placement.} To test the placement of the refinement boundaries we evolved the rotating model
II1.8\_80 ($M=2.083\,M_\odot$, $R_e=12.87$~km, $f_{\rm rot}=1079$~Hz, $r_p/r_e=0.80$) also with the finest level
enlarged from a half-width of $7$ to $12\,M_\odot$, keeping all grid spacings, the initial data and the outer
boundary unchanged; the enlarged level contains the whole star and the full support of the perturbation. At $r=90$
the complex $\Psi_4^{22}$ over $t=80$--$160$ changes by $0.13\%$ (relative $L^2$ norm, without time shift, phase
alignment or rescaling) and its peak magnitude by $0.07\%$; the Fourier peaks shift by $0.003\%$ and $0.014\%$. Over
the whole common interval ($6.34$~ms) the waveforms differ by $3.0\%$.

\textit{Rest mass.} In the same two evolutions the total rest mass, $M_b=\int\rho W\sqrt{\gamma}\,d^3x$ including
the atmosphere, changes by at most $3.1\times10^{-4}$ (original layout) and $2.2\times10^{-7}$ (enlarged layout)
over $6.34$~ms. These are net changes; atmosphere resets and the flux through the outer boundary are not separated.
A change of $3\times10^{-4}$ in the mass would shift the $f$-mode frequency by only $\sim10^{-4}$.

\textit{Refinement boundary inside the star.} The surface of II1.8 at $r_p/r_e=0.80$ lies on the
finest level also in the original layout. We therefore repeated the test for the density-perturbed evolution of B0.9
at $r_p/r_e=0.65$ ($M=1.667\,M_\odot$, $R_e=18.16$~km, $f_{\rm rot}=831$~Hz), whose outer equatorial layers lie on
level~3 ($\Delta x\simeq370$~m) in the original layout (coordinate equatorial radius $10.5\,M_\odot$). Over the common
interval of $6.40$~ms (frequency resolution $0.16$~kHz) we find: (i) at $r=90$ the complex $\Psi_4^{22}$ changes by
$0.7\%$ over $t=80$--$160$ and its peak magnitude by $0.15\%$; over the whole interval the waveforms differ by $12\%$.
(ii) In the multipoles $\rho_{22}$ at $r=1.6$, $3.2$ and $6.4$ the $f^+$ line shifts by $0.1$--$0.2\%$ and the
$p_1^+$ line by $0.7\%$, but the amplitude of the $p_1^+$ line is about $30\%$ smaller, and that of $f^+$ $6$--$8\%$
larger, in the original layout. (iii) The weak counter-rotating $p_1^-$ line lies at $1.18$~kHz in the enlarged
layout and at $1.13$~kHz in the production evolution (Fig.~\ref{fig:Fig5}), a difference below the frequency
resolution of the record; the value of the enlarged layout agrees with the earlier nonlinear result of
Ref.~\cite{2017Thanasis} shown in Fig.~\ref{fig:Fig5}. The $f^-$ branch, near zero frequency at this rotation rate,
is not resolved in either layout. (iv) The original layout adds
broadband noise inside the star, strongest near the centre, where $\rho_{22}$ is small: the share of the spectral
power of $\rho_{22}$ above $5$~kHz is $45\%$, $6\%$ and $0.4\%$ at $r=1.6$, $3.2$ and $6.4$, against $9\%$, $1.1\%$
and $0.1\%$ in the enlarged layout. (v) In the original layout the total rest mass grows by $3\times10^{-4}$ during
the first $0.5$~ms and then linearly, to $2.7\times10^{-3}$ at $6.40$~ms, against $3\times10^{-7}$ in the enlarged
layout; the growth therefore originates at the refinement boundary inside the star. It would shift the $f$-mode
frequency by $\sim10^{-3}$, comparable to the shift measured for $f^+$. When a refinement boundary crosses the star,
the early transient and the fluid-mode frequencies therefore change by less than $1\%$, or, for the weak $p_1^-$
line, by less than the frequency resolution; only the amplitudes of the fluid modes, which are not used in this
paper, are affected appreciably.

\subsection{Time-step convergence}
\label{app:convergence}

To assess the sensitivity of the results to the temporal
resolution, we evolved the T1.4 model at $r_p/r_e=0.80$ with $\Delta t/\Delta x=0.25$, $0.125$ and $0.0625$, keeping
the spatial grid, mesh-refinement hierarchy, and all other numerical parameters fixed. During the early-time
transient of $\Psi^{22}_4$ the pairwise differences of the complex waveform exhibit clear
self-convergent behaviour. A norm-based comparison over the main
transient gives an effective temporal convergence order
$p\simeq2.2$. This value is consistent with the second-order
temporal prolongation used between mesh-refinement levels, and the frequencies of the dominant spectral lines of
the transient agree among the three runs to better than $0.15\%$. Besides the $w$-mode signal,
this transient contains the response of the spacetime to the constraint violation of the density-perturbed initial
data (Appendix~\ref{app:gw_junk}). The test therefore measures the time-discretization error of the evolution
rather than the accuracy of the $w$-modes. The $w$-mode values of Sec.~\ref{sec:wmodes} are taken from the
pulse-excited evolutions, whose resolution test is described in Appendix~\ref{app:resolution}.

\subsection{Unperturbed control evolution}
\label{app:control}

To measure the signals generated by the grid itself, we evolved the unperturbed II1.8\_80 equilibrium on the same
grid (finest half-width $7\,M_\odot$) and compare it with the perturbed run over the first $1.7$~ms. Over
$t=80$--$160$ the $\ell=m=2$ component of $\Psi_4$ at $r=90$ is $1.3\times10^{-5}$ of its value in the perturbed run,
and over this interval it stays below
$3\times10^{-4}$; the $m=2$ density multipoles inside the star ($r=1.6$, $3.2$ and $6.4$) remain below $0.8\%$ of
the perturbed ones. The $\ell=|m|=2$ channel, from which all our frequencies are extracted, is therefore free of
grid artifacts. The $\ell=m=4$ component of $\Psi_4$, in contrast, is dominated by the grid: it is present before
any signal from the star can reach the extraction sphere, accounts for $90\%$ of the $\ell=m=4$ amplitude of the
perturbed run over $t=80$--$160$ and for all of it later, and originates at the stellar surface. We therefore
attribute no physical significance to the $\ell=m=4$ component of $\Psi_4$. The axisymmetric density multipoles
inside the star are identical in the two runs at $t=0$, but oscillate and drift by up to $1$--$5\%$ in the
unperturbed evolution, and the perturbed run follows the same curves to within $3\%$ of this change: the $m=0$
oscillations are excited by the evolution of the equilibrium initial data on the grid, not by the imposed
perturbation.

\subsection{Initial perturbation}
\label{app:perturbation}

In the density-perturbed evolutions the oscillations are excited by superposing on the stationary equilibrium a
density perturbation of the form
\begin{equation}
    \delta\rho(r,\theta,\phi) = A\,\rho_c\,
        \sin\!\left(\frac{\pi\,r}{r_s(\theta)}\right)\,
        \sin^{2}\!\theta\,\cos 2\phi \,,
    \quad r < r_s(\theta)\,,
    \label{eq:perturbation}
\end{equation}
where $\rho_c$ is the central energy density (Sec.~\ref{sec:method}) and $r_s(\theta)$ bounds the perturbed region.
In part of the evolutions the perturbation was scaled with the central rest-mass density instead of $\rho_c$, which
lowers its amplitude by a factor $1.13$--$1.27$; since the response is linear, this changes only the mode
amplitudes. We used two implementations of
Eq.~\eqref{eq:perturbation}. In the earlier evolutions (the sequences B0.9, B1.2, B1.5, B1.7, B2.1,
Z1.0, Z1.2 and Z1.4)
 the perturbation is
added by the initial-data thorn, with $r_s(\theta)$ the stellar surface and $A=10^{-3}$. In the later evolutions
(the II and T sequences and Z1.8--Z2.7) it is added by a separate thorn, with $A=10^{-4}$ and $r_s(\theta)$
the oblate spheroid
\begin{equation}
    r_s(\theta) = \frac{q\,R_{\rm pert}}
        {\sqrt{1-\left(1-q^{2}\right)\sin^{2}\!\theta}}\,,
    \qquad q \equiv \frac{r_p}{r_e}\,,
    \label{eq:pert_surface}
\end{equation}
so that $r_s=R_{\rm pert}$ at the equator and $r_s=qR_{\rm pert}$ at the pole, with $r_p/r_e$ the axis ratio of
the star. We used $R_{\rm pert}=8.5\,M_\odot$, which lies outside the coordinate surface of most models
(Appendix~\ref{app:grid}). There the negative half of $\cos2\phi$ is limited by the atmosphere floor, so that a
small amount of low-density matter, of order $10^{-5}$ of the stellar mass, is added outside the star, with $m=0$
and $m=4$ components. The extracted frequencies are insensitive to this choice: repeating the B0.9 sequence with
$R_{\rm pert}=6.4$ instead of $8.5\,M_\odot$, the three strongest peaks of the $\ell=m=2$ density multipole agree
within the frequency resolution in 25 of 27 cases (median difference $16$~Hz) and the $f$-mode frequencies within
$23$~Hz, while the mode amplitudes change by factors of up to $6$. In the second set of
density-perturbed evolutions ($A=10^{-4}$), which includes the re-evolved Z sequences of
Appendix~\ref{app:boundary}, $R_{\rm pert}$ is the coordinate radius of the nonrotating star of each sequence (for
B0.9 the coordinate equatorial radius of each model), so that the perturbation is confined to the star and peaks at
about half its radius, whereas with $R_{\rm pert}=8.5\,M_\odot$ it peaks at $4.25\,M_\odot$, in the outer layers of the
compact II, T and Z stars. For the stars common to both sets, the $f$- and $p_1$-mode frequencies agree to a median
of $0.1$--$1.5\%$ along each sequence and branch; the largest differences occur for $r_p/r_e\le0.70$ and on the
counter-rotating $f$-branch near zero frequency.
A few evolutions deviate from these settings: five T models
were run with $R_{\rm pert}=8.0\,M_\odot$, and the nonrotating II1.8 model and five rapidly rotating T1.0 models with
$A=10^{-3}$, the latter with the initial-data thorn. Since the response is linear and the frequencies do not depend
on $R_{\rm pert}$, this affects only the mode amplitudes.

The radial profile vanishes at the centre and at $r_s(\theta)$ and peaks at mid-radius; it is a trial function
chosen for its overlap with the fundamental quadrupole modes rather than an eigenfunction. After the perturbation
is applied, the pressure and specific internal energy are recomputed from the polytropic relations, so that the
added perturbation is isentropic. Both amplitudes are small enough for the response to remain in the linear regime
yet large enough for accurate mode extraction. To verify this, we evolved the II1.8 model at
$r_p/r_e=0.95$ also with $A=10^{-3}$ instead of $10^{-4}$, all else unchanged. Over the common $10.7$~ms the
frequencies of the $f^\pm$- and $p_1^\pm$-lines of $\rho_{22}$ agree to within $3$~Hz ($\leq0.1\%$, for a frequency
resolution of $94$~Hz). The $f$-mode lines and the early $\Psi_4^{22}$ transient grow by factors of $9.9$--$10.1$, as
expected for a linear response, whereas the $p_1$-lines grow by $8.2$--$8.3$: at $A=10^{-3}$ their amplitudes deviate
from linear scaling by about $20\%$, but their frequencies do not.
Only the density is perturbed: the velocity field is left unchanged and the constraints are not re-solved. The
$\ell=m=2$ part of the perturbation therefore violates the Hamiltonian constraint at order $A$,
$H_{22}=-16\pi\,\delta e_{22}$, where $\delta e$ is the change of the energy density. The early $\Psi_4$ transient of
these evolutions therefore contains, together with the $w$-mode signal, the response of the spacetime to this
violation, whereas the density response inside the star changes by less than $8\%$ and the fluid-mode frequencies
are unaffected (Appendix~\ref{app:gw_junk}).

The angular dependence $\sin^{2}\!\theta\cos 2\phi \propto
\mathrm{Re}\,Y_{22}(\theta,\phi)$ is a standing pattern, i.e.\ an equal
superposition of $m=+2$ and $m=-2$, so that both the co- and the
counter-rotating branch of each $m=2$ mode family are excited in every
simulation. Since the perturbation acts on the fluid alone, the $w$-modes are excited only indirectly; together
with the constraint violation discussed above, this is why we extract them from the pulse-excited evolutions of
Appendix~\ref{app:gaussian}, which use the same equilibria and an equal superposition of $m=\pm2$ as well.

\subsection{Mode extraction and identification}
\label{app:extraction}

\textit{Sign convention.} We analyse the complex coefficients $\Psi_4^{\ell m}(t)$ and $\rho_{\ell m}(t)$, not
only their real parts. With the azimuthal dependence $e^{im\phi}$, a contribution $A e^{-\gamma t}e^{i\omega t}$ and
the transform $\widetilde{X}(f)=\int X(t)\,e^{-2\pi i f t}\,dt$ give a peak at the signed frequency
$f_{\rm FFT}=\omega/2\pi$ and an inertial-frame pattern speed $\Omega_{\rm pat}=-\omega/m$. For $m=2$ and $\Omega>0$,
negative $f_{\rm FFT}$ therefore denotes a prograde (co-rotating) and positive $f_{\rm FFT}$ a retrograde
(counter-rotating) pattern. In corotating coordinates the signed frequency is $\omega+m\Omega$, and the CFS criterion
is $\omega(\omega+m\Omega)<0$. The mapping to the per-branch representation of Fig.~\ref{fig:Fig5} is given in its
caption.

\textit{Fluid modes.} The fluid-mode frequencies are determined from two signals: the density
coefficient $\rho_{22}(t)$ inside the star, and the gravitational-wave signal $\Psi_4^{22}(t)$ extracted at
$r=90\,M_\odot$, in which, for the great majority of the models, every frequency was double-checked. The density
coefficient is recorded on the coordinate spheres $r=6.4$ and $3.2\,M_\odot$ every $\Delta t=0.125\,M_\odot$
($0.616\,\mu$s). Since
$\rho_{22}$ is complex, a single complex FFT gives both signed branches. We use the whole record, multiply it by a
Hann window and zero-pad it to eight times its length; the frequency of each spectral maximum is then refined by
maximizing the modulus of the continuous windowed transform around it. The intrinsic resolution is the inverse record
length, $0.1$--$0.3$~kHz; the refined values locate the maxima more precisely but are not uncertainty estimates. In
the most compact models the sphere $r=6.4$ lies just outside the coordinate surface (Appendix~\ref{app:grid}) and
measures the density displaced into the atmosphere; the frequencies obtained at $r=3.2$, inside every model, agree
with those at $r=6.4$ to within $10$~Hz along the Z1.4 sequence (up to $73$~Hz for its most rapidly rotating model).
For the double check, the spectrum of $\Psi_4^{22}$ at $r=90\,M_\odot$ (and at $r=70\,M_\odot$) is
analysed in the same way after the early transient, and the frequencies of its lines are compared with those of
$\rho_{22}$: for the B sequences, for example, the $f^+$ and $p_1^+$ lines of the two signals agree to a median of $3$
and $9$~Hz (at most $63$~Hz). The spectrum of $\Psi_4$ at this distance also shows which of the modes excited inside
the star are relevant for the gravitational-wave emission: several modes that are clearly excited inside the star
appear only weakly in $\Psi_4$. This is why the density multipoles are used to identify the modes, and $\Psi_4$ to
confirm their frequencies and to assess their contribution to the emitted signal.

\textit{$w$-modes.} The $w$-mode frequencies and damping times are not taken from the density-perturbed
evolutions; they are obtained from the pulse-excited evolutions with the method of Appendix~\ref{app:gw_extraction}.

\textit{Mode identification.} In the nonrotating models the $f$- and $p_1$-modes are identified by comparison with
the boundary-value frequencies, and the branches are followed continuously in signed frequency from $\Omega=0$;
labels are not reassigned when absolute frequencies cross or a pattern changes direction. As a check on the radial
structure we compare, for each spectral peak, the complex Fourier amplitudes of $\rho_{22}$ at $r=1.6$ and $3.2$ with
that at $r=6.4$. Along the Z1.4 sequence every peak is either in phase (an even number of nodes
between the spheres) or in antiphase (one node): for $r_p/r_e\geq0.70$ within $25^\circ$ of $0^\circ$ or within
$11^\circ$ of $180^\circ$ ($30^\circ$ for weak additional lines), and within $42^\circ$ and $30^\circ$ in the most
rapidly rotating model analysed, $r_p/r_e=0.65$. The two $f$ branches and the two $p_2$ branches are in phase and the
two $p_1$ branches in antiphase at all rotation rates, including both sides of the meeting point of $f^{+}$ and
$p_1^{-}$ near $r_p/r_e\simeq0.8$;
 the counter-rotating $f$ branch passes through zero frequency at
$r_p/r_e\simeq0.78$.

\textit{Absence of an avoided crossing.} Where the counter-rotating $p_1$ branch meets the
co-rotating $f$ branch in absolute frequency, the two modes have azimuthal numbers of opposite sign; on a stationary
axisymmetric background $m$ is conserved, so that they do not couple and no avoided crossing is expected. To verify
this we evolved nine Z1.4 models with $r_p/r_e=0.85,0.84,\dots,0.77$ for $14$--$18$~ms (frequency resolution
$56$--$71$~Hz) and extracted the frequencies and the radial structure of both modes in each of them. The absolute
frequencies become equal at $r_p/r_e=0.802$ ($3.33$~kHz), and in the model with $r_p/r_e=0.80$ they are $25$~Hz
apart. Through the meeting point both branches depend smoothly on $r_p/r_e$: about a quadratic, $f^+$ deviates by
at most $2$~Hz and $p_1^-$ by at most $7$~Hz, without any repulsion of the two branches. The radial structure does
not change either: the phase of $\rho_{22}$ at $r=1.6$ relative to $r=6.4$ is $7^\circ$--$22^\circ$ for $f^+$ (no
node between the spheres) and $174^\circ$--$175^\circ$ for $p_1^-$ (one node) in all nine models, and the ratio of the
amplitudes at the two radii varies monotonically. Both lines are also present in $\Psi_4^{22}$ at $r=90\,M_\odot$,
at the same frequencies to within $6$~Hz.

\section{Fitting procedure}

The quality of a fit is quantified by two standard measures. Denoting by
$y_i$ the $N_{\rm d}$ values of the normalised frequency entering the
fit, by $\hat{y}_i$ the corresponding values predicted by the fitting
formula and by $\bar{y}$ the mean of the data, these are the coefficient
of determination
\begin{equation}
    \mathcal{R}^{2} = 1 -
        \frac{\sum_{i=1}^{N_{\rm d}}\left(y_i-\hat{y}_i\right)^{2}}
             {\sum_{i=1}^{N_{\rm d}}\left(y_i-\bar{y}\right)^{2}}\,,
    \label{eq:R2}
\end{equation}
which measures the fraction of the variance of the data accounted for by
the fit, and the root-mean-square residual
\begin{equation}
    \sigma_{\rm rms} = \left[\frac{1}{N_{\rm d}}
        \sum_{i=1}^{N_{\rm d}}\left(y_i-\hat{y}_i\right)^{2}\right]^{1/2}\,,
    \label{eq:sigmarms}
\end{equation}
which gives the typical deviation of an individual model from the
relation. Since the fitted quantities are ratios, $\sigma_{\rm rms}$ is
dimensionless and may be read directly as a fractional accuracy. We use
the calligraphic $\mathcal{R}^{2}$ so as not to confuse it with the
stellar radius. No correction for the number of degrees of freedom is
applied in Eq.~\eqref{eq:sigmarms}. Both measures are evaluated
separately for the two rotational branches, each fit being performed simultaneously
on both branches but assessed on each in turn.

Finally, we note that $\mathcal{R}^{2}$ is sensitive to the dynamic
range of the fitted quantity and not only to the size of the residuals,
since the denominator of Eq.~\eqref{eq:R2} is the total variance of the
data. For relations in which the fitted quantity varies only weakly
across the sample, $\sigma_{\rm rms}$ is therefore the more meaningful
figure of merit of the two.

\section{$w$-modes from Gaussian gravitational-wave pulses}
\label{app:gaussian}

The $w$-mode frequencies and damping times of Sec.~\ref{sec:wmodes} are taken from a second set of evolutions,
in which the equilibrium star is not perturbed and the $w$-modes are excited by an incoming quadrupolar
gravitational-wave packet. This appendix explains why the density-perturbed evolutions used for the fluid modes
are not suitable for the $w$-modes, describes the pulse-excited evolutions and the extraction of the modes, and
collects the tests on which the values of Sec.~\ref{sec:wmodes} rest.

\subsection{Constraint violation of the density perturbation}
\label{app:gw_junk}

The density perturbation of Eq.~\eqref{eq:perturbation} is added to the equilibrium without re-solving the
constraints. Its $\ell=m=2$ part violates the Hamiltonian constraint by $H_{22}=-16\pi\,\delta e_{22}$, where
$\delta e$ is the change of the energy density. To quantify its effect we evolved two nonrotating models, B0.9 and B2.1, with the same
matter perturbation twice: once as in the production runs and once with the Hamiltonian constraint and the lapse
re-solved for the perturbed matter. For B2.1 the $\Psi_4^{22}$ burst at $r=90$ of the production data is $6.3$
times larger in peak and $33$ times larger in radiated energy, $\int|r\Psi_4^{22}|^2dt$, than that of the
constraint-solved data; about $97\%$ of the burst energy therefore comes from the constraint violation (B0.9: factors
$4$ and $11$). The difference of the two signals rings first at $10.5$--$13$~kHz and then at $6.6$--$7.2$~kHz, whereas the
linear $w$-mode of B2.1 is at $9.89$~kHz. The same two lines appear in every density-perturbed run, and the burst has
nearly the same shape for all stars (median overlap $0.94$ of the normalized $|\Psi_4^{22}(t-t_{\rm pk})|$, against
$0.70$ for the pulse-excited runs below). Applied to these runs, the start-time scan of
Sec.~\ref{app:gw_extraction} does not recover the $w$-modes: in the early windows it gives $w^-$ values $\gwJunkMedM\%$
(median) below and $w^+$ values $\gwJunkMedP\%$ above the pulse-excited ones.
The early transient of the density-perturbed runs thus contains, together with the $w$-mode signal of the star, the
response of the spacetime to the constraint violation. Table~\ref{tab:gw_transient} compares the Fourier frequency of
the transient with the linear $w_1$-mode for the nonrotating density-perturbed B models. For B0.9 the two agree to
$1\%$ with either implementation of the perturbation ($10.03$ and $10.05$~kHz, against $10.10$~kHz),
although the peak moves between $9.2$ and $10.8$~kHz with the analysis window. This
agreement is not general. Along the B sequence the frequency of the transient grows with the compactness, from
$10.03$~kHz for B0.9 ($M/R=0.146$) to $11.45$~kHz for B2.1 ($M/R=0.203$), while the linear frequency decreases
slightly, from $10.10$ to $9.90$~kHz.
The frequency of the transient also
depends on the perturbation: for Z1.8 it is $8.33$~kHz with $R_{\rm pert}=8.5$ and $10.38$~kHz with $R_{\rm pert}$
equal to the radius of the star, against $8.02$~kHz from linear theory, and with the latter choice it lies
$21$--$29\%$ above the linear value for the II and Z models. The same holds for B2.5:
with $R_{\rm pert}=8.5$ the transient peaks at $9.91$~kHz with the rectangular window
($10.45$~kHz with the Hann window; Table~\ref{tab:gw_transient}), against $9.93$~kHz from linear theory, and at $9.88$ and $9.89$~kHz, $0.4\%$ and
$0.3\%$ below it, for the window $[80,185]$, which ends about ten linear damping times after the maximum of
$|\Psi_4^{22}|$, as $[80,160]$ does for B0.9; with $R_{\rm pert}=6.4$, just outside the star, it lies $11$--$14\%$
above the linear value, as for the neighbouring B models.
For this reason we extract the $w$-modes with a
different method, from evolutions of the unperturbed star excited by an incoming gravitational-wave packet
(Appendix~\ref{app:gw_setup}).

\begin{table*}[t]
\caption{\label{tab:gw_transient}Early $\Psi_4^{22}$ transient of the \emph{nonrotating density-perturbed evolutions} at $r=90\,M_\odot$ against the linear $w_1$-mode (computed for the central energy density of each run). $A=10^{-3}$: perturbation added by the initial-data thorn; $A=10^{-4}$: added by the separate thorn with $R_{\rm pert}$ equal to the coordinate radius of the star (Appendix~\ref{app:perturbation}). $f_{\rm FFT}$: peak of the complex Fourier transform over $t=80$--$160\,M_\odot$ with a rectangular and a Hann window, and range of the peak for windows $[t_s,t_e]$ with $t_s=70$--$90\,M_\odot$ and $t_e=150$--$200\,M_\odot$. Sorted by compactness. $^\dagger$$R_{\rm pert}=8.5\,M_\odot$; the coordinate radius of the star is $5.96\,M_\odot$.}
\begin{ruledtabular}
\begin{tabular}{lcccccccc}
 & & & & \multicolumn{2}{c}{linear} & \multicolumn{3}{c}{$f_{\rm FFT}$} \\ \cline{5-6}\cline{7-9}
Model & $A$ & $M$ [$M_\odot$] & $M/R$ & $f$ [kHz] & $\tau$ [$\mu$s] & rect / Hann [kHz] & $\Delta f/f$ [\%] & all windows [kHz] \\ \hline
B0.9 & $10^{-3}$ & 1.40 & 0.146 & 10.098 & 22.6 & 10.03 / 9.98 & $-0.7$ / $-1.1$ & 9.2--10.8 \\
B0.9 & $10^{-4}$ & 1.40 & 0.146 & 10.098 & 22.6 & 10.05 / 10.01 & $-0.4$ / $-0.9$ & 9.3--10.8 \\
B1.2 & $10^{-3}$ & 1.52 & 0.169 & 9.993 & 25.0 & 10.57 / 10.59 & $+5.8$ / $+6.0$ & 9.5--11.1 \\
B1.4 & $10^{-4}$ & 1.56 & 0.178 & 9.955 & 26.1 & 10.88 / 10.82 & $+9.3$ / $+8.7$ & 9.7--11.2 \\
B1.5 & $10^{-3}$ & 1.58 & 0.184 & 9.930 & 27.0 & 11.00 / 10.96 & $+10.8$ / $+10.3$ & 9.9--11.3 \\
B1.7 & $10^{-4}$ & 1.60 & 0.189 & 9.914 & 27.8 & 11.16 / 11.09 & $+12.5$ / $+11.8$ & 10.0--11.4 \\
B2.1 & $10^{-4}$ & 1.63 & 0.203 & 9.896 & 30.7 & 11.45 / 11.38 & $+15.7$ / $+15.0$ & 10.3--11.8 \\
B2.5$^\dagger$ & $10^{-4}$ & 1.64 & 0.212 & 9.927 & 33.1 & 9.91 / 10.45 & $-0.2$ / $+5.3$ & 9.3--10.5 \\
\end{tabular}
\end{ruledtabular}
\end{table*}

The matter response does not depend on the constraint violation: $\rho_{22}$ at $r=6.4$ differs by at most
$7.7\%$ between the two B2.1 runs, and the late $\Psi_4^{22}$ ($t=140$--$200$ at $r=70$), which is dominated by the
$f$-mode, by $7\%$ in peak and $5\%$ in energy. The $f$- and $p$-mode results of Sec.~\ref{sec:fluid} are therefore
unaffected.

\subsection{Initial data and evolutions}
\label{app:gw_setup}

The packet is the linearized even-parity $\ell=2$ wave of Teukolsky~\cite{Teukolsky:1982nz} with the angular
pattern of the real $m=2$ harmonic, i.e.\ an equal superposition of $m=+2$ and $m=-2$, so that both $w$-mode
branches are excited. It is generated by
\begin{equation}
    F(u) = A\,r_0\,w^4\,e^{-(u/w)^2}\,\chi(u/w)\,, \qquad u = t + r - r_0\,,
    \label{eq:gw_pulse}
\end{equation}
an ingoing Gaussian of width $w$ centred initially at $r=r_0$, where $\chi$ is a $C^\infty$ cutoff that vanishes
for $|u|\geq4.5\,w$. The resulting $h_{ij}$ is transverse and traceless and satisfies the flat-space wave
equation; it is added once, at $t=0$, to the spatial metric of the equilibrium, together with the corresponding
extrinsic curvature, while the fluid is left unchanged. With $A=2\times10^{-6}$ the largest metric perturbation is
$\max|\delta g_{ij}|\simeq10^{-5}$, so the response is linear. Inside $r=r_0-4.5\,w=10.5\,M_\odot$, which contains
the stars, the packet vanishes, and it is smaller than $e^{-20}$ of its peak wherever it overlaps the outer layers
of the fastest rotators. We used three pulses, Z ($r_0=87$, $w=17$), B ($r_0=69$, $w=13$) and C ($r_0=55.5$,
$w=10$); the $\Psi_4$ spectra of the vacuum packets peak at about $6.5$, $8.5$ and $11$~kHz.

The evolutions use the code, gauge and refinement structure of Appendix~\ref{app:numerics}, with the outer boundary
moved to $250\,M_\odot$: coarse spacing $\Delta x=2$, five refinement levels of radii $56$, $28$, $14$ and $7$, finest
spacing $0.125$, Courant factor $0.25$ ($0.20$ for most runs with $r_p/r_e\leq0.70$ and a few others) and final time $500$ ($450$ for the B
sequences). $\Psi_4^{22}$ is extracted at $r=60$--$150$; the radiation reflected at the outer boundary does not
reach these radii before the end of the fitting windows. The production set comprises \gwNseq{} sequences, T1.4,
T1.6, T1.8, T2.0, Z1.4, Z1.8, Z2.0, Z2.4, Z2.5, Z2.7, B2.1, B2.5, II1.4, II1.8, II2.0 and II2.5, each with its
nonrotating model and up to nine rotating models between $r_p/r_e=0.99$ and $0.65$, \gwNruns{} runs in all. The T
sequences and Z2.7 were excited with pulse Z, all others with pulse B (Sec.~\ref{app:gw_tests}). Vacuum evolutions
of pulses Z and B on the same grid serve as reference.

\subsection{Mode extraction}
\label{app:gw_extraction}

We fit the complex $\Psi_4^{22}(t)$ with the matrix-pencil method~\cite{Sarkar1995MatrixPencil} and the sign
convention of Appendix~\ref{app:extraction}: negative signed frequencies belong to the co-rotating ($w^+$),
positive ones to the counter-rotating ($w^-$) branch. Instead of a single window we scan the start of the window,
which is the most sensitive choice for a mode that lives for only a few cycles. The windows are
$[t_{\rm pk}+t_s,\,t_{\rm pk}+t_s+W]$ with $t_s=6$--$80$ in steps of $2$, $W=40$ and $60$, model orders $8$, $10$ and
$12$, a sampling interval of $0.5$, at the five radii $r=70$, $80$, $90$, $120$ and $150$. Here $t_{\rm pk}$ is the
time of the maximum of $|\Psi_4^{22}|$ at $r=70$, transported to the other radii by cross-correlation. In each fit
we keep the strongest damped component in the band $3<f<12$~kHz ($w^-$) and in $-14<f<-5.8$~kHz ($w^+$); the
co-rotating $f$-mode line, $-5.5<f<-1.5$~kHz, lies outside these bands.

A physical mode gives the same frequency for all window starts once the pulse has passed, whereas the remnant of
the pulse drifts. We therefore take the plateau of the scan: the $w^-$ fits with $t_s=20$--$60$ and the $w^+$ fits
with $t_s=16$--$46$ (the co-rotating mode decays faster, $\tau^+\simeq30$--$80\,\mu$s, i.e.\ $6$--$16\,M_\odot$);
fits more than $0.5$~kHz from the median are discarded. We quote the median frequency and damping time of the
remaining fits and the fraction $k$ of fits kept. A $w^-$ value is used when $k\geq0.8$. For $w^+$ we require three
conditions, $k\geq0.8$, a change of the median between the early and the late half of the starts of at most
$0.25$~kHz, and $|f^+|/f_0>1.02$ (rotation raises $w^+$, so a lower value signals leakage of the nonrotating line);
values that meet all three are classed ``ok'', those that miss one ``weak'', and the others ``bad''.
Each of the $\gwNrot$ rotating runs gives one $w^-$ and one $w^+$ value. Of the $\gwNrot$ $w^-$
values, $\gwNM$ pass the criterion and $\gwNminusBad$ fail it; of the $\gwNrot$ $w^+$ values, $\gwNplusOK$ are ok,
$\gwNplusWeak$ weak and $\gwNplusBad$ bad. The fits of Sec.~\ref{sec:wmodes} use the $\gwNM$ $w^-$ values that pass
and the $\gwNP$ ok and weak $w^+$ values.
Over the accepted fits of a plateau, half of the 16--84\% range is, as a median over the runs used,
$0.6\%$ in frequency and $2.3\%$ in damping time for $w^-$, $2.0\%$ and $5.1\%$ for $w^+$, and $0.7\%$ and $2.4\%$ for
the nonrotating stars; for the quality factor $Q=\pi f\tau$ it is $2.4\%$ ($w^-$) and $5.6\%$ ($w^+$). The values
obtained separately at each extraction radius differ from those of all radii together by a median of $0.2$--$0.5\%$
in damping time, and repeating the scan with sampling intervals of $0.25$ and $1.0$ for six representative runs
changes the plateau frequencies by at most $0.3\%$ and the damping times by at most $2.9\%$.
The scripts for this extraction, for the fits of Appendix~\ref{app:gw_results} and for the
corresponding figures were written with the assistance of the AI systems named in the Acknowledgments; the authors specified
the procedures described here and checked the results against the raw data and against the independent linear
calculations of Table~\ref{tab:gw_nonrot}.

\subsection{Tests}
\label{app:gw_tests}

\textit{Vacuum packets.} The same scan applied to the vacuum runs finds no plateau: the dominant component in the
$w^-$ band wanders between $3.5$ and $9$~kHz with $\tau=19$--$26\,\mu$s. The plateaus are therefore a property of
the stars and not of the pulse or of the analysis.

\textit{Extraction radius and outer boundary.} The plateau frequencies at $r=70$, $80$, $90$, $120$ and $150$ agree
to $0.01$--$0.05$~kHz. Moving the outer boundary from $140$ or $180$ to $250\,M_\odot$ changes $\Psi_4^{22}$ at
$r=70$ and $90$ by at most $3\times10^{-4}$ of its maximum.

\textit{Linear perturbation theory.} Table~\ref{tab:gw_nonrot} compares the nonrotating values with those of the
linear perturbation code~\cite{1992MNRAS.255..119K, 1995MNRAS.274.1039A}. The frequencies agree to better than \gwLinDfMax\% (rms
\gwLinDfRms\%), the damping times to between $\gwLinDtMin\%$ and $\gwLinDtMax\%$ (rms \gwLinDtRms\%).

\begin{table*}[t]
\caption{\label{tab:gw_nonrot}Non-rotating $\ell=2$ $w$-mode ($w_1$): eigenfrequency $f$ and damping time $\tau$ of the linear perturbation code~\cite{1992MNRAS.255..119K, 1995MNRAS.274.1039A} and plateau values of the Gaussian-pulse evolutions (median over the window starts; pulse Z: centre 87, width 17; pulse B: centre 69, width 13). Sorted by compactness $M/R$. $Q=\pi f\tau$. $^\ast$$w$-mode not separable from the pulse ($Q<0.8$); not used.}
\begin{ruledtabular}
\begin{tabular}{lcccccccccc}
 & & & \multicolumn{2}{c}{linear} & & \multicolumn{2}{c}{Gaussian pulse} & & & \\ \cline{4-5}\cline{7-8}
Model & $M$ [$M_\odot$] & $M/R$ & $f$ [kHz] & $\tau$ [$\mu$s] & pulse & $f$ [kHz] & $\tau$ [$\mu$s] & $\Delta f/f$ & $\Delta\tau/\tau$ & $Q$ \\ \hline
B0.9$^\ast$ & 1.40 & 0.146 & 10.089 & 22.6 & B & 8.913 & 22.3 & -11.7\% & -1\% & 0.63 \\
B1.4$^\ast$ & 1.56 & 0.178 & 9.947 & 26.0 & B & 9.149 & 26.8 & -8.0\% & +3\% & 0.77 \\
B2.1 & 1.63 & 0.203 & 9.887 & 30.6 & B & 9.567 & 30.8 & -3.2\% & +1\% & 0.93 \\
B2.5 & 1.64 & 0.212 & 9.919 & 33.0 & B & 9.671 & 32.0 & -2.5\% & -3\% & 0.97 \\
II1.4 & 1.83 & 0.220 & 8.944 & 33.8 & B & 8.776 & 34.2 & -1.9\% & +1\% & 0.94 \\
II1.8 & 1.91 & 0.241 & 8.616 & 41.7 & B & 8.567 & 42.3 & -0.6\% & +1\% & 1.14 \\
II2.0 & 1.93 & 0.249 & 8.539 & 45.9 & B & 8.486 & 46.3 & -0.6\% & +1\% & 1.23 \\
Z1.4 & 1.89 & 0.252 & 8.766 & 38.5 & B & 8.579 & 39.0 & -2.1\% & +1\% & 1.05 \\
T1.4 & 2.19 & 0.258 & 7.541 & 51.5 & Z & 7.454 & 52.1 & -1.2\% & +1\% & 1.22 \\
II2.5 & 1.94 & 0.263 & 8.462 & 56.2 & B & 8.478 & 50.6 & +0.2\% & -10\% & 1.35 \\
T1.6 & 2.23 & 0.270 & 7.382 & 60.7 & Z & 7.343 & 61.4 & -0.5\% & +1\% & 1.42 \\
T1.8 & 2.26 & 0.279 & 7.280 & 70.2 & Z & 7.237 & 70.9 & -0.6\% & +1\% & 1.61 \\
Z1.8 & 2.05 & 0.283 & 8.020 & 58.4 & B & 8.002 & 57.3 & -0.2\% & -2\% & 1.44 \\
T2.0 & 2.27 & 0.286 & 7.211 & 79.8 & Z & 7.162 & 76.6 & -0.7\% & -4\% & 1.72 \\
Z2.0 & 2.09 & 0.293 & 7.821 & 69.6 & B & 7.834 & 67.3 & +0.2\% & -3\% & 1.66 \\
Z2.4 & 2.13 & 0.308 & 7.552 & 94.3 & B & 7.542 & 92.7 & -0.1\% & -2\% & 2.20 \\
Z2.5 & 2.13 & 0.311 & 7.501 & 101.0 & B & 7.474 & 97.1 & -0.4\% & -4\% & 2.28 \\
Z2.7 & 2.14 & 0.316 & 7.414 & 114.9 & Z & 7.375 & 102.6 & -0.5\% & -11\% & 2.38 \\
\end{tabular}
\end{ruledtabular}
\end{table*}

\textit{Pulse independence.} Table~\ref{tab:gw_pulse} compares runs of the same star with different pulses. When
the pulse spectrum reaches the mode, $w^-$ (or $w_0$) is the same to $0.1$--$0.7\%$ for the T stars and to $1.7\%$
for Z2.7 at $r_p/r_e=0.80$, and the damping times agree to a few per cent. $w^+$ is a mode of the star and not
leakage of the pulse: T1.8 at $r_p/r_e=0.80$ gives $8.00$--$8.05$~kHz with all three pulses, including pulse C,
whose spectrum peaks well above the mode, and B2.1 at $0.80$ gives $10.19$ and $10.31$~kHz with pulses B and C.
The excited $w^+$ amplitude grows with the frequency of the pulse. For B2.1 ($w_0=9.57$~kHz) pulse Z lies too low:
it gives no plateau at $r_p/r_e=1$, and none for $w^+$ at $r_p/r_e=0.80$ and $0.95$.

\begin{table*}[t]
\caption{\label{tab:gw_pulse}Pulse independence: the same star excited by different Gaussian pulses (Z: centre 87, width 17; B: 69, 13; C: 55.5, 10; the $\Psi_4$ spectrum of the pulse peaks at $\simeq 6.5$, 8.5 and 11~kHz). Plateau median of $|f|$ with the 16--84\,\% range of the fits, damping time and fraction $k$ of the fits on the plateau. $w^-$ ($w_0$ for $r_p/r_e=1$) and $w^+$ as defined in the text.}
\begin{ruledtabular}
\begin{tabular}{llccccccc}
 & & \multicolumn{3}{c}{$w^-$ / $w_0$} & & \multicolumn{3}{c}{$w^+$} \\ \cline{3-5}\cline{7-9}
Run & pulse & $f$ [kHz] & $\tau$ [$\mu$s] & $k$ & & $f$ [kHz] & $\tau$ [$\mu$s] & $k$ \\ \hline
T1.4c\_00 & Z & 7.454 (7.39--7.53) & 52.1 & 0.90 & & \multicolumn{3}{c}{--} \\
T1.4c\_00 & B & 7.475 (7.35--7.62) & 52.9 & 0.98 & & \multicolumn{3}{c}{--} \\
\hline
T1.4c\_80 & Z & 5.699 (5.68--5.73) & 104.4 & 1.00 & & 7.928 (7.70--8.07) & 49.6 & 0.87 \\
T1.4c\_80 & B & 5.669 (5.64--5.72) & 104.5 & 1.00 & & 8.200 (8.07--8.33) & 45.0 & 0.97 \\
\hline
T1.8c\_80 & Z & 5.371 (5.35--5.39) & 162.2 & 1.00 & & 8.035 (7.79--8.15) & 59.1 & 0.84 \\
T1.8c\_80 & B & 5.381 (5.34--5.43) & 162.3 & 1.00 & & 8.000 (7.84--8.20) & 53.6 & 0.91 \\
T1.8c\_80 & C & 5.406 (5.32--5.49) & 164.1 & 0.73 & & 8.048 (7.73--8.24) & 54.7 & 0.74 \\
\hline
T1.8c\_90 & Z & 6.026 (6.02--6.03) & 116.5 & 1.00 & & 7.935 (7.84--7.98) & 59.8 & 1.00 \\
T1.8c\_90 & B & 6.030 (6.01--6.06) & 114.2 & 1.00 & & 7.927 (7.84--8.06) & 57.1 & 0.98 \\
\hline
T2.0c\_80 & Z & 5.401 (5.38--5.42) & 161.3 & 1.00 & & 8.050 (7.82--8.23) & 59.2 & 0.87 \\
T2.0c\_80 & B & 5.397 (5.35--5.46) & 166.0 & 1.00 & & 8.055 (7.88--8.26) & 54.9 & 0.92 \\
\hline
Z2.7c\_80 & Z & 5.230 (5.15--5.34) & 204.2 & 1.00 & & 8.960 (8.75--9.24) & 58.8 & 0.85 \\
Z2.7c\_80 & B & 5.321 (5.20--5.39) & 206.3 & 0.93 & & 8.861 (8.66--9.03) & 61.7 & 0.90 \\
\hline
B2.1c\_00 & Z & 7.251 (6.71--7.50) & 31.7 & 0.09 & & \multicolumn{3}{c}{--} \\
B2.1c\_00 & B & 9.567 (9.43--9.76) & 30.8 & 0.81 & & \multicolumn{3}{c}{--} \\
\hline
B2.1c\_80 & Z & 7.776 (7.66--7.92) & 43.4 & 0.90 & & 7.490 (7.22--7.76) & 31.8 & 0.34 \\
B2.1c\_80 & B & 7.774 (7.71--7.85) & 43.4 & 0.99 & & 10.188 (9.89--10.47) & 29.3 & 0.68 \\
B2.1c\_80 & C & 7.797 (7.61--7.85) & 43.1 & 0.97 & & 10.305 (10.13--10.57) & 28.5 & 0.79 \\
\hline
B2.1c\_95 & Z & 8.413 (8.16--8.62) & 34.1 & 0.63 & & 7.719 (7.40--8.06) & 31.2 & 0.31 \\
B2.1c\_95 & B & 8.815 (8.75--9.00) & 34.1 & 0.92 & & 10.060 (9.80--10.29) & 28.7 & 0.78 \\
\end{tabular}
\end{ruledtabular}
\end{table*}

\textit{Choice of pulse.} For the II sequences and Z1.4 ($w_0=8.5$--$8.8$~kHz) we ran both pulses. With pulse Z the
nonrotating $w_0$ is too low (II1.4 by $9.2\%$) and none of the $40$ rotating runs gives an ok $w^+$ ($5$ weak,
$35$ bad); with pulse B the rotating runs give $18$ ok, $19$
weak and $3$ bad $w^+$ values, and $w_0$ agrees with linear theory to $0.2$--$2.1\%$. Pulse B is therefore used
for the B, II and Z1.4--Z2.5 sequences; for the T sequences and Z2.7 ($w_0=$\,$7.2$--$7.5$~kHz) pulses Z and B give the
same values (Table~\ref{tab:gw_pulse}).

\begin{figure}[t]
\centering
\includegraphics[width=\columnwidth]{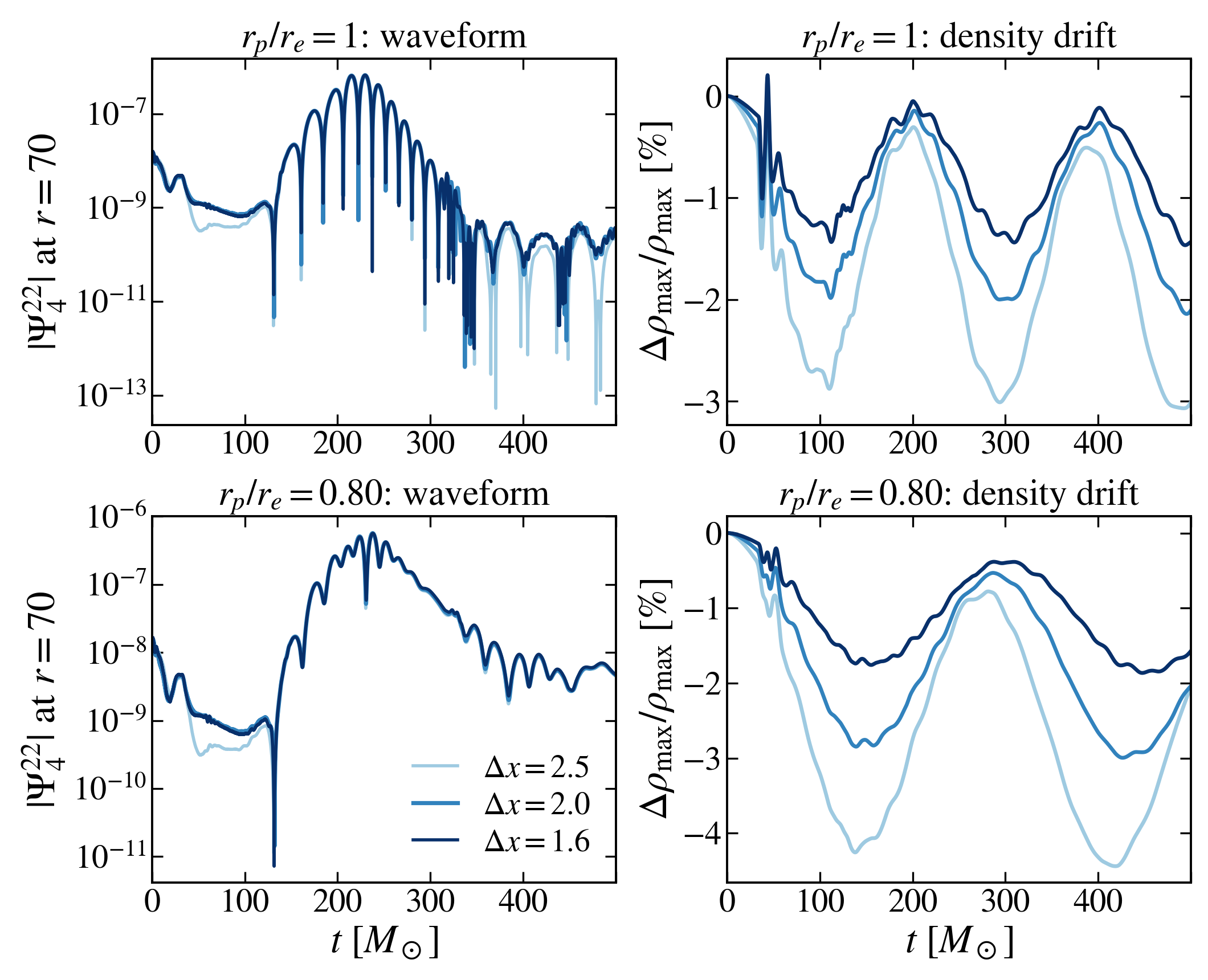}
\caption{Resolution test for T1.8 at $r_p/r_e=1$ (top) and $0.80$ (bottom): $|\Psi_4^{22}|$ at $r=70$ (left) and
relative change of the maximum rest-mass density (right) for coarse spacings $\Delta x=2.5$, $2.0$ and $1.6$.}
\label{fig:gw_res}
\end{figure}

\textit{Resolution.} Table~\ref{tab:gw_res} and Fig.~\ref{fig:gw_res} show T1.8 at $r_p/r_e=1$ and $0.80$ with
coarse spacings $\Delta x=2.5$, $2.0$ (production) and $1.6$. The frequencies change by at most $0.2\%$ ($w_0$:
$0.04\%$); the damping times grow with resolution, by $0.7\%$ for $w_0$, $3\%$ for $w^+$ and $4\%$ for $w^-$ between
$\Delta x=2.5$ and $1.6$; Richardson extrapolation of $\tau_0$ gives $71.0\,\mu$s, $0.2\%$ above the production
value, and of $f^-$ $5.384$\,kHz, $0.2\%$ above it. The drift of the maximum rest-mass density at $t=300$ falls from $3.0\%$ to $1.3\%$ (nonrotating model).

\begin{table*}[t]
\caption{\label{tab:gw_res}Resolution test for T1.8 at $r_p/r_e=1$ and 0.80: coarse spacing $\Delta x=2.5$, 2.0 (production) and 1.6 (finest level $\Delta x/16$, same grid hierarchy and pulse Z). Plateau values as in Table~\ref{tab:gw_pulse}; last column: change of the maximum rest-mass density at $t=300$.}
\begin{ruledtabular}
\begin{tabular}{llccccccc}
 & & \multicolumn{2}{c}{$w^-$ / $w_0$} & & \multicolumn{2}{c}{$w^+$} & & \\ \cline{3-4}\cline{6-7}
Run & $\Delta x$ & $f$ [kHz] & $\tau$ [$\mu$s] & & $f$ [kHz] & $\tau$ [$\mu$s] & & $\delta\rho_{\max}$ \\ \hline
T1.8c\_00 & 2.5 & 7.238 & 70.5 & & \multicolumn{2}{c}{--} & & -3.0\% \\
 & 2.0 & 7.237 & 70.9 & & \multicolumn{2}{c}{--} & & -2.0\% \\
 & 1.6 & 7.235 & 71.0 & & \multicolumn{2}{c}{--} & & -1.3\% \\
\hline
T1.8c\_80 & 2.5 & 5.364 & 158.9 & & 8.044 & 57.8 & & -1.1\% \\
 & 2.0 & 5.371 & 162.2 & & 8.035 & 59.1 & & -0.6\% \\
 & 1.6 & 5.375 & 165.3 & & 8.037 & 59.5 & & -0.4\% \\
\end{tabular}
\end{ruledtabular}
\end{table*}

\textit{Central density.} Up to $t=300$ the maximum density stays within $3\%$ of its initial value for T1.4, T1.6,
Z1.4--Z2.0, B2.1 and II1.4--II2.0 (T1.8: $5\%$). Near the maximum mass of a family the star rings radially, the more
so the faster it rotates: the minimum is $0.89$--$0.97$ of the initial value for Z2.4, $0.84$--$0.96$ for T2.0 and
Z2.5, $0.86$--$0.92$ for B2.5, and $0.76$--$0.92$ for Z2.7 and II2.5.
Where tested
(Z2.7, T2.0) the ringing is the same with pulses Z and B; it is a property of the equilibrium on the grid, not of
the pulse.

\textit{Least compact models.} For B0.9 and B1.4 ($Q\lesssim0.8$) the mode decays on the time scale of the pulse;
their plateaus are short and the frequencies lie $11.7\%$ and $8.0\%$ below the linear values
(Table~\ref{tab:gw_nonrot}). These sequences are not used.

\subsection{Comparison with the density-perturbed evolutions}
\label{app:gw_compare}

Analysed with the same scan, the density-perturbed runs give no plateau (Sec.~\ref{app:gw_junk}). Compared at the
same $r_p/r_e$, the $w$-mode frequencies extracted from the early transient of those runs are
higher than the pulse-excited values by a median of $\gwPrevMedM\%$ for $w^-$ (16--84\% range $\gwPrevLoM$ to $\gwPrevHiM\%$,
\gwPrevNM{} models) and $\gwPrevMedP\%$ for $w^+$ ($\gwPrevLoP$ to $\gwPrevHiP\%$, \gwPrevNP{} models).

\subsection{Results}
\label{app:gw_results}

The nonrotating frequencies lie between \gwFzeroMin{} and \gwFzeroMax~kHz with damping times
$\tau_0=\gwTzeroMin$--$\gwTzeroMax\,\mu$s ($Q_0=\gwQzeroMin$--$\gwQzeroMax$). With rotation $w^-$ falls to
\gwFMMin~kHz ($\gwFFM\%$ relative to $w_0$) and $w^+$ rises to \gwFPMax~kHz ($\gwFFP\%$), up to $\varepsilon=\gwEpsMMax$.
The fit of Eq.~\eqref{eq:wmode_Ytil} (coefficients in Eq.~\eqref{eq:wmode_fit_coeff}, $1\sigma$
uncertainties $0.008$--$0.018$) uses the exponents $n_0=1.65$ and $n_1=-2.0$ of
Sec.~\ref{sec:wmodes} and \gwNM{} $w^-$ and \gwNP{} $w^+$ values; freeing the exponents improves $\sigma_{\rm rms}$
by only $0.001$.

\textit{Damping.} The damping times depend strongly on rotation: $\tau^-$ grows up to \gwTTMMax{} times $\tau_0$ and
reaches \gwTauMMax~$\mu$s ($Q^-$ up to \gwQMMax), while $\tau^+$ stays between \gwTauPMin{} and \gwTauPMax~$\mu$s.
For the nonrotating stars, $M/\tau_0=M\omega_I$ is the combination of $M$, $R$ and $\tau_0$ with the smallest scatter
about a function of the compactness, $C=\frac{M}{R}$, alone (inset of Fig.~\ref{fig:wmode_tau}),
\begin{equation}
    \frac{M}{\tau_0} = g(C) = \gwGzero + \gwGone\,C - \gwGtwo\,C^2 \,,
    \label{eq:gw_gC}
\end{equation}
fitted to the \gwGN{} linear models (relative rms $\gwGrms\%$; $M$ and $\tau_0$ in the same units, $G=c=1$). For
the rotating stars we rescale the damping time empirically with the fourth power of the mode
frequency, and
\begin{equation}
    \tilde\tau^{\pm}\big(\tilde f^{\pm}\big)^4 = 1 + \mathcal{A}_\tau(\varepsilon) \pm \mathcal{B}_\tau(\varepsilon)\,,
    \qquad \tilde\tau=\tau/\tau_0\,,
    \label{eq:gw_taufit}
\end{equation}
with $\mathcal{A}_\tau=\gwTATwo\,\varepsilon^2\gwTAFourS\,\varepsilon^4$ and
$\mathcal{B}_\tau=\gwTABOne\,\varepsilon\gwTABThreeS\,\varepsilon^3$ describes the \gwTNM{} $w^-$ and \gwTNP{}
$w^+$ values with relative rms $\gwTRmsM\%$ and $\gwTRmsP\%$ (Fig.~\ref{fig:wmode_tau};
$1\sigma$ uncertainties of the coefficients $0.017$--$0.039$).
A free exponent of $\tilde f$ gives $\gwTkFree$.
Without the factor $(\tilde f^{\pm})^4$ the same fit leaves a scatter of $18\%$ ($w^-$) and $12\%$
($w^+$). The remaining factor $1\pm\mathcal{B}_\tau$, about $1\pm0.4$ near the Keplerian limit, shows that along each
branch the damping time changes more slowly than $f^{-4}$: the difference between the two branches alone gives
$\tau\propto f^{-2.3}$, with an exponent that increases with the compactness from $1.5$ to $2.7$. The fourth power is
therefore an empirical choice for the combined fit of both branches, not a scaling law of the damping along a
branch.

Since the frequencies are known to $2$--$3\%$ from
Eq.~\eqref{eq:wmode_Ytil}, Eqs.~\eqref{eq:gw_gC} and \eqref{eq:gw_taufit} give the damping time of either branch
to $10$--$15\%$.

\subsection{Summary}

(i) The early $\Psi_4$ transient of the density-perturbed evolutions contains, together with the $w$-mode signal, the
response of the spacetime to the violation of the Hamiltonian constraint. Its frequency agrees with the linear
$w$-mode for B0.9, but along the B sequence it grows with the compactness, up to $16\%$ above the
linear value (Table~\ref{tab:gw_transient}), and it depends on the perturbation; we therefore extract the $w$-modes
from pulse-excited evolutions. The fluid-mode results are not affected.
(ii) An incoming Gaussian gravitational-wave packet on an unperturbed star excites both $w$-mode branches cleanly:
the start-time scan shows plateaus that the vacuum packet does not have, independent of the extraction radius, the
outer boundary and, when the pulse spectrum reaches the mode, of the pulse.
(iii) The nonrotating frequencies agree with linear perturbation theory to better than \gwLinDfMax\%, the damping
times to about \gwLinDtRms\%.
(iv) The rotating frequencies obey Eq.~\eqref{eq:wmode_Ytil} with the coefficients of
Eq.~\eqref{eq:wmode_fit_coeff}, and the damping times Eqs.~\eqref{eq:gw_gC} and \eqref{eq:gw_taufit}.

\end{document}